\documentclass[aps,pre,reprint,twocolumn,amsmath,amssymb,superscriptaddress,longbibliography]{revtex4-2}
\usepackage[utf8]{inputenc}
\usepackage[T1]{fontenc}
\usepackage{lmodern}
\usepackage{bm}
\usepackage{graphicx}
\usepackage{microtype}
\usepackage{mathtools,mathrsfs}
\usepackage{amsthm}
\usepackage{todonotes}
\usepackage{hyperref}
\hypersetup{hidelinks,
  pdftitle={Spontaneous stochasticity in three-vortex collapse},
  pdfauthor={Francesco Grotto; Milo Viviani; Sotirios Kotitsas}}
\newcommand{\R}{\mathbb{R}}
\newcommand{\C}{\mathbb{C}}
\newcommand{\T}{\mathbb{T}}
\newcommand{\E}{\mathbb{E}}
\newcommand{\Prob}{\mathbb{P}}
\newcommand{\HH}{\mathsf H}
\newcommand{\eps}{\varepsilon}
\newcommand{\dd}{\,\mathrm d}
\newcommand{\op}{o_{\Prob}}

\DeclareMathOperator{\Law}{Law}
\DeclareMathOperator{\sgn}{sgn}
\DeclareMathOperator{\Var}{Var}

\newcommand{\cC}{\mathcal{C}}

\newcommand{\e}{\mathrm e}

\newcommand{\K}{\mathcal{K}}
\newcommand{\cQ}{\mathcal{Q}}

\newcommand{\M}{\mathcal{M}}
\newcommand{\N}{\mathbb{N}}
\newcommand{\Nsc}{\mathcal{N}}

\newcommand{\Z}{\mathbb{Z}}

\newcommand{\J}{\mathbb{J}}
\DeclareMathOperator{\cov}{Cov}
\DeclareMathOperator{\trace}{Tr}

\DeclareMathOperator{\re}{Re}
\DeclareMathOperator{\im}{Im}

\newcommand{\one}{\bm{1}}

\newcommand{\pa}[1]{\left(#1\right)}

\newcommand{\abs}[1]{\left|#1\right|}

\newtheorem{theorem}{Theorem}
\newtheorem{definition}[theorem]{Definition}

\newtheorem{corollary}[theorem]{Corollary}
\newtheorem{lemma}[theorem]{Lemma}

\theoremstyle{remark}
\newtheorem{remark}[theorem]{Remark}

\begin{document}
\title{Spontaneous stochasticity in three-vortex collapse}
\author{Francesco Grotto}
\email{francesco.grotto@unipi.it}
\affiliation{Dipartimento di Matematica, Universit\`a di Pisa, Largo Bruno Pontecorvo 5, 56127 Pisa, Italy}
\author{Milo Viviani}
\email{milo.viviani@sns.it}
\affiliation{Classe di Scienze, Scuola Normale Superiore, Piazza dei Cavalieri 7, 56126 Pisa, Italy}
\date{\today}
\begin{abstract}
      We show that small stochastic perturbations by Gaussian processes 
      of a three-vortex collapse prevent the singularity and leave a nontrivial
      probability distribution over bursting trajectories after collapse as
      the stochastic regularization is removed.
      Regularization by noise of the vortex collapse is discussed in terms of the dependence
      on the Hurst parameter of the fractional stochastic forcing, demonstrating
      how very rough forcing can fail to prevent three-vortex collapse 
      and in fact cause earlier two-vortex collapse, while stochastic forcing having at least
      the regularity of Brownian motion effectively regularize the singular system.
      We then provide exact analytic expressions for the spontaneously stochastic burst
      of vortices after collapse, allowing a precise identification of the dependence
      of the parameters on conserved quantities of the deterministic point vortex system. 
      The identification of the probability distribution at a fixed time after deterministic collapse
      requires the renormalization of a divergently fast angular velocity. 
      It consists in a random choice over self-similarity classes 
      allowed by first integrals of the configuration,
      and a non-uniform angular distribution due to the propagation 
      of the vanishingly small stochastic forcing by instability of the system.
      In this integrable fluid dynamical example, spontaneous stochasticity is therefore
      fully explained. We also find that for some exceptional energy levels vortices do not burst after collapse
      with probability 1/2. 
\end{abstract}
\maketitle

\section{Introduction}
\label{sec:intro}

Spontaneous stochasticity is the emergence of macroscopic randomness in a system subjected 
to a vanishingly small microscopic perturbation. 
In fluid mechanics, its best-known setting is the explosive separation of 
Lagrangian trajectories in a rough velocity field: 
reducing an initial separation or a molecular diffusivity need not remove the uncertainty at a later, fixed time~\cite{BGK,FGV}. From the Eulerian viewpoint, singular shear layers and turbulence models provide evidence of nontrivial large-scale flows produced by vanishing uncertainty in small-scale perturbations~\cite{TBM,BMEG}.
The distinction from ordinary chaos is one of limits, because a fixed exponential amplification still allows the error at any fixed time to be made arbitrarily small by sufficiently accurate initial data. Spontaneous stochasticity requires a singular amplification mechanism, where the limit of perfect microscopic accuracy is taken together with a loss of regularity of the dynamics that leads to nonunique solutions of the model~\cite{BB,EB}. The physically relevant prediction may then be a probability distribution over trajectories: the distribution and how much it remembers of the perturbation are not universal, and they depend on the specific features of the model under consideration~\cite{EB,DMR}.

A collapsing system of three point vortices provides a paradigmatic example of this phenomenon in a fluid dynamical integrable model with few degrees of freedom and a singular interaction. 
The point vortex system describes the evolution of a 2D incompressible fluid whose vorticity is concentrated in a finite set of points, and it has classical applications to numerical simulations~\cite{Chorin1973,CK2000} and the statistical description~\cite{Onsager1949,JM1973,CLMP1992} of relevant phenomena in such fluids.
For appropriate circulations and initial shape, 
a vortex triangle shrinks self-similarly to a point in finite time while making 
infinitely many rotations~\cite{KS}. After the collision, 
self-similarly expanding triangles can be attached continuously in more than one way, 
and in this article we show how the model exhibits spontaneous stochasticity that 
can be traced to the geometry of the singular event. 
Brownian regularization of this collapse was the object of a previous study~\cite{GRV}, 
whose results included equiprobable outgoing similarity classes in an 
example with two such classes, and angular distributions that were not uniform and 
fluctuated as the noise amplitude decreased. 
Here we explain this behavior and extend the analysis to fractional Brownian forcing.

The small Gaussian perturbation to which we subject the point vortex system 
can regularize the system preventing collapse of vortices. 
This is known as \emph{regularization by noise}, in the case under consideration 
taking the form of a stochastic effect preventing access to a singular set 
in configuration space, and it is not necessarily related to spontaneous stochasticity, 
although in this study it is a necessary preliminary observation. 
Spontaneous stochasticity at the point vortex collapse is in fact related 
to a different effect of the noise, that is the nonlinear amplification of a (almost) conserved quantity,
angular impulse $I$, near a particular collapsing orbit. 
The angular impulse must vanish on a deterministic collapse, 
and in the stochastically perturbed system noise accumulated during 
the approach changes it by a small Gaussian amount. 
After separating the size $\rho$ of the triangle from its shape $u$, 
the impulse takes the form $I=\rho^2j(u)$, 
thus a small absolute change in $I$ becomes a large change in shape as $\rho\to0$. 
This determines a nontrivial probability distribution over angles distinguishing 
deterministic trajectories leaving the collapse point in the zero-noise limit.

The spontaneously stochastic outcome has a further distinction between shape and 
orientation. The outgoing shape is determined by first integrals of the deterministic motion.
The energy of an incoming collapse determines which of the following three cases applies.
\begin{itemize}
      \item there are two similarity classes for collapse and burst,
      each of the collapsing shape can reopen in each of the burst shapes with probability 1/2;
      \item there is a similarity class admitting a burst and a collapse, 
      but the energy level also admits a relative equilibrium of collinear vortices,
      the zero-noise limit of the collapsing evolution either reopens in the same class with a burst
      or does not reopen with probability 1/2 (zero-noise selection of relative equilibria is trivial);
      \item there is only one similarity class, the collapsing shape reopens in a burst with the same shape.
\end{itemize}
These classes correspond to intersections of energy and momentum level sets. 
The full position distribution generally does not converge: 
it keeps rotating as $\log\eps$, where $\eps$ is the noise amplitude.
At a fixed time after collapse, the orientation of the vortex triangle on a given
burst branch has the leading form
\begin{equation*}
 \theta^\eps \sim \alpha+\kappa\log\eps+\kappa\log|G| \pmod{2\pi}.
\end{equation*}
Here $\kappa\ne0$ depends on the initial configuration and the branch, and the
offset $\alpha$ also depends on the observation time. The centered Gaussian
variable $G$ is the fluctuation of angular impulse accumulated before collapse.
Subtracting the rotation $\kappa\log\eps$ thus leaves a fixed, nonuniform
limiting distribution on the circle, 
confirming and fully explaining the previous numerical observations~\cite{GRV}.

The paper is organized as follows. 
Section~\ref{sec:regularization} briefly reviews the mechanics of point vortex 
systems and discusses regularization by noise of the latter. 
Section~\ref{sec:zero} then presents the zero-noise distributions for fractional 
noise with Hurst indices $\HH\geq1/2$. 
Fully rigorous derivations of all the analytical facts we discuss are given in the Appendices.

\section{Regularization by noise}
\label{sec:regularization}

The system consists of singularly coupled ODEs 
describing positions of pointlike vortices in the plane,
\begin{equation}
 \dot X_i=\sum_{k\ne i}\gamma_kK(X_i-X_k),
 \label{d:vortices}
\end{equation}
with circulations $\gamma_k$ and the singular velocity (Biot-Savart) kernel $K(v)=Jv/(2\pi|v|^2)$, $J(x_1,x_2)=(-x_2,x_1)$.
For a finite number of vortices, in what follows $i=1,2,3$, the system has a unique noncollapsing solution for almost all initial configurations with respect to the volume of phase space~\cite{DP1982,Grotto2020}. The vorticity distribution $\omega=\sum \gamma_k \delta_{X_k}$ associated to the configuration is in fact a solution of 2D incompressible Euler equations~\cite{Gustafsson2019}, and the point vortex system inherits its Hamiltonian structure~\cite{Gustafsson2019}. For a system of three vortices, the degrees of freedom are few enough to make the system integrable~\cite{Aref1979} and this allows a geometric classification of collapses~\cite{KS}. For four or more vortices, nonintegrability can coexist with positive-measure families of quasiperiodic motions~\cite{Khanin1982}, and the description of phase space becomes quite complicated.

Let us restrict from now on to systems of three vortices. 
The stochastic perturbation we consider is, for $\eps>0$,
\begin{equation}
 X_i^\eps(t)=x_i+\int_0^t\sum_{k\ne i}\gamma_k
 K\bigl(X_i^\eps(r)-X_k^\eps(r)\bigr)\dd r
 +\eps B_i^\HH(t),
 \label{eq:model}
\end{equation}
where $B_1^\HH,B_2^\HH,B_3^\HH$ are independent planar fractional Brownian motions, with independent coordinates. In other words, each coordinate is a centered Gaussian process with covariance
\begin{equation}
 R_\HH(s,t)=\frac12\bigl(s^{2\HH}+t^{2\HH}-|t-s|^{2\HH}\bigr), \quad \HH\in (0,1).
 \label{eq:covariance}
\end{equation}
In particular, increments over a time increment $\Delta t$ have root-mean-square size proportional 
to $(\Delta t)^\HH$ and Brownian motion is the case $\HH=1/2$. 
Larger Hurst index $\HH$ gives smoother paths and positively correlated disjoint increments, 
while smaller $\HH$ gives rougher paths and negatively correlated disjoint increments. 
Lengths, times, and noise amplitudes will be expressed in fixed macroscopic units and all 
logarithms will therefore have dimensionless arguments.
Pure Brownian forcing $\HH=1/2$ would correspond in a large $N$ mean-field limit 
to a representation of ordinary viscosity~\cite{FHM2014}, 
but here we consider stochastic forcing as a generic microscopic stochastic perturbation, 
which is also the reason why we allow different values of the Hurst index in order to 
probe dependence on temporal correlations 
(compare for instance the 1D studies of~\cite{EB,MG2024}).

We impose the circulation condition required for self-similar collapse,
\begin{equation}
 \Gamma_{\rm c}:=\gamma_1\gamma_2+\gamma_1\gamma_3+
 \gamma_2\gamma_3=0.
 \label{eq:circulations}
\end{equation}
It ensures that every nonempty group of vortices has nonzero total circulation. For example, the total circulation satisfies
$\Gamma_{\rm tot}^2=(\sum_i\gamma_i)^2=\sum_i\gamma_i^2>0$, and a vanishing pair sum would contradict Eq.~\eqref{eq:circulations}.

For every prescribed collision-free (that is, with no coinciding positions) initial configuration and every $\eps>0$, 
the solution is almost surely global and collision-free when $1/2\leq\HH<1$. 
When $0<\HH<1/2$, there is positive probability of an isolated binary collision 
(two vortices collide and the third remains separated)
before any prescribed positive time horizon.
Full analytic derivations for this section are given in Appendix~\ref{app:noise}.

\subsection{No collision for \texorpdfstring{$\HH\geq1/2$}{H >= 1/2}}

It is worth remarking that the singular vortex pair interaction is not a repulsive force,
for instance isolated vortex dipoles (opposite vortex pairs) move in a straight line while
their distance remains constant. 
Indeed, if the third vortex is absent, the relative displacement $q=X_1-X_2$ of a pair satisfies
\begin{equation}
 \dot q=\frac{\gamma_i+\gamma_j}{2\pi}\frac{Jq}{|q|^2}.
 \label{eq:pair-rotation}
\end{equation}
Since $q\cdot Jq=0$ the singular velocity is purely tangential. 
At separation $|q|$, the angular time scale is $O (|q|^2)$. 
During one such time, the noise produces a displacement $O(\eps |q|^{2\HH})$, 
whose ratio to the separation $r$ is $O(\eps |q|^{2\HH-1})$.
For $\HH>1/2$ this ratio tends to zero as $|q|\to0$, 
very close pairs rotate increasingly fast compared with the variation of the forcing. 
For $\HH<1/2$, the ratio instead grows without bound. 
This simple time-scale balance argument already identifies the regularization threshold,
but avoidance of collision requires a finer argument.

Let us provide a formal computation for avoidance of binary collapse.
Consider the quenched evolution with fixed planar forcing paths $w_i$ for the
three vortices, with increments of those paths over $\Delta t$ being $O((\Delta t)^\alpha)$, $\alpha>1/2$.
The resulting non-autonomous flow still preserves volume in the six-dimensional 
configuration space, eventually up to its first collision. 
Let $q=X_i-X_j$ be the separation vector of the approaching pair. While the
third vortex stays a fixed positive distance away, its contribution to the
relative drift is $O(|q|)$. Consider a crossing from $2r$ to $r$ during which
$r\le |q|\le 2r$ and lasting $\Delta t$. Subtract the initial value of each forcing path,
so that $w_i(t)-w_j(t)$ is the relative forcing increment accumulated by time $t$, 
and set $\widetilde q=q-(w_i-w_j)$. The additive forcing cancels in
$\dd\widetilde q$, leaving only the pair drift in Eq.~\eqref{eq:pair-rotation}
and the $O(r)$ drift from the third vortex.

Suppose first that $|w_i-w_j|\le r/2$ throughout the crossing, so
$|\widetilde q|\ge r/2$. Since $\widetilde q\cdot Jq=-(w_i-w_j)\cdot Jq$,
\begin{align*}
 \Delta|\widetilde q|
 &=\int_0^{\Delta t}\frac{\widetilde q}{|\widetilde q|}\cdot\dd\widetilde q\\
 &=-\frac{\gamma_i+\gamma_j}{2\pi}
   \int_0^{\Delta t}\frac{(w_i-w_j)\cdot Jq}{|\widetilde q|\,|q|^2}\dd t
   +O(r\Delta t).
\end{align*}
The integrand is bounded by $Ct^\alpha/r^2$, since $|w_i(t)-w_j(t)|\le Ct^\alpha$
and $|Jq|=|q|$. The radii $|q|$ and $|\widetilde q|$ agree at the start
and differ by at most $C(\Delta t)^\alpha$ at the end. As $|q|$ changes by $r$,
\begin{equation}
 r\lesssim (\Delta t)^\alpha+
             \frac{(\Delta t)^{1+\alpha}}{r^2}+r\Delta t.
 \label{eq:radial-crossing}
\end{equation}
If $|w_i-w_j|$ exceeds $r/2$ during the crossing, the H\"older bound
already gives $r\lesssim(\Delta t)^\alpha$. When $\alpha>1/2$,
this inequality cannot hold if $\Delta t$ is a sufficiently small multiple of 
$r^{3/(1+\alpha)}$. Thus a crossing takes at least that long. 
The annulus occupies configuration volume of order $r^2$. 
Volume preservation therefore bounds the measure of colliding initial data, 
on a bounded time interval, by a constant times
\begin{equation}
 \frac{r^2}{r^{3/(1+\alpha)}}
 =r^{(2\alpha-1)/(1+\alpha)}\longrightarrow0.
 \label{eq:annulus}
\end{equation}
A collision would require a trajectory to spend this minimum time in \emph{every} 
sufficiently small annulus; there is not enough phase-space volume to support 
a positive-volume collection of such trajectories. 
Triple approaches can be controlled in a similar fashion, we refer again to Appendix~\ref{app:noise} for fully detailed derivations.

This demonstrates that a fixed sufficiently regular forcing has only a zero-volume 
set of bad initial configurations, but it is not sufficient to prove prove avoidance 
for a prescribed collapsing initial condition, which is itself exceptional when $w=0$.
This is the role of Gaussian randomness of the forcing. 
A fractional Brownian path can be decomposed as
\begin{equation}
 B^\HH(t)=R(t)+\xi f_\delta(t),
 \label{eq:gaussian-direction}
\end{equation}
where $\xi$ is a nondegenerate six-dimensional Gaussian vector independent 
of the residual path $R$, and $f_\delta$ is smooth, zero near $0$, 
and constant equal to one after a small time $\delta$ 
(this is a Gaussian projection onto an admissible smooth path direction~\cite{NS}). 
Conditional on $R$, and localized to paths staying in a small collision-free 
neighborhood until $\delta$ (which can be taken arbitrarily small so to cover all paths), varying $\xi$ gives a configuration with a probability
density at that time. All later forcing increments are unchanged, 
because $f_\delta$ is then constant. The random configuration consequently avoids 
the zero-volume set associated with those fixed later increments. 
This argument respects the temporal memory of fractional Brownian motion,
and it does not require a Markov property.

The critical Brownian case is different, the exponent in Eq.~\eqref{eq:annulus} 
vanishes at $\alpha=1/2$. 
For an isolated pair, however, It\^o's formula for $R=|q|^2$ gives
\begin{equation}
 \dd R=\bigl(4\eps^2+O(R)\bigr)\dd t
       +2\sqrt{2}\eps\sqrt R\,\dd\beta_t,
 \label{eq:bessel}
\end{equation}
with $\beta$ a scalar Brownian motion, so the singular tangential drift is exactly canceled. 
Without the bounded relative strain $O(R)$, 
this is the squared radius of a planar Brownian motion, 
which does not hit the origin when started away from it, and 
the localized bounded strain does not change this property.

\subsection{Binary collisions for \texorpdfstring{$\HH<1/2$}{H < 1/2}}

Below the threshold, let us begin by discussing the free Gaussian motion, with the vortex drift temporarily removed. A pair difference is a planar fractional Brownian motion with a nonzero initial displacement: the issue is whether this process can hit one specified point, but it is a standard fact that points are nonpolar for $\HH<1/2$~\cite{BN}, let us briefly recall the heuristic reason.

Start a planar fractional Brownian motion $Y$ away from the origin. On a fixed
closed interval inside $(0,S)$, let $T_r$ be the time it spends in the disk
of radius $r$ about the origin. At any time in this interval the Gaussian
density is positive at zero. The disk has area $\pi r^2$, so the chance of
finding $Y$ there is of order $r^2$, and so is $\E T_r$.

Given its position at one time, its position a time $h$ later has Gaussian
spread of order $h^\HH$ in each direction. The chance of being in the disk
at the later time is therefore at most $Cr^2/h^{2\HH}$. Integrating the
probability of being there at both times gives
\begin{equation}
 \E(T_r^2)\lesssim r^2\int_0^S \frac{r^2}{h^{2\HH}}\dd h
 \lesssim r^4,\qquad \HH<\tfrac12 .
 \label{eq:occupation}
\end{equation}
By Cauchy--Schwarz, $\Prob(T_r>0)\ge(\E T_r)^2/\E(T_r^2)\ge c>0$,
however small $r$ is. A continuous path that misses the origin on this
closed interval stays a positive distance away. Letting $r$ shrink to zero
therefore gives a positive probability of hitting the origin before $S$.

If three free fractional Brownian points are considered, at the first meeting of a given pair its two paths determine the time and place, the third vortex is independent of these paths and has a density at that positive time, therefore a first collision is almost surely binary.

Now let us discuss why including the vortex velocity field in the dynamics can not change this probabilistic fact. 
Consider two close vortices $X_i,X_j$, with the third being at a distance $r$ and thus contributing a speed proportional to $1/r$.
Its $p$th power is integrable near the origin in the plane for $p<2$, since
$\int_0^1 r^{1-p}\dd r=1/(2-p)$. At time $t$ each coordinate of the free separation
has standard deviation $\sqrt{2}\eps t^\HH$. Rescaling the Gaussian by this factor gives
\begin{equation*}
 \E\int_0^S |X_i(t)-X_j(t)|^{-p}\dd t
 \le C\int_0^S t^{-\HH p}\dd t<\infty ,
\end{equation*}
because $\HH p<1$. Summing over the three pairs shows that the $p$th power of the
full vortex velocity has finite time integral almost surely. To add the drift by a change of probability law, it suffices that this time integral be finite for some $p>1/(1-\HH)$
(Appendix~\ref{app:noise}). We can choose
\begin{equation}
 \frac{1}{1-\HH}<p<2.
 \label{eq:control-range}
\end{equation}
A localized fractional Girsanov transformation (exponential tilt of the probability distribution over paths) can therefore add the vortex drift without changing which localized events have zero probability~\cite{NS}. In particular, it preserves positive probability of the free binary-collision event and both requirements in Eq.~\eqref{eq:control-range} can hold exactly when $\HH<1/2$.

\section{Zero-noise selection for \texorpdfstring{$\HH\geq1/2$}{H >= 1/2}}
\label{sec:zero}

We now fix $\HH\geq1/2$, so that the perturbed trajectories are almost surely
global and collision-free, and an initial configuration whose deterministic evolution collapses at time $T$.
We consider the same initial configuration and the same realization of the noise
in Eq.~\eqref{eq:model} for every $\eps>0$, and we study the system after the
deterministic collapse time in the limit $\eps\to0$.
The analysis consists of three steps.
First, we introduce coordinates ``centered'' on the self-similar collapse,
which separate the size, the shape and the orientation of the vortex triangle:
in these coordinates the collapse is an unstable equilibrium of the shape dynamics,
and the possible bursts are stable ones.
We then show that the noise accumulated during the approach to collapse
produces a small Gaussian angular impulse, whose sign decides along which route
the shape leaves the unstable equilibrium.
Finally, we show that the magnitude of the same Gaussian variable decides how close
to the collision point the triangle gets before turning away, and thus
how many rotations it performs before bursting out.
Details of the deterministic mechanics of vortices are given in Appendix~\ref{app:mechanics},
and complete derivations of the zero-noise limit in Appendix~\ref{app:zero}.

\subsection{Coordinates for deterministic collapse}

Let us identify the plane with $\C$, so that $J$ is multiplication by $i$,
and remove translations by considering relative positions,
\begin{equation}
 q=X_2-X_1,\qquad p=X_3-X_1,\qquad Z=(q,p)\in\C^2.
 \label{eq:relative}
\end{equation}
The deterministic system \eqref{d:vortices} then becomes $\dot Z=F(Z)$, where
\begin{align}
 F_q&=(\gamma_1+\gamma_2)K(q)
      +\gamma_3\{K(q-p)+K(p)\},\nonumber\\
 F_p&=(\gamma_1+\gamma_3)K(p)
      +\gamma_2\{K(p-q)+K(q)\}.
 \label{eq:relative-field}
\end{align}
On pairs $Z=(q,p)$, the operator $J$ acts componentwise, and we denote by $R_\theta$
the simultaneous rotation of $q$ and $p$ by the angle $\theta$,
that is the multiplication of both components by $e^{i\theta}$.

Elementary symmetries of the system provide its conserved quantities.
Besides the Hamiltonian
\begin{equation*}
      H=-\frac{1}{2\pi}\sum_{i<k}\gamma_i\gamma_k
                    \log|X_i-X_k|,
\end{equation*}
invariance under rotations gives conservation of the angular impulse
\begin{equation}\label{eq:invariants}
      I=\sum_{i<k}\gamma_i\gamma_k|X_i-X_k|^2
      =\Gamma_{\rm tot}\sum_i\gamma_i|X_i-C|^2,
\end{equation}
and invariance under translations gives conservation of the weighted center
$C=\Gamma_{\rm tot}^{-1}\sum_i\gamma_iX_i$,
about which the impulse is computed in the second expression.
Both $H$ and $I$ only depend on the relative positions $Z$.
In the stochastic system \eqref{eq:model}, internal interactions cancel in the motion of the center,
so that $C^\eps(t)=C(0)+\eps\Gamma_{\rm tot}^{-1}\sum_i\gamma_iB_i^\HH(t)$
is displaced by a quantity vanishing in probability on every fixed time interval,
and we can focus on the relative motion.

The vortex velocity scales as the inverse of length,
that is the field $F$ is homogeneous of degree $-1$.
Scaling a configuration by a factor $\lambda>0$ multiplies $I$ by $\lambda^2$
and shifts $H$ by $-\Gamma_{\rm c}\log\lambda/(2\pi)$,
therefore a self-similar motion with changing scale is only possible if
$\Gamma_{\rm c}=0$ and $I=0$: this is the origin of condition \eqref{eq:circulations}.
Under this condition, consider a collision-free profile $\bar z\in\C^2$ such that
$F(\bar z)=-\bar z/2+\omega J\bar z$ for some real $\omega$.
Homogeneity and rotation invariance of $F$ show that,
for every $T>0$ and every angle $\theta_0$,
\begin{equation}
 z^0(t)=\sqrt{T-t}\,
 R_{\theta_0+\omega\log[T/(T-t)]}\bar z,
 \qquad 0\leq t<T,
 \label{eq:collapse}
\end{equation}
is a solution in which the triangle shrinks self-similarly to a point at time $T$,
while its angular velocity $\omega/(T-t)$ diverges and it performs infinitely many rotations.
All collapsing evolutions are of this form, and their angular velocity $\omega$ never vanishes
(see Appendix~\ref{app:mechanics}).

The mirror image of a collapse, run backward in time, is a burst:
the velocities of a reflected configuration are the reflected velocities
with opposite sign, $F(z^*)=-F(z)^*$, so that $t\mapsto Z(2T-t)^*$ solves the deterministic equation
whenever $Z$ does.
Together with rotation invariance, this shows that for every constant angle $\vartheta$
the burst
\begin{equation}
 Z_+(t)=\sqrt{t-T}\,
 R_{\vartheta+\omega\log[(t-T)/T]}\bar z^{*},
 \qquad t>T,
 \label{eq:reflected-burst}
\end{equation}
is a solution, which can be joined continuously to the collapse \eqref{eq:collapse} at $Z(T)=0$.
The deterministic dynamics therefore does not prescribe how the vortices leave the collision point:
the orientation $\vartheta$ is arbitrary and, as we shall see, depending on the energy
an outgoing shape other than the mirror image $\bar z^*$ may also be available.
This is the nonuniqueness that the vanishing noise resolves in a probabilistic way.

In order to describe perturbations of these motions,
we separate the size, the orientation and the shape of the triangle.
Up to a change of $\theta_0$, we can assume that the first component of the profile $\bar z$
is a positive real number $L$.
Every collision-free configuration has the form
\begin{equation}
 Z=\rho R_\theta\iota(u),\quad
 \iota(u)=L(1,u),\quad
 u=\frac pq,\quad \rho=\frac{|q|}{L},
 \label{eq:coordinates}
\end{equation}
where the orientation $\theta=\arg q$ is defined modulo $2\pi$.
The complex number $u$ describes the labeled triangle up to translation, rotation and positive scale:
real values of $u$ correspond to collinear configurations, complex conjugation $u\mapsto u^*$
to mirror reflection, and the values $u=0$ and $u=1$, together with the limit $u\to\infty$,
to binary collisions.
The collapsing profile is $\bar z=\iota(u_-)$ for a shape $u_-$, so that $\rho=1$ on it.

Since velocities scale as inverse lengths, interaction times scale as squared lengths:
a pair of vortices at distance $\rho$ completes a rotation in a time proportional to $\rho^2$.
It is therefore natural to count time in units of the local interaction time,
\begin{equation}
 \dd s=\frac{\dd t}{\rho^2},
 \label{eq:intrinsic-time}
\end{equation}
and in this intrinsic time direct substitution in $\dot Z=F(Z)$ gives the nonsingular reduced equations
\begin{equation}
 \begin{aligned}
 \frac{\dd\log\rho}{\dd s}&=A(u),&
 \frac{\dd u}{\dd s}&=b(u),\\
 \frac{\dd\theta}{\dd s}&=\Omega(u),&
 \frac{\dd t}{\dd s}&=\rho^2,
 \end{aligned}
 \label{eq:reduced}
\end{equation}
where
\begin{align}
 A(u)+i\Omega(u)&=L^{-2}F_q(1,u),\nonumber\\
 b(u)&=L^{-2}\{F_p(1,u)-uF_q(1,u)\}.
 \label{eq:drifts}
\end{align}
The function $A$ measures contraction or expansion per unit of intrinsic time,
$\Omega$ measures rotation, and $b$ changes the shape;
equivalently, $\dd(\rho^2)/\dd t=2A(u)$.
The coefficients of Eq.~\eqref{eq:reduced} only depend on the shape:
the shape evolves autonomously, and size and orientation are obtained from it by integration.

On the collapse \eqref{eq:collapse}, the shape is constant, $u=u_-$,
with $A(u_-)=-1/2$ and $\Omega(u_-)=\omega$, and
\begin{equation}
 \rho^2=T-t,\qquad s=\log\frac{T}{T-t}.
 \label{eq:infinite-clock}
\end{equation}
The finite physical time interval before $T$ thus corresponds to an \emph{infinite}
interval of intrinsic time, in which the triangle performs infinitely many rotations.
This is the source of singular amplification:
however short the physical time left before collision, the dynamics still has
arbitrarily many interaction times in which to amplify a small perturbation.

Let us now express the conserved quantities in these coordinates.
Because of Eq.~\eqref{eq:circulations} the Hamiltonian is invariant under scaling,
and setting $h(u)=H(\iota(u))$ and $j(u)=I(\iota(u))$ we have
\begin{equation}
 H(Z)=h(u),\qquad I(Z)=\rho^2j(u),
 \label{eq:impulse-factor}
\end{equation}
with
\begin{align}
 h(u)&=-\frac{\gamma_3}{2\pi}
       \{\gamma_1\log|u|+\gamma_2\log|u-1|\},\nonumber\\
 j(u)&=L^2\{\gamma_1\gamma_2+\gamma_1\gamma_3|u|^2
                         +\gamma_2\gamma_3|u-1|^2\}.
 \label{eq:shape-invariants}
\end{align}
Conservation of $H$ and $I$ is reflected in a factorization of the reduced field,
\begin{equation}
 b(u)=-\frac{j(u)}{L^4\gamma_1\gamma_2\gamma_3}J\nabla h(u),
 \qquad
 \frac{\dd j}{\dd s}=-2A(u)j,
 \label{eq:factorization}
\end{equation}
where the gradient and $J$ act on the two-dimensional shape plane.
The factor $J\nabla h$ means that the shape moves \emph{along} a contour of the energy $h$,
and the factor $j$ means that this motion stops where $j=0$ and reverses its direction across this set.
The second identity expresses conservation of $I=\rho^2j$:
as the triangle shrinks, $j$ must grow in the same proportion as $\rho^2$ decreases.

\begin{figure}[!t]
 \centering
 \includegraphics[width=\columnwidth]{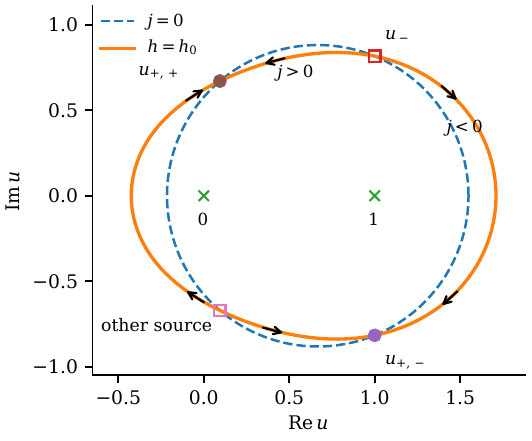}
 \caption{Selection in the reduced shape plane. The dashed circle is $j=0$; the solid curve is the incoming energy contour. Arrows show the deterministic shape flow. Open squares are collapsing equilibria and filled circles are expanding equilibria. From the marked incoming shape $u_-$, positive impulse follows the inner arc to $u_{+,+}$; negative impulse follows the outer arc to $u_{+,-}=u_-^{*}$. The plot uses $(\gamma_1,\gamma_2,\gamma_3)=(1,2,-2/3)$ and $u_-=1+i\sqrt{2/3}$.}
 \label{fig:regular}
\end{figure}

The set $j=0$ is the circle
\begin{equation}
 \left|u-\frac{\gamma_2}{\gamma_1+\gamma_2}\right|^2
 =\frac{\gamma_1^2+\gamma_1\gamma_2+\gamma_2^2}
        {(\gamma_1+\gamma_2)^2},
 \label{eq:equilibrium-circle}
\end{equation}
and by Eq.~\eqref{eq:factorization} each of its points is an equilibrium of the shape dynamics,
that is a configuration moving self-similarly.
Its noncollinear, nonequilateral points describe self-similar contraction where $A<0$
and self-similar expansion where $A>0$,
whereas at collinear and equilateral points $A=0$,
and the configuration rotates rigidly as a relative equilibrium.
Mirror reflection maps the circle into itself, preserving $h$ and $j$ and reversing the sign of $A$,
so that it exchanges collapses and bursts.
On a contour $h=h_0$, the intersections with this circle at which $A<0$ give the
collapses and those at which $A>0$ give the bursts (Fig.~\ref{fig:regular}).

Near a collapsing shape $u_-$ of energy $h_0=h(u_-)$, the functions $h$ and $j$
can be used as local coordinates, and on the contour $h=h_0$
Eq.~\eqref{eq:factorization} becomes, to first order,
\begin{equation}
 \frac{\dd j}{\dd s}=j+O(j^2).
 \label{eq:unstable}
\end{equation}
The collapsing shape is thus an unstable equilibrium:
the exact collapse sits at $j=0$, any small nonzero value of $j$ grows exponentially in intrinsic time,
and its sign selects one of the two directions in which the shape can leave $u_-$ along the energy contour.
Bursts, on the other hand, are attracting, since $A>0$ makes $j$ decay.

Let $s_-<s_+$ be the two real points of the circle $j=0$, and write
$h_{\min}=\min\{h(s_-),h(s_+)\}$ and $h_{\rm c}=\max\{h(s_-),h(s_+)\}$.
On each semicircle from $s_-$ to $s_+$, the energy increases strictly to its
maximum $0$ at the equilateral shape and then decreases strictly to $h(s_+)$.
For $h_0\ge h_{\min}$ the contour $h=h_0$ is a single smooth closed curve
(Appendix~\ref{app:classification}). In decreasing order of energy, its
intersections with $j=0$ and the orbits between them are as follows.
\begin{itemize}
      \item For $h_0>0$ there is no intersection. At $h_0=0$ there are two
      quadratic tangencies at the equilateral relative equilibria
      $e_\pm=(1\pm i\sqrt{3})/2$, with which we are not concerned here since their zero-noise limit is trivial.
      \item For $h_{\rm c}<h_0<0$ there are four transverse intersections.
      Two collapsing shapes alternate along the contour with two bursts, their
      mirror images. The two arcs leaving either collapse $u_-$ approach
      distinct bursts, one of them $u_-^*$ (Fig.~\ref{fig:regular}).
      \item At $h_0=h_{\rm c}>h_{\min}$ there are three intersections.
      The contour crosses the circle at a collapse $u_-$ and its reflected
      burst $u_-^*$, and is tangent at the collinear relative equilibrium
      $u_{\rm c}$ of higher energy. The $j<0$ orbit goes from $u_-$ to $u_-^*$.
      On the $j>0$ side, one orbit goes from $u_-$ to $u_{\rm c}$ and a
      separate orbit goes from $u_{\rm c}$ to $u_-^*$ (Fig.~\ref{fig:exceptional}).
      \item For $h_{\min}<h_0<h_{\rm c}$ there are two transverse intersections,
      the collapse $u_-$ and its reflected burst $u_-^*$. Both arcs leaving
      $u_-$ approach $u_-^*$, one in $j>0$ and the other in $j<0$.
\end{itemize}
At $h_0=h_{\min}$ the only intersections are tangencies at the collinear
points of minimum energy, one if $h_{\min}<h_{\rm c}$ and both if
$h_{\min}=h_{\rm c}$. Below $h_{\min}$ there is no intersection.
Thus, when the two collinear energies coincide, every level carrying a
collapse has four transverse intersections.

We call a collapse \emph{regular} if both outgoing arcs approach bursts.
We denote these bursts by $u_{+,\sigma}$, where $\sigma=\pm1$ is the sign of
$j$ along the arc, and their expansion rates by $A_{+,\sigma}:=A(u_{+,\sigma})>0$.
The collapse on the three-intersection level is the unique \emph{exceptional}
collapse when the collinear energies differ (Section~\ref{sec:exceptional}).

\subsection{Accumulating noise before collapse}

Deterministic collapses have zero angular impulse,
and the first effect of the noise is to break this constraint.
In the relative coordinates \eqref{eq:relative} the noises acting on $q$ and $p$ are correlated,
because both contain $-B_1^\HH$, and their covariance factorizes as $R_\HH(s,t)Q$,
with the time dependence \eqref{eq:covariance} of fractional Brownian motion and
\begin{equation}
 Q=\begin{pmatrix}2I_2&I_2\\ I_2&2I_2\end{pmatrix}.
 \label{eq:relative-covariance}
\end{equation}
The relative equation can thus be written with additive forcing $\eps Q^{1/2} W^\HH$,
where $W^\HH$ has four independent standard fractional Brownian coordinates.

Since the deterministic drift preserves $I$, only the forcing changes its value.
For $\HH>1/2$ the ordinary chain rule, in its pathwise integral form, gives
$\dd I=\eps\nabla I(Z^\eps)^{\mathsf T}Q^{1/2}\dd W^\HH$,
and for Brownian forcing the same identity holds in the It\^o sense,
because the second-order correction $4\eps^2\Gamma_{\rm c}\dd t$ vanishes by Eq.~\eqref{eq:circulations}.
To leading order in $\eps$, the impulse is therefore obtained by evaluating
its coupling to the noise along the deterministic collapse $z^0$.
Define the deterministic row vector
\begin{equation*}
      k(t)=\nabla I(z^0(t))^{\mathsf T}Q^{1/2}, \quad 0\leq t<T, \qquad k(T)=0,
\end{equation*}
and the scalar random variable
\begin{equation}
 G_\HH=\frac1T\int_0^T k(t)\dd W_t^\HH
       =-\frac1T\int_0^T k'(t)W_t^\HH\dd t.
 \label{eq:seed}
\end{equation}
Since $I$ is quadratic and $|z^0(t)|$ is proportional to $\sqrt{T-t}$,
one has $|k(t)|=O(\sqrt{T-t})$ and $|k'(t)|=O((T-t)^{-1/2})$,
in spite of the infinitely many rotations in Eq.~\eqref{eq:collapse}.
The integration by parts in Eq.~\eqref{eq:seed} thus defines $G_\HH$
without any ambiguity at the singular time $T$.

For each fixed $t<T$, linearization of the dynamics around $z^0$ gives
\begin{equation}
 \frac{I(Z^\eps(t))}{\eps}\longrightarrow
       \int_0^t k(r)\dd W_r^\HH,
 \label{eq:incoming-linearization}
\end{equation}
and the right-hand side tends to $TG_\HH$ as $t\uparrow T$.
Strictly speaking, the linearization cannot be used up to time $T$ where the deterministic trajectory reaches the singularity, but uniform passage estimates (Appendix~\ref{app:passage})
extend it up to the region where the perturbed trajectory turns away from the collapse.
The impulse carried through this turning region is
\begin{equation}
 I_{\rm match}=\eps T G_\HH+\op(\eps),
 \label{eq:matching-impulse}
\end{equation}
where $\op(\eps)$ denotes an error whose ratio to $\eps$ vanishes in probability.
After the burst, the noise keeps producing fluctuations of $I$ of order $\eps$,
which however do not change the leading behavior of the expanding triangle
once it has become large.

The variable $G_\HH$ is a linear functional of the Gaussian noise and therefore a centered Gaussian variable $N(0,V_\HH)$, and its variance $V_\HH$ is strictly positive because the noise covariance is nondegenerate and $\nabla I$ does not vanish on the collapsing orbit.
Hence
\begin{equation}
 \Prob(G_\HH>0)=\Prob(G_\HH<0)=\frac12,
 \label{eq:gaussian-sign}
\end{equation}
and the sign of $G_\HH$ is independent of its absolute value.
Let us stress the fact that the equal probabilities is a symmetry due to the Gaussian nature of the perturbation and not a geometric one. 
The variance depends on the temporal correlations of the noise: for Brownian forcing
\begin{equation*}
      V_{1/2}=T^{-2}\int_0^T|k(t)|^2\dd t
=|\nabla I(\bar z)^{\mathsf T}Q^{1/2}|^2/2,
\end{equation*}
while for $\HH>1/2$,
\begin{equation}
 V_\HH=\frac{\HH(2\HH-1)}{T^2}
 \int_0^T\!\!\int_0^T k(s)k(t)^{\mathsf T}
                  |t-s|^{2\HH-2}\dd s\dd t,
 \label{eq:variance}
\end{equation}
which is evaluated explicitly in Appendix~\ref{app:gaussian}.

We can now determine the size at which the triangle turns away from the collapse.
Inserting Eq.~\eqref{eq:matching-impulse} into $I=\rho^2j(u)$,
we see that the shape is displaced from $u_-$ by an amount of order one,
that is with $|j|$ of order one, when
\begin{equation}
 \rho_{\rm match}^2\asymp\eps T|G_\HH|.
 \label{eq:matching-scale}
\end{equation}
For a typical value of $G_\HH$ the triangle thus turns away from collapse
when its size is of order $\sqrt\eps$, much larger than the displacements
of order $\eps$ directly produced by the additive forcing.
Since $\dd t=\rho^2\dd s$, a fixed portion of the route from $u_-$ to the outgoing shape
is covered in a physical time of order $\eps$, and the turning happens at times converging to $T$.

This also explains why the noise acting during the turning is irrelevant.
Over a time interval of length $O(\eps)$, the forcing $\eps W^\HH$ has increments
of root-mean-square size $O(\eps^{1+\HH})$, negligible with respect to
the size $\sqrt\eps$ of the triangle.
A balance between the noise increments immediately before $T$ and the collapsing radius
would therefore miss the mechanism: the decisive perturbation is the impulse accumulated
during the whole approach, whose effect on the shape is then amplified by the
deterministic dynamics near collision.

The separation between accumulation of impulse and deterministic amplification
can be made precise by a pathwise argument.
For a fixed continuous driving path $w$, the translated trajectory $Y^\eps=Z^\eps-\eps Q^{1/2} w$
solves the ordinary differential equation $\dot Y^\eps=F(Y^\eps+\eps Q^{1/2} w)$.
As long as the shape stays in a compact collision-free region, homogeneity of $F$ shows that
the reduced equations \eqref{eq:reduced} for $Y^\eps$ are perturbed by errors of order
$\eps\|Q^{1/2} w\|_\infty/\rho$ per unit of intrinsic time.
The passage lasts a time of order $|\log\eps|$ in this clock but, since $\rho$ first decreases
and then increases geometrically in intrinsic time, the integrated error is dominated
by the smallest radius, of order $\sqrt\eps$, and it is only $O(\sqrt\eps)$ in total.
Once the value of $G_\HH$ is fixed, the passage through the singularity is therefore
deterministic at leading order (see Appendix~\ref{app:passage}, notice also that this argument does not require Markovianity, which is available only in the Brownian case).

\subsection{Renormalizing logarithmic rotations}
\begin{figure}[!t]
 \centering
 \includegraphics[width=\columnwidth]{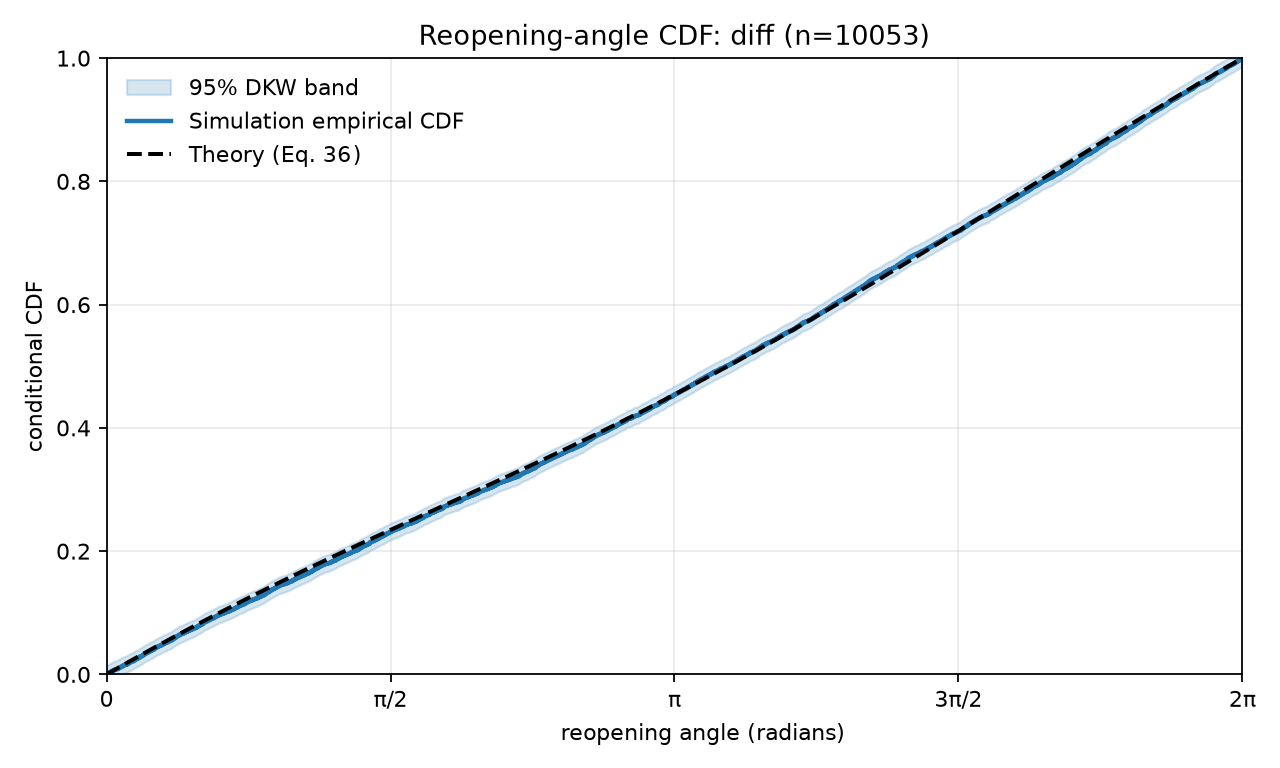}
\includegraphics[width=\columnwidth]{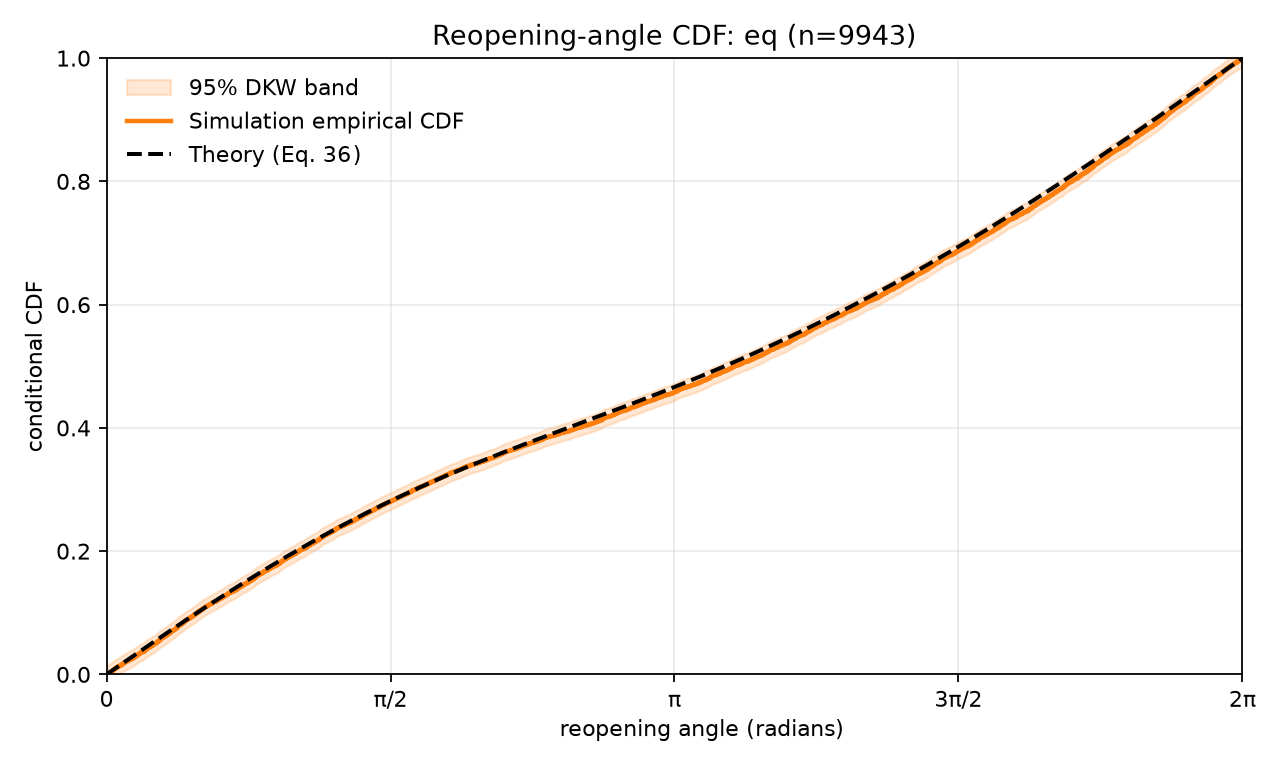}
 \caption{Empirical and theoretical cumulative distributions of the phase $\Phi_\sigma^\eps(t)$ in the two-classes case under Brownian forcing. The solid blue and red curves are the empirical CDF of the $\Phi_\sigma^\eps(t)$ for one of the three vortices about the collapse point, reduced modulo \(2\pi\), from \(20000\) independent realizations. Angles are sampled at the first recorded time after \(t>T\). The dashed black curves are the asymptotic prediction from equation~\eqref{eq:phase}, evaluated at the same time \(t\) with effective noise amplitude \(\varepsilon_{\mathrm{eff}}=6\times10^{-5}\), without fitting. Shading indicates a 95\% simultaneous DKW confidence band for this conditional distribution. The initial position and intensity of vorticity are the same as in \cite{GRV}.}
\label{fig:ang_diff_eq}
\end{figure}

The sign of $G_\HH$ selects the outgoing shape, but it does not select the orientation
of the outgoing triangle. The latter depends on the magnitude $|G_\HH|$, which sets how deep into the shrinking scales the triangle travels before turning away, and thus how many rotations it performs.

The rotation accumulated before and after the turning can be read from the self-similar motions.
On the incoming collapse, Eq.~\eqref{eq:infinite-clock} gives
$\theta+\omega\log\rho^2=\theta_0+\omega\log T$,
so that the angle accumulated when the triangle reaches the turning scale
contains the term $-\omega\log\rho_{\rm match}^2$.
Near an outgoing burst $u_{+,\sigma}$ the triangle instead expands self-similarly,
with $\dd\theta/\dd\log\rho^2=\nu_{+,\sigma}$, where
\begin{equation}
 \nu_{+,\sigma}=\frac{\Omega(u_{+,\sigma})}{2A_{+,\sigma}},
 \label{eq:nu}
\end{equation}
so that expansion from the turning scale to the size $\rho(t)$ observed at time $t$
adds the angle $\nu_{+,\sigma}\log[\rho(t)^2/\rho_{\rm match}^2]$.
In total, the coefficient of $\log\rho_{\rm match}^2$ in the orientation is
\begin{equation}
 \kappa_\sigma=-\omega-\nu_{+,\sigma}.
 \label{eq:kappa}
\end{equation}
Both $\omega$ and $\nu_{+,\sigma}$ have the sign of $\Gamma_{\rm tot}$ (Appendix~\ref{app:phase}),
hence $\kappa_\sigma\neq0$.
In other words, the triangle rotates in the same sense while contracting and while expanding,
so that a closer approach adds windings on both sides of the turning region,
and the two contributions cannot cancel.

After the collapse $\rho(t)^2\simeq2A_{+,\sigma}(t-T)$, and $\rho_{\rm match}^2$
is proportional to $\eps|G_\HH|$ by Eq.~\eqref{eq:matching-scale}.
Combining the two logarithmic contributions thus yields the leading phase
\begin{align}
 \Phi_\sigma^\eps(t)
 &=\theta_0+\beta_\sigma
 +\nu_{+,\sigma}\log\frac{2A_{+,\sigma}(t-T)}{T}\nonumber\\
 &\quad+\kappa_\sigma\bigl(\log\eps+\log|G_\HH|\bigr),
 \label{eq:phase}
\end{align}
which therefore requires the subtraction of the divergent term $\kappa_\sigma \log \eps$ in order to study its convergence to a probability distribution.
In Figure~\ref{fig:ang_diff_eq}, we show the empirical and theoretical cumulative distributions of the phase $\Phi_\sigma^\eps(t)$ in the two-classes case, for both distinct and coinciding outgoing shapes.

In the latter expression, the phase $\beta_\sigma$ is acquired along the route from $u_-$ to $u_{+,\sigma}$, and it is a deterministic geometric constant computable from the collapse.
It is obtained by subtracting from the rotation the self-similar windings at the two ends of the route:
on the incoming part $\theta+\omega\log\rho^2$ varies at rate $\Omega+2\omega A$,
and on the outgoing part $\theta-\nu_{+,\sigma}\log\rho^2$ varies at rate $\Omega-2\nu_{+,\sigma}A$.
Each of these rates vanishes at the corresponding endpoint,
so that their integrals along the route converge,
although the total winding diverges (Appendix~\ref{app:phase}).

For a regular collapse, the complete leading relative trajectory after collapse is
\begin{equation}
 Z^\eps(t)=\sqrt{2A_{+,\sigma}(t-T)}\,
 R_{\Phi_\sigma^\eps(t)}\iota(u_{+,\sigma})+o_{\Prob}(1)
 \label{eq:path-law}
\end{equation}
where $\sigma=\sgn G_\HH$ and the error tends to zero uniformly on every compact time interval strictly after $T$,
in fact almost surely for the common realization of the noise used for all $\eps$
(Theorem~\ref{z:regular}).
The approximation can be made uniform on intervals containing $T$ by including
the incoming collapse and the value zero at $T$ (Appendix~\ref{app:regular-selection}),
so that Eq.~\eqref{eq:path-law} describes the whole selected trajectory,
and not only its distribution at a fixed time.

The Gaussian variable $G_\HH$ thus plays two distinct roles:
its \emph{sign} selects the outgoing shape, and its \emph{magnitude} shifts the orientation.
On a branch ending at the mirror image $u_-^*$ one has $A_{+,\sigma}=1/2$ and $\nu_{+,\sigma}=\omega$,
so that the coefficient takes the particularly simple value $\kappa_\sigma=-2\omega$.

The shape forgets the magnitude of the impulse, and Eq.~\eqref{eq:path-law} gives,
at every fixed $t>T$,
\begin{equation}
 \Law(u(Z^\eps(t)))\Longrightarrow
 \tfrac12\delta_{u_{+,+}}+\tfrac12\delta_{u_{+,-}}.
 \label{eq:shape-law}
\end{equation}
When the two endpoints coincide, the right-hand side is a single shape,
but the vortex configuration is still random because of its orientation.

Let us now discuss the orientation on a given branch.
After subtracting the deterministic terms in the first line of Eq.~\eqref{eq:phase}
and the rotation $\kappa_\sigma\log\eps$, the remaining angle has the fixed distribution
$\mu_{\kappa_\sigma,V_\HH}$, where
\begin{equation}
 \mu_{\kappa_\sigma,V_\HH}=\Law\bigl(\kappa_\sigma\log|G_\HH|\bmod2\pi\bigr),
 \qquad G_\HH\sim\Nsc(0,V_\HH).
 \label{eq:angular-law}
\end{equation}
This distribution has a smooth, strictly positive and non-uniform density on the circle:
the first angular Fourier coefficient has modulus
$\bigl[\cosh(\pi\kappa/2)\bigr]^{-1/2}$, which can be small for large $|\kappa|$ but it stays positive as $\eps\to0$.
On each branch, along any sequence $\eps_m\to0$ for which both phases $\kappa_\sigma\log\eps_m$
converge modulo $2\pi$, the laws of the paths converge to the corresponding mixture of
randomly rotated bursts, and every subsequential limit is obtained in this way (Appendix~\ref{app:angular}).
If the two coefficients differ, the mixture need not have a common logarithmic period,
and the pairs of limiting phases are the accumulation points of
$(\kappa_+\log\eps,\kappa_-\log\eps)$ on the torus:
unless this motion is dense, the two phases cannot be chosen independently.
In particular, the law of the vortex positions has no limit at any fixed $t>T$.
When the two outgoing shapes differ, each branch can be isolated by observing the shape.
When they coincide, both coefficients equal $-2\omega$, and the equal mixture of the two
conditional angular laws, rotated with respect to each other, is still not uniform,
since cancelling its first Fourier coefficient forces the second one to be nonzero.

The dependence on the Hurst index is particularly simple.
Writing $G_\HH=\sqrt{V_\HH}\,N$ in distribution, with $N$ a standard Gaussian variable, gives
\begin{equation}
 \kappa_\sigma\log|G_\HH|
 =\kappa_\sigma\log|N|
   +\frac{\kappa_\sigma}{2}\log V_\HH,
 \label{eq:hurst}
\end{equation}
so that the temporal correlations of the noise change the conditional angular law
on each branch only by a deterministic rotation.
The moduli of its Fourier coefficients, the probabilities of the branches, and the possible
outgoing shapes do not depend on $\HH$.
This is a \emph{conditional} universality within the family of fractional Gaussian perturbations
we consider: when $\kappa_+\neq\kappa_-$, a change of $\HH$ rotates the two branches
by different angles, and other regularizations or perturbation ensembles may influence the result.

\subsection{An exceptional tangency: expansion or macroscopic coalescence}
\label{sec:exceptional}

\begin{figure}[!t]
 \centering
 \includegraphics[width=\columnwidth]{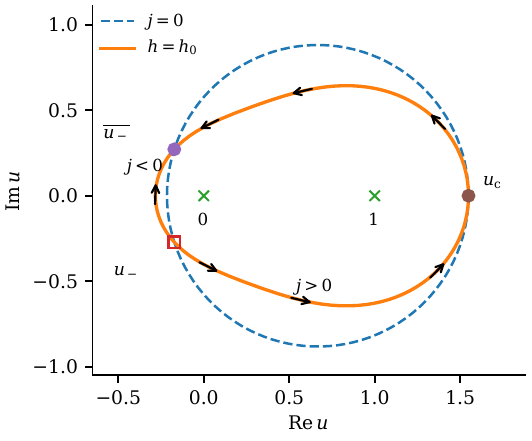}
 \caption{The exceptional geometry for the same circulations as in Fig.~\ref{fig:regular}. The energy contour is tangent to $j=0$ at the collinear equilibrium $u_{\rm c}$. The incoming shape is approximately $-0.17233-0.27176i$. Its negative-impulse route reaches the reflected burst; its positive-impulse route approaches $u_{\rm c}$ and does not cross it in finite intrinsic time. The arrows on the upper positive-$j$ arc describe the separate orbit leaving $u_{\rm c}$, not a continuation through it. The tangency changes the growth law from $\rho^2\propto t-T$ to $\rho^3\propto\sqrt I\,(t-T)$.}
 \label{fig:exceptional}
\end{figure}

The Gaussian selection mechanism is unchanged when the energy contour is tangent
to the circle $j=0$, but the physical outcome changes dramatically.
Let $s_-$ and $s_+$ be the real points of the circle \eqref{eq:equilibrium-circle},
which describe collinear relative equilibria, and let
$h_{\rm c}=\max\{h(s_-),h(s_+)\}$.
Unless the two collinear energies coincide, there is exactly one collapsing shape
with energy $h_{\rm c}$ (Appendix~\ref{app:classification}),
and when they coincide there is none.
For this exceptional shape, the route followed for negative impulse ends at the mirror image,
as in the regular case, while the route followed for positive impulse tends to the collinear
equilibrium $u_{\rm c}$ of energy $h_{\rm c}$, where $A(u_{\rm c})=0$,
without reaching it in finite intrinsic time (Fig.~\ref{fig:exceptional}).

At a regular burst the energy contour crosses the circle $j=0$ transversally,
the shape converges exponentially fast in intrinsic time, and the triangle expands
at the self-similar rate $A_{+,\sigma}>0$.
At $u_{\rm c}$ the two curves instead are quadratically tangent:
in the local coordinates $y=\operatorname{Im}u$ and $j$ one has
\begin{align}
 h-h_{\rm c}&=cy^2-dj+O(y^4+|j|y^2+j^2),\nonumber\\
 A(u)&=ay+O(|y|^3+|j||y|),
 \label{eq:tangency}
\end{align}
where $c,d>0$, $a\ne0$, and the side from which the shape arrives has $ay>0$.
On the exceptional energy contour $j\simeq(c/d)y^2$,
so that the expansion rate $A\simeq|a||y|$ vanishes as $j\to0$.
As the triangle grows, conservation of $I=\rho^2j$ makes $j$ decrease,
the shape gets closer to $u_{\rm c}$, and the expansion slows down.
Quantitatively,
\begin{equation}
 \rho A\simeq |a|\sqrt{\frac{dI}{c}},\qquad
 \frac{\dd\rho^3}{\dd t}=3\rho A
       \simeq3|a|\sqrt{\frac{dI}{c}},
 \label{eq:cubic-growth}
\end{equation}
so that the cube of the radius, rather than its square, grows linearly in physical time,
at a rate vanishing with the impulse.

Substituting the positive Gaussian impulse $I\simeq\eps TG_\HH$
and controlling the passage uniformly yields,
\begin{equation}
 u(Z^\eps(t))\longrightarrow u_{\rm c},\quad
 \frac{\rho(Z^\eps(t))^6}{\eps}
 \longrightarrow9T G_\HH\frac{a^2d}{c}(t-T)^2,
 \label{eq:exceptional-scale}
\end{equation}
in probability on the event $G_\HH>0$, uniformly on compact time intervals after $T$.
The size of the triangle is thus of order $\eps^{1/6}(t-T)^{1/3}$,
and it vanishes at every fixed time after collapse:
on the positive branch, the vortices remain macroscopically coalesced.
On the negative branch they instead burst out along the mirror image of the collapse,
with a random orientation as in the regular case and coefficient $\kappa_-=-2\omega$.

The greater sensitivity of this case requires sharper estimates than
the convergence of the energy to $h_{\rm c}$ to be made fully rigorous.
At the scale \eqref{eq:exceptional-scale} one has $j=O(\eps^{2/3})$ and $y=O(\eps^{1/3})$,
so that, in order to preserve the balance between the two leading terms of $h-h_{\rm c}$
in Eq.~\eqref{eq:tangency}, the energy error must be $\op(\eps^{2/3})$,
while the impulse error must be $\op(\eps)$.
These estimates are proved in Appendix~\ref{app:exceptional} for every $\HH\geq1/2$,
and they ensure that the outcome is decided by the same Gaussian variable $G_\HH$,
rather than by a further uncontrolled fluctuation.

Half of the limiting ensemble therefore remains at the deterministic collapse point,
and half bursts out of it.
Let us stress that every trajectory at positive noise is collision-free,
and that Eq.~\eqref{eq:exceptional-scale} does not describe a permanent arrest at fixed $\eps>0$:
coalescence only appears in the zero-noise limit, on fixed physical observation intervals,
and the limit is not a classical solution on the collision set.
The new exponent $1/6$ comes from the deterministic quadratic tangency.

This concludes the full characterization of the spontaneous stochasticity in this system.
For the reader's convenience, the zero-noise distribution over outcome classes in the regular and exceptional cases is summarized in Table~\ref{tab:class-distribution}.

\begin{table}[!t]
 \caption{Zero-noise class distribution for $1/2\leq\HH<1$. Intersections are distinct points of $\{h=h_0\}\cap\{j=0\}$, counting a tangency once. Collapse classes identify labeled configurations up to translation, rotation, and positive scale. The probabilities refer to macroscopic outcome classes, not to the angular law.}
 \label{tab:class-distribution}
 \centering
 \small
 \setlength{\tabcolsep}{3pt}
 \renewcommand{\arraystretch}{1.2}
 \begin{tabular}{@{}p{0.23\columnwidth}p{0.25\columnwidth}p{0.45\columnwidth}@{}}
  \hline\hline
  \raggedright Level-curve intersections & \raggedright Self-similar collapse classes & \raggedright Zero-noise class distribution \tabularnewline
  \hline
  \multicolumn{1}{c}{4} & \multicolumn{1}{c}{2} & \raggedright Uniform $(1/2,1/2)$ over two burst classes \tabularnewline
  \multicolumn{1}{c}{3} & \multicolumn{1}{c}{1} & \raggedright Uniform $(1/2,1/2)$ over burst and coalescence \tabularnewline
  \multicolumn{1}{c}{2} & \multicolumn{1}{c}{1} & \raggedright Trivial: one burst class with probability $1$ \tabularnewline
  \hline\hline
 \end{tabular}
\end{table}

\section{Conclusions}
\label{sec:conclusions}
 
We have given a complete and rigorous description of spontaneous stochasticity
at the collapse of three point vortices, in which every element is explicit:
the configurations that can emerge from the collapse,
the probabilities with which they are selected,
the distribution of their orientation, and its dependence on the vanishing perturbation.
While in turbulence models spontaneous stochasticity is supported by numerical
and renormalization group evidence~\cite{TBM,BMEG,EB},
here the limiting distributions can be derived analytically,
and proved for the whole family of fractional Gaussian perturbations with $\HH\geq1/2$.
 
The first part of our analysis identifies a sharp threshold for regularization by noise.
Forcing with $\HH\geq1/2$ almost surely prevents every collision,
collapsing initial configurations included,
whereas rougher forcing with $\HH<1/2$ fails to prevent the singularity,
and in fact causes with positive probability an earlier collision of two vortices.
Smallness and randomness of the perturbation are thus not sufficient to regularize the system,
and its temporal regularity also matters:
the threshold is the scaling at which the noise displacement during one rotation
of a close pair becomes comparable with its separation.
 
We explained how the vanishing noise selects the evolution after collapse.
The noise accumulated during the whole approach changes the angular impulse,
which vanishes on the deterministic collapse, by a small Gaussian amount $\eps TG_\HH$,
and the factorization $I=\rho^2j(u)$ amplifies this change into a macroscopic change of shape
when the triangle reaches a size of order $\sqrt\eps$.
The sign of $G_\HH$ decides along which route the shape leaves the unstable collapsing equilibrium,
and its magnitude decides how many rotations the triangle performs before bursting out.
All the zero-noise statistics follow:
the outgoing shapes are fixed by the conserved quantities,
the two routes are selected with probability exactly $1/2$, however different their geometry,
and the orientation has the explicit distribution \eqref{eq:angular-law}.
At the exceptional energy the same mechanism produces qualitatively different outcomes:
with probability $1/2$ the vortices burst out, and with probability $1/2$ they remain
coalesced on macroscopic time scales, their separation growing only as $\eps^{1/6}(t-T)^{1/3}$.

The overall picture is also rather robust. In the regular case the passage through the singularity can actually be controlled pathwise, for every continuous additive forcing with nonzero impulse functional (Appendix~\ref{app:passage}):
the outgoing shapes, the coefficients $\kappa_\sigma$ and the logarithmic form of the phase
are deterministic consequences of the geometry of the collapse,
and the model of the perturbation only enters through the law of a single scalar,
the accumulated impulse.
Within fractional Gaussian forcing, the Hurst index only rotates the conditional
angular distributions, leaving branch probabilities and Fourier moduli unchanged.
 
The law of the vortex positions has no zero-noise limit at any fixed time after collapse,
and this nonconvergence is itself a precise prediction:
on each branch the angular distribution rotates rigidly with $\log\eps$,
returning to itself whenever the noise amplitude is reduced by the factor $\exp[-2\pi/|\kappa_\sigma|]$, and it converges once this divergent rotation is renormalized.
We thus obtain a nonunique-law version of spontaneous stochasticity,
differing from a unique statistical selection in the laboratory frame~\cite{RSV},
in which an unbounded phase does not become uniformly distributed,
because decreasing $\eps$ shifts the random phase without broadening it.
Singular amplification, which creates spontaneous stochasticity in our study,
must therefore be distinguished from phase mixing, which can produce
a unique statistical selection in other singular systems~\cite{DMR}.
These facts fully explain the numerical observations of Ref.~\cite{GRV}, as observed in Figure~\ref{fig:ang_diff_eq}.
 
A similar structure appears in nonlinear wave collapse,
where continuations of the critical nonlinear Schr\"odinger equation have a definite
outgoing profile and a phase determined only along subsequences of the vanishing
regularization~\cite{FK}, and collapsing optical beams display a strong sensitivity
of the post-collapse phase to input-power fluctuations~\cite{Shim};
see also the recent work~\cite{Ruff} on collapsing wave turbulence.
In both settings a symmetry leaves the profile unchanged, and a clock running
at a rate proportional to the inverse squared length turns a small uncertainty
on how close the evolution gets to the singularity into an unbounded phase.

\begin{acknowledgments}

F.G. thanks Dallas Albritton for suggesting the renormalization used to determine the distribution of the bursting angle at a fixed time after deterministic collapse.
\end{acknowledgments}

\section*{Data Availability}
The data used to produce the plots are available from the authors upon reasonable
request. They were used for illustration and were not used to draw the conclusions
of this study.

\section*{AI Use Disclosure}
The authors used GPT-6 (OpenAI) to complete the analytical derivations. They supplied the change of variables and the observation that convergence of the exit-angle distribution requires subtracting a divergent phase. GPT-6 contributed primarily with the stability analysis, showing how stochasticity propagates along unstable directions. The authors used Claude Opus 5.5 (Anthropic) to check proofs and assist with typesetting. 
The analytical arguments were independently verified by the authors,
no AI tools were used in the planning of the study or in drawing its conclusions.

\clearpage
\onecolumngrid
\appendix

\section{Mechanics of Point Vortex Collapse}
\label{app:mechanics}

\subsection{Equations of motion and similarity variables}
In the relative coordinates \eqref{eq:relative}, the set of configurations
without collisions is
$\cQ=\{(q,p)\in\C^2:q\ne0,\ p\ne0,\ p-q\ne0\}$.
We regard $H$ as a function of $(q,p)$, and we write
$\J=\operatorname{diag}(J,J)$ for the simultaneous rotation of $q$ and $p$ by $\pi/2$.

A configuration $z\in\cQ$ is a \emph{self-similar profile} if
$F(z)=a z+\omega\J z$ for some real numbers $a$ and $\omega$. In that case the
solution starting from $z$ keeps its shape: its scale changes at a rate
proportional to $a$, and it rotates at a rate proportional to $\omega$.
If $a\ne0$, the scale actually changes, and the conservation laws restrict the
circulations and the profile. Indeed, $H$ and $I$ are conserved, they are invariant
under rotations, and by the scaling laws stated after \eqref{eq:invariants}
we have $z\cdot\nabla H=-\Gamma_{\mathrm c}/(2\pi)$ and $z\cdot\nabla I=2I(z)$.
Therefore
$0=F\cdot\nabla H=-a\Gamma_{\mathrm c}/(2\pi)$ and
$0=F\cdot\nabla I=2aI(z)$, which give $\Gamma_{\mathrm c}=0$ and $I(z)=0$.
For the collapse analysis, assume $\gamma_1\gamma_2\gamma_3\ne0$ and \eqref{eq:circulations}.

We fix a noncollinear collapsing profile $\bar z=(\bar q,\bar p)$, normalized by
\begin{equation}
 F(\bar z)=-\tfrac12\bar z+\omega\J\bar z.
 \label{d:profile}
\end{equation}
The argument above gives $I(\bar z)=0$, and with the orientation chosen in
\eqref{eq:coordinates} we have $\bar z=\iota(u_-)$. Lemma~\ref{d:selfsimilar}
below determines which shapes $u_-$ admit this normalization.

The coordinates \eqref{eq:coordinates} cover all of $\cQ$, collinear configurations
included. We write $\M=\C\smallsetminus\{0,1\}$ for the space of shapes,
$\T=\R/(2\pi\Z)$ for the circle of orientations, and $\ell=\log\rho$.
Along a trajectory, the orientation $\theta$ is lifted to a continuous real function.
Primes denote derivatives with respect to the intrinsic time
\eqref{eq:intrinsic-time}; in terms of the radius, the first equation of
\eqref{eq:reduced} reads $\rho'=\rho A(u)$.
The reduced system \eqref{eq:reduced} is therefore smooth on
$[0,\infty)\times\M\times\T$, and the boundary $\rho=0$ is invariant: on it the
shape and the orientation evolve according to $u'=b(u)$ and $\theta'=\Omega(u)$,
while the physical time does not advance. The map
$(\rho,u,\theta)\mapsto\rho R_\theta\iota(u)$ sends the whole boundary $\rho=0$
to the triple collision; this is the analogue of the blow-up of triple collisions
in the planar three-body problem~\cite{MM}.
A solution with constant shape $u$ and $A(u)<0$ approaches
the boundary as $s\to\infty$, and $\int\rho^2\mathrm ds<\infty$, that is, it reaches
the collision in finite physical time. Its shape is an equilibrium of $u'=b(u)$,
while its orientation keeps rotating when $\Omega(u)\ne0$.

Since $H$ and $I$ are conserved by the deterministic dynamics, differentiating
\eqref{eq:impulse-factor} along the reduced flow gives
$b\cdot\nabla h=0$ and $b\cdot\nabla j=-2Aj$.

For $u=x+iy$, expanding $j$ in \eqref{eq:shape-invariants} and using
\eqref{eq:circulations} gives
$j(u)=\gamma_3L^2\{(\gamma_1+\gamma_2)|u|^2-2\gamma_2x-\gamma_1\}$.
Substituting \eqref{eq:relative-field} in \eqref{eq:drifts} gives
\begin{equation}
 A(u)=\frac{\gamma_3y(2x-1)}{2\pi L^2|u|^2|u-1|^2},\qquad 
 \Omega(u)=\frac1{2\pi L^2}\left\{
 \gamma_1+\gamma_2+\gamma_3\left(
 \frac{x}{|u|^2}+\frac{1-x}{|u-1|^2}\right)\right\}.
 \label{d:reduced-functions}
\end{equation}
In complex notation,
$\nabla h=-\gamma_3(\gamma_1/u^*+\gamma_2/(u^*-1))/(2\pi)$, and
substituting $K(v)=i/(2\pi v^*)$ in the formula for $b$ in
\eqref{eq:drifts} and collecting terms gives the factorization
\eqref{eq:factorization}. Taking the scalar product of \eqref{eq:factorization}
with $\nabla j$ and using $b\cdot\nabla j=-2Aj$ gives, first where $j\ne0$ and then
by continuity on the circle $j=0$,
\begin{equation}
 \mathrm dh\wedge\mathrm dj
 =2L^4\gamma_1\gamma_2\gamma_3 A(u)\,\mathrm dx\wedge\mathrm dy.
 \label{d:transversality}
\end{equation}
We say that the level curves of $h$ and $j$ are \emph{transversal} at $u$ if
$(\mathrm dh\wedge\mathrm dj)(u)\ne0$, that is, if $(h,j)$ are local coordinates
near $u$. By \eqref{d:transversality}, this is the case exactly where $A(u)\ne0$.
On the circle $j=0$, the points with $A=0$ are the collinear and the equilateral
shapes (see Lemma~\ref{d:selfsimilar}), which correspond to relative equilibria
rotating rigidly at constant scale. At every shape of the circle that collapses
or expands self-similarly, the two level curves are transversal.

The circle \eqref{eq:equilibrium-circle} avoids $0$ and $1$ and contains
the equilateral shapes $(1\pm i\sqrt3)/2$. Its real points are
\begin{equation}
 s_\pm=\frac{\gamma_2}{\gamma_1+\gamma_2}
 \pm\frac{\sqrt{\gamma_1^2+\gamma_1\gamma_2+\gamma_2^2}}
 {|\gamma_1+\gamma_2|},\qquad s_-<s_+.
\end{equation}
The only critical point of $h$ in $\M$ is the real point
$s_*:=\gamma_1/(\gamma_1+\gamma_2)$, where
$j(s_*)=3\gamma_3^2L^2>0$.

\begin{lemma}
\label{d:selfsimilar}
For nonzero circulations, a self-similar motion whose scale is not constant
satisfies $\Gamma_{\mathrm c}=0$ and $I=0$.
Under \eqref{eq:circulations}, the equilibria of $u'=b(u)$ are exactly the points
of the circle \eqref{eq:equilibrium-circle} and the point $s_*$. The collinear
equilibria and the equilateral shapes move with constant scale, and every other
point of the circle is the shape of a self-similar collapse if $A<0$, and of a
self-similar expansion if $A>0$.
At every point of the circle, $\Omega$ has the sign of
$\Gamma_{\mathrm{tot}}$. In particular, every self-similar motion whose scale is
not constant has a nonzero angular velocity.
\end{lemma}

\begin{proof}
The first statement was proved above. By
\eqref{eq:factorization}, $b$ vanishes exactly where $j=0$ or $\nabla h=0$,
which gives the stated list of equilibria. Formula \eqref{d:reduced-functions} shows
that, on this list, $A=0$ exactly at the collinear and equilateral
points. For a constant shape, \eqref{eq:reduced} gives
$\rho(t)^2=\rho(0)^2+2A t$ and
$\dot\theta=\Omega/\rho^2$, which describe the asserted motions.

It remains to determine the sign of the angular velocity on the circle.
There, $|u|^2=(2\gamma_2x+\gamma_1)/(\gamma_1+\gamma_2)$ and
$|u-1|^2=(2\gamma_1+\gamma_2-2\gamma_1x)/(\gamma_1+\gamma_2)$ are affine
functions of $x$, and comparing the coefficients of two quadratic polynomials in $x$ gives
\begin{equation*}
 \gamma_3\bigl\{x|u-1|^2+(1-x)|u|^2\bigr\}
 =\frac{\gamma_2^2|u|^2+\gamma_1^2|u-1|^2
        -(\gamma_1+\gamma_2)^2|u|^2|u-1|^2}{2(\gamma_1+\gamma_2)}.
\end{equation*}
Inserting this identity in \eqref{d:reduced-functions} yields, on the whole circle,
\begin{equation}
 \Omega(u)=\frac{1}{4\pi L^2(\gamma_1+\gamma_2)}
 \left\{(\gamma_1+\gamma_2)^2+\frac{\gamma_1^2}{|u|^2}
        +\frac{\gamma_2^2}{|u-1|^2}\right\}.
 \label{d:circle-rate}
\end{equation}
Since $(\gamma_1+\gamma_2)\Gamma_{\mathrm{tot}}=\gamma_1^2+\gamma_1\gamma_2+\gamma_2^2>0$
under \eqref{eq:circulations}, $\Omega$ has the sign of $\Gamma_{\mathrm{tot}}$
at every point of the circle.
\end{proof}

For every shape $u_-$ of the circle with $A(u_-)<0$, the normalization
\eqref{d:profile} holds for exactly one positive value of $L$, the one for which
$A(u_-)=-1/2$, since $A$ is proportional to $L^{-2}$.
For the fixed profile, Lemma~\ref{d:selfsimilar} gives $\omega=\Omega(u_-)\ne0$.
For $T>0$ and $\theta_0\in\T$, we write $z^0$ for the collapsing solution with
initial configuration $Z_0=\sqrt T R_{\theta_0}\bar z$.
By \eqref{eq:infinite-clock},
$z^0(t)=\sqrt{T-t}\,R_{\theta_0+\omega s}\bar z$,
and the vortices collapse at their conserved weighted center.
In complex notation $F(z^{*})=-F(z)^{*}$, so reflection changes the sign of $A$
and preserves $\Omega$. Since $u_-$ is nonreal, $u_-^*$ is a distinct labeled shape.
Its profile satisfies
$F({\bar z}^{*})=\tfrac12{\bar z}^{*}
+\omega\J{\bar z}^{*}$, and $A(u_-^{*})=1/2$,
$\Omega(u_-^{*})=\omega$.

Conversely, every triple collision of three vortices is a self-similar collapse.

\begin{corollary}\label{d:collapse-selfsimilar}
Assume \eqref{eq:circulations}. If a solution of
$\dot Z=F(Z)$ without collisions on $[0,T)$ satisfies $Z(t)\to0$ as $t\uparrow T$, then its
shape is constant and equal to a point $u_-$ of the circle
\eqref{eq:equilibrium-circle} with $A(u_-)<0$. With the normalization
of $L$ just described, the solution is $z^0$ for some $\theta_0\in\T$.
\end{corollary}

\begin{proof}
All pair distances tend to zero, hence $I(Z(t))\to0$, and conservation of
$I$ gives $I\equiv0$. By \eqref{eq:impulse-factor}, $j(u(t))=0$ for every
$t<T$, so the shape stays on the circle $j=0$, where $b$ vanishes by
\eqref{eq:factorization}. By uniqueness of solutions of $u'=b(u)$, the shape is
constant. Its scale tends to zero, so $A(u)<0$, and
Lemma~\ref{d:selfsimilar} together with \eqref{eq:infinite-clock}
identifies the solution.
\end{proof}

\subsection{Energy levels and outgoing orbits}
\label{app:classification}
We now describe how the shape leaves the collapsing shape $u_-$ when it is slightly
perturbed. Let $h_0=h(u_-)$ be the incoming energy. The shape dynamics
$u'=b(u)$ preserves $h$, so it can be studied separately on each energy level
$\{h=h_0\}$, where it reduces to a flow on a curve.
Its equilibria on this level are points of the circle $j=0$, because the only other
equilibrium, $s_*$, has lower energy (see \eqref{d:critical-energy} below), and along the level
the factorization \eqref{eq:factorization} gives $j'=-2Aj$.
Hence an equilibrium with $A<0$, such as a collapsing shape, repels the nearby points
of its energy level, and we call it a \emph{source}; an equilibrium with $A>0$,
such as an expanding shape, attracts them, and we call it a \emph{sink}.

Since $A(u_-)=-1/2$, \eqref{d:transversality} shows that $(h,j)$ are local
coordinates near $u_-$. In these coordinates the flow on the level $h=h_0$ is
$j'=-2Aj$, a scalar equation whose linearization at $u_-$ is $j'=j$.
Exactly two orbits of the shape dynamics on the level $h=h_0$ leave $u_-$: one with
$j>0$ and one with $j<0$. We call them the \emph{outgoing orbits} of $u_-$, write
$\Gamma_\sigma$, $\sigma\in\{-1,+1\}$, for their parametrizations by intrinsic time,
with $\sgn j(\Gamma_\sigma)=\sigma$, and write $u_{+,\sigma}$ for
their limits as $s\to+\infty$, when these exist.

\begin{definition}\label{d:regular-def}
The collapsing shape $u_-$ is \emph{regular} if both outgoing orbits are defined for
all intrinsic times and satisfy
\begin{equation}
 \Gamma_\sigma'=b(\Gamma_\sigma),\qquad
 \sgn j(\Gamma_\sigma)=\sigma,\qquad
 \Gamma_\sigma(-\infty)=u_-,\quad
 \Gamma_\sigma(+\infty)=u_{+,\sigma},
 \label{d:branches}
\end{equation}
where each endpoint $u_{+,\sigma}$ is an expanding shape, that is,
$A_{+,\sigma}:=A(u_{+,\sigma})>0$. The two endpoints may coincide.
A collapsing shape that is not regular is called \emph{exceptional}.
An outgoing orbit $\Gamma_\sigma$ satisfying \eqref{d:branches} with
$A_{+,\sigma}>0$ is called a \emph{regular branch}, even when the other outgoing
orbit is not.
\end{definition}

The endpoint of a regular branch is noncollinear, because $A$ vanishes on the
real axis, and by \eqref{d:transversality} the level curves of $h$ and $j$
are transversal there, so that $(h,j)$ are local coordinates near $u_{+,\sigma}$.
The closures of the outgoing orbits are compact subsets of $\M$, because the
energy levels carrying a collapse are compact, as shown in the proof below.
Regularity is a property of the incoming shape $u_-$; it imposes no further
condition on the circulations. Recall that $s_\pm$ are the real points of the
circle, and set $h_{\rm c}=\max\{h(s_-),h(s_+)\}$.

\begin{theorem}
\label{d:classification}
The collapsing shape $u_-$ is regular if and only if
\begin{equation}
 h_0\ne h_{\rm c}.
 \label{d:regularity}
\end{equation}
If $h(s_-)=h(s_+)$, every collapsing shape is regular. Otherwise there
is exactly one exceptional collapsing shape, characterized by
\begin{equation}
 j(u)=0,\qquad h(u)=h_{\rm c},\qquad A(u)<0.
 \label{d:exception}
\end{equation}
For the exceptional shape, the outgoing orbit with $j>0$ tends to the collinear
equilibrium of larger energy, and the outgoing orbit with $j<0$ tends to $u_-^{*}$.
For regular shapes with $h_0<h_{\rm c}$ both outgoing orbits
tend to $u_-^{*}$, and for regular shapes with
$h_0>h_{\rm c}$ they tend to two distinct expanding shapes.
Within the one-dimensional family of collapsing shapes, the exceptional set is
empty or consists of one point; after translation, rotation and positive scale
are restored, it has codimension one in the set of collapsing configurations.
\end{theorem}

\begin{proof}
To determine the possible endpoints of the outgoing orbits, we first study the
energy along the circle of equilibria. On each open half of the circle, $x$ is a
coordinate, and
\begin{equation}
 \frac{\mathrm d}{\mathrm dx}h\big|_{\{j=0\}}
 =\frac{\gamma_3^2(1-2x)}{2\pi|u|^2|u-1|^2}.
 \label{d:circle-energy}
\end{equation}
Indeed, on \eqref{eq:equilibrium-circle} we have
$|u|^2=(2\gamma_2x+\gamma_1)/(\gamma_1+\gamma_2)$ and
$|u-1|^2=(2\gamma_1+\gamma_2-2\gamma_1x)/(\gamma_1+\gamma_2)$,
and \eqref{d:circle-energy} follows by differentiating $h$ in \eqref{eq:shape-invariants}.
Along each half of the circle, the energy increases strictly from $s_-$ to
$x=1/2$ and decreases strictly from there to $s_+$. Its maximum value is zero,
attained at the two equilateral shapes, and both energies $h(s_\pm)$ of the
collinear points are negative. Since collapsing shapes are neither collinear nor equilateral,
\begin{equation}
 \min\{h(s_-),h(s_+)\}<h_0<0.
 \label{d:energy-range}
\end{equation}

The remaining equilibrium $s_*$ has lower energy.
Vieta's formulas for the intersection of \eqref{eq:equilibrium-circle} with the
real axis give $s_-s_+=-s_*$ and $(s_--1)(s_+-1)=s_*-1$, hence
\begin{equation}
 h(s_*)=h(s_-)+h(s_+)<\min\{h(s_-),h(s_+)\},
 \label{d:critical-energy}
\end{equation}
and $s_*$ does not lie on an energy level carrying a collapse.

Every energy level $\{h=c\}$, $c\in\R$, is compact in $\M$, because near $0$, $1$
and infinity the logarithmic terms of $h$ diverge, with the nonzero coefficients
$-\gamma_1\gamma_3/(2\pi)$, $-\gamma_2\gamma_3/(2\pi)$ and
$\gamma_1\gamma_2/(2\pi)$, respectively.
By \eqref{d:critical-energy}, a level carrying a collapse contains no critical point
of $h$, so it is a finite union of smooth closed curves. We now show that it consists
of a single curve.
Exactly one of the three products $\gamma_1\gamma_2$, $\gamma_1\gamma_3$,
$\gamma_2\gamma_3$ is positive, so $h$ tends to $-\infty$ at two of the three
real punctures $0,1,\infty$, and to $+\infty$ at the third.
On the extended real line,
\begin{equation*}
 h'(s)=\frac{\gamma_1\gamma_2}{2\pi}
          \frac{s-s_*}{s(s-1)}.
\end{equation*}
The interval between the two punctures where $h\to-\infty$ contains the unique
critical point $s_*$, which is a strict maximum because
$h''(s_*)=-(\gamma_1+\gamma_2)^2/(2\pi)<0$, while on each of the other two intervals
$h$ is strictly monotone between $-\infty$ and $+\infty$. Every level above $h(s_*)$
therefore meets the real line at exactly two points, transversally.
Each closed component of such a level meets the real line:
otherwise its interior would lie in an open half-plane, where $h$ is harmonic,
and the maximum principle would force $h$ to be constant there.
A closed curve crossing the real line transversally does so an even, positive number
of times, so there is only one component.

Suppose first that \eqref{d:regularity} holds. By
\eqref{d:energy-range}, $h_0$ differs from both energies $h(s_\pm)$ of the collinear
points of the circle, so all equilibria on the level $h=h_0$ are
noncollinear points of $j=0$ different from the equilateral shapes.
At each of them $A\ne0$, so $(h,j)$ are local coordinates by
\eqref{d:transversality}, and in these coordinates \eqref{eq:factorization} reads
\begin{equation}
 h'=0,\qquad j'=-2A(h,j)j.
 \label{d:local-flow}
\end{equation}
Thus every equilibrium on the level is simple, with eigenvalue $-2A$, and is a source
or a sink. Along a closed curve, the sources and the sinks of a smooth flow with
simple equilibria alternate, so the two outgoing orbits of $u_-$ tend to the two
sinks adjacent to $u_-$, where $A>0$, and the convergence at both ends is
exponential in intrinsic time. By \eqref{d:local-flow}, $j$ has a constant sign on
each outgoing orbit, and the two signs are opposite. Compactness of the level
completes the proof that $u_-$ is regular.

Formula \eqref{d:circle-energy} also gives the number of equilibria on the level.
If $h_0$ lies between the two energies $h(s_\pm)$, there are exactly two
noncollinear equilibria, the source $u_-$ and its reflection $u_-^*$, which is a sink.
If $h_0$ lies above both energies $h(s_\pm)$ and below zero, there are four
equilibria, two sources and two sinks alternating along the curve, because
reflection preserves $h$ and $j$ and changes the sign of $A$. This proves the two
statements on regular shapes.

If the energies $h(s_-)$ and $h(s_+)$ coincide, their common value is the minimum of
the energy on the circle, and by \eqref{d:energy-range} no collapsing shape has this energy.
Otherwise, at the larger of the two energies the circle contains exactly two
noncollinear equilibria, a source and its reflection, which is a sink, together with
one collinear equilibrium. This proves the existence and uniqueness of the
exceptional shape \eqref{d:exception}.

Let $s$ be the collinear equilibrium of larger energy. The restriction
of $h$ to the circle $j=0$ has a nondegenerate minimum at $s$, because
\eqref{d:circle-energy} does not vanish at $s$ and the circle has quadratic
contact with its vertical tangent line at $s$. Moreover, using $j(s)=0$ one finds
\begin{equation*}
 \frac{\partial_xh(s)}{\partial_xj(s)}
 =-\frac{3}{4\pi L^2(s^2-s+1)}<0.
\end{equation*}
Since $\partial_xj(s)\ne0$, the functions $(y,j)$ are local coordinates near $s$.
The strict quadratic minimum of $h$ along $j=0$ and the
negative sign of $\partial h/\partial j$ just computed show, by
the implicit function theorem, that the level $h=h(s)$ has quadratic
contact with the circle $j=0$ at $s$ and lies in $j>0$ for small $y\ne0$.
By \eqref{eq:factorization}, the vector field $v=b/j$ extends smoothly across $j=0$,
and $v(s)\ne0$ because $s\ne s_*$. Hence $b=jv$ vanishes quadratically at $s$
along the energy level, and $s$ attracts the points of the level on one side and
repels those on the other side. On the level curve, the arc where $j<0$ joins the
source to its reflection, while the arc where $j>0$ contains $s$, which splits it
into an orbit from the source to $s$ and an orbit from $s$ to the sink.
By uniqueness of solutions, $s$ is not reached in finite intrinsic time, and
since $A(s)=0$ the shape is exceptional.

Finally, the collapsing shapes form the open subset $\{A<0\}$ of the
circle, in which the exceptional set is empty or consists of one point.
Translations add two real parameters, and rotations and positive scaling add one
each, which gives the asserted dimension count.
\end{proof}

\subsection{The exceptional collinear endpoint}

In this subsection $u_-$ is the exceptional collapsing shape of
Theorem~\ref{d:classification}, and $u_{\mathrm c}$ denotes the collinear
equilibrium of larger energy, which is the endpoint of its outgoing orbit with $j>0$.
Since $\partial_xj(u_{\mathrm c})\ne0$, the functions $(y,j)$, with $y=\operatorname{Im}u$,
are local coordinates near $u_{\mathrm c}$.
The coefficients in the local expansion \eqref{eq:tangency} are
\begin{equation}
 c=\frac{\gamma_3^2(2u_{\mathrm c}-1)}
 {4\pi u_{\mathrm c}^2(u_{\mathrm c}-1)^2
 (u_{\mathrm c}-\gamma_2/(\gamma_1+\gamma_2))},\qquad
 d=\frac{3}{4\pi L^2(u_{\mathrm c}^2-u_{\mathrm c}+1)},\qquad
 a=\partial_yA(u_{\mathrm c})
   =\frac{\gamma_3(2u_{\mathrm c}-1)}
   {2\pi L^2u_{\mathrm c}^2(u_{\mathrm c}-1)^2}.
 \label{d:exception-constants}
\end{equation}
Reflection in the real axis maps $y$ to $-y$ and preserves $j$, so that $h$ and $j$
are even functions of $y$ and $A$ is odd; this gives the orders of the remainders
in \eqref{eq:tangency}.
The formula for $c$ follows by writing the circle near $u_{\mathrm c}$ as
$x=u_{\mathrm c}-y^2/[2(u_{\mathrm c}-
\gamma_2/(\gamma_1+\gamma_2))]+O(y^4)$ and using
\eqref{d:circle-energy}. The positivity of $c$ and the value of $d=-\partial h/\partial j$
were obtained in the last part of the proof of Theorem~\ref{d:classification}.

\begin{lemma}\label{d:slow-approach}
The outgoing orbit with $j>0$ of the exceptional collapsing shape approaches
$u_{\mathrm c}$ from the side where $ay>0$. Along this orbit, near $u_{\mathrm c}$,
\begin{equation*}
 j=(c/d)y^2+O(y^4),\qquad y'=-ay^2+O(y^4).
\end{equation*}
\end{lemma}
\begin{proof}
The implicit function theorem applied to \eqref{eq:tangency} on the level
$h=h_{\rm c}$ gives $j=(c/d)y^2+O(y^4)$ and $\mathrm dj/\mathrm dy=2(c/d)y+O(y^3)$.
Inserting these expansions and $A=ay+O(y^3)$ in $j'=-2Aj$ gives the equation for $y$.
Since $y'$ has the sign of $-a$, an orbit tending to $y=0$ in forward intrinsic time
satisfies $ay>0$.
\end{proof}

\subsection{Passage under small continuous forcing}
\label{app:passage}
\label{app:phase}
For a collapse perturbed by a fixed continuous path, we first define the constants in the phase
\eqref{eq:phase}. The phase rates \eqref{eq:nu} and \eqref{eq:kappa} are defined for every regular branch $\Gamma_\sigma$, that is, for both outgoing orbits when $u_-$ is regular, and
for the outgoing orbit with $j<0$ when $u_-$ is exceptional; in the latter case
$u_{+,-}=u_-^{*}$, $A_{+,-}=1/2$,
$\nu_{+,-}=\omega$ and $\kappa_-=-2\omega$.
By Lemma~\ref{d:selfsimilar}, $\omega$ and every
$\nu_{+,\sigma}$ have the sign of $\Gamma_{\mathrm{tot}}$, hence
$\kappa_\sigma\ne0$ on every regular branch.

Fix a time origin on a regular branch $\Gamma_\sigma$ and set
\begin{equation}
 p_{-,\sigma}=\int_{-\infty}^0
       (\Omega+2\omega A)(\Gamma_\sigma(r))\,\mathrm dr,\quad
 p_{+,\sigma}=\int_0^\infty
       (\Omega-2\nu_{+,\sigma}A)(\Gamma_\sigma(r))\,\mathrm dr,\quad
 \beta_\sigma=p_{-,\sigma}+p_{+,\sigma}
       -\kappa_\sigma\log|j(\Gamma_\sigma(0))|.
 \label{d:phase-constants}
\end{equation}
Along the self-similar collapse, $\theta+\omega\log\rho^2$ is constant, and its
derivative in intrinsic time along any unforced trajectory is $\Omega+2\omega A$; likewise,
$\theta-\nu_{+,\sigma}\log\rho^2$ is constant along the self-similar expansion with
shape $u_{+,\sigma}$, and its derivative is $\Omega-2\nu_{+,\sigma}A$. The two integrands give the angular rates remaining after subtraction of the
self-similar winding at each end. They vanish at $u_-$ and
$u_{+,\sigma}$, respectively, and $\Gamma_\sigma$ converges exponentially to both
ends, so the integrals converge. The total rotation along the branch is infinite, and
$\beta_\sigma$ is its finite part, after the rotations of the two self-similar motions
have been subtracted; the last term in \eqref{d:phase-constants} accounts for the
scale at which the branch is entered, see \eqref{eq:matching-scale}.
The constant $\beta_\sigma$ is independent of the choice of the time origin: moving
the splitting point to $r_0$ changes the sum of the two integrals at the rate
$-2\kappa_\sigma A(\Gamma_\sigma(r_0))$, and by \eqref{eq:factorization} the
last term changes at the opposite rate.

The positions of the three vortices, relative to their weighted center, in the
configuration $\iota(u)$ are
\begin{equation}
 c_1(u)=-\frac{L(\gamma_2+\gamma_3u)}{\Gamma_{\mathrm{tot}}},\qquad
 c_2(u)=c_1(u)+L,\qquad c_3(u)=c_1(u)+Lu,
\end{equation}
so that $\sum_i\gamma_i c_i=0$ and the pair differences are $(L,Lu)$.
If $u$ is noncollinear, no $c_i(u)$ vanishes: a vortex at the
weighted center would force the other two, and hence all three, onto
one line. For the endpoints of regular branches we may therefore define
\begin{equation}
 \alpha_{i,\sigma}(t)=\theta_0+\beta_\sigma
 +\nu_{+,\sigma}\log\frac{2A_{+,\sigma}(t-T)}{T}
 +\arg c_i(u_{+,\sigma})\pmod{2\pi},\qquad t>T.
 \label{d:angle-constant}
\end{equation}
These phases depend only on the collapse and on its outgoing orbits.

We now turn to the forced equation. Fix a matrix $\Sigma\in\R^{4\times4}$ and define
the \emph{impulse kernel} along the deterministic collapse,
\begin{equation}
 k(t)=\nabla I(z^0(t))^{\mathsf T}\Sigma\quad(0\le t<T),\qquad k(T)=0.
 \label{d:impulse-kernel}
\end{equation}
Since $\nabla I$ is linear and commutes with rotations, while $|z^0(t)|$ and
$|\dot z^0(t)|$ are proportional to $\sqrt{T-t}$ and $(T-t)^{-1/2}$, respectively,
we have $|k(t)|\le C\sqrt{T-t}$ and
$|k'(t)|\le C(T-t)^{-1/2}$, where $k'$ is the physical-time derivative.
Thus $k$ is absolutely continuous on $[0,T]$.
The following lemma computes, to first order, the impulse produced by a
continuous additive forcing during the approach to collapse.

\begin{lemma}\label{g:variation}
Let $w$ be a continuous four-dimensional path with $w(0)=0$, and let
$Z^\eps$ solve
\begin{equation}
 Z^\eps(t)=Z_0+\int_0^tF(Z^\eps(r))\dd r+\eps\Sigma w(t).
 \label{d:forced-relative}
\end{equation}
Let $Y^\eps=Z^\eps-\eps\Sigma w$ be the \emph{translated trajectory}.
For every $t_*<T$, uniformly on $[0,t_*]$,
\begin{align*}
 \frac{I(Y^\eps(t))}{\eps}
 \longrightarrow-\int_0^t k'(r)w(r)\dd r,\quad
 \frac{I(Z^\eps(t))}{\eps}
 \longrightarrow k(t)w(t)-\int_0^t k'(r)w(r)\dd r.
\end{align*}
Both limits tend to $-\int_0^Tk'(r)w(r)\dd r$
as $t\uparrow T$.
\end{lemma}

\begin{proof}
On $[0,t_*]$ the deterministic trajectory stays at a positive distance from
the collision set, and on a compact neighborhood of it $DF$ and $D^2F$
are bounded. The integral equation and Taylor's formula give
\begin{align*}
 \sup_{r\le t}|Y^\eps(r)-z^0(r)|
 \le C\int_0^t\sup_{v\le r}|Y^\eps(v)-z^0(v)|\dd r
       +C\eps\|\Sigma w\|_\infty,\quad
 \sup_{t\le t_*}|Y^\eps(t)-z^0(t)|
 \le C\eps\|\Sigma w\|_\infty,
\end{align*}
where the second inequality, which follows from the first by Gronwall's lemma,
also keeps the perturbed trajectory in this neighborhood for small $\eps$.
Let $\eta$ solve the linearized equation
$\dot\eta=DF(z^0)(\eta+\Sigma w)$ with $\eta(0)=0$.
Subtracting it and using the quadratic Taylor remainder of $F$ gives
\begin{equation*}
 \sup_{t\le t_*}|Y^\eps(t)-z^0(t)-\eps\eta(t)|
 \le C\eps^2\|\Sigma w\|_\infty^2.
\end{equation*}
Differentiating the identity $\nabla I\cdot F=0$ in an arbitrary direction shows that
\begin{equation*}
 \frac{d}{dt}\pa{\nabla I(z^0(t))\cdot\eta(t)}
 =\nabla I(z^0(t))\cdot DF(z^0(t))\Sigma w(t)
 =-k'(t)w(t).
\end{equation*}
Integrating, and using $I(z^0)=0$, gives the first limit.
The second follows from the Taylor expansion of the quadratic polynomial $I$ at
$Y^\eps$. Finally, $k(t)w(t)\to0$ as $t\uparrow T$ and $k'w$ is integrable
up to $T$, which proves the last assertion.
\end{proof}

The next lemma computes integrals along paths that stay close to a regular branch
without following it exactly.

\begin{lemma}\label{r:quadrature}
Let $\cC$ be a compact arc of the level $h=h_0$ contained in the closure
of a regular branch. If a smooth function
$\varphi$ vanishes at every equilibrium of $b$ on $\cC$, there is
a smooth function $P_\varphi$ on a neighborhood of $\cC$ such that
\begin{equation}
 |\nabla P_\varphi(u)\cdot b(u)-\varphi(u)|
 \le C_\varphi|h(u)-h_0|.
 \label{r:primitive}
\end{equation}
Consequently, for every absolutely continuous path $U$ in that neighborhood,
\begin{align}
 \left|\int_{s_0}^{s_1}\varphi(U(s))\dd s
       -P_\varphi(U(s_1))+P_\varphi(U(s_0))\right|
 &\le C_\varphi\int_{s_0}^{s_1}
       \bigl(|h(U)-h_0|+|U'-b(U)|\bigr)\dd s.
 \label{r:quadrature-error}
\end{align}
\end{lemma}
\begin{proof}
By \eqref{eq:factorization}, the vector field $v=b/j$ extends smoothly across $j=0$,
it does not vanish on $\cC$, and it is tangent to the level curves
of $h$ that contain no critical point. Straightening $v$, as in
Ref.~\cite[Lemma~6.2]{Teschl2012},
gives coordinates $(h,x)$ on a thin neighborhood of the arc in which
$v=\partial_x$ and $b=j(h,x)\partial_x$. The neighborhood follows a compact
segment of the flow of $v$, and taking it thin enough makes this
coordinate map one-to-one. At an equilibrium on $h=h_0$,
$\partial_xj=-2A\ne0$ by \eqref{eq:factorization}, so the quotient
$\varphi(h_0,x)/j(h_0,x)$ extends smoothly there. Set
\begin{equation*}
 P_\varphi(h,x)=\int_{x_*}^x
                  \frac{\varphi(h_0,\xi)}{j(h_0,\xi)}\dd\xi.
\end{equation*}
On $h=h_0$, the derivative of $P_\varphi$ along $b$ is exactly $\varphi$, and by
smoothness \eqref{r:primitive} holds on a thinner neighborhood; the chain
rule then gives \eqref{r:quadrature-error}. In particular, the increments of
$P_\varphi$ along the branch are the corresponding integrals of $\varphi$,
which converge also up to an endpoint reached in infinite time.
\end{proof}

\begin{lemma}\label{r:passage}
Fix $\sigma\in\{-1,+1\}$ and assume that the outgoing orbit $\Gamma_\sigma$ is a
regular branch in the sense of Definition~\ref{d:regular-def}.
Fix $t_1>T$ and a continuous path $w:[0,t_1]\to\R^4$ with
$w(0)=0$, and define the \emph{impulse functional}
\begin{equation*}
 g=-\frac1T\int_0^Tk'(t)w(t)\dd t,
\end{equation*}
with $k$ as in \eqref{d:impulse-kernel}. Assume that $g\ne0$ and $\sgn g=\sigma$,
and let $Z^\eps$ be the maximal solution of \eqref{d:forced-relative}.
Then, for all sufficiently small $\eps>0$, with a threshold depending on $w$,
$Z^\eps$ has no collision on $[0,t_1]$, and for every
$t_0\in(T,t_1)$
\begin{equation*}
 \sup_{t_0\le t\le t_1}
 \abs{Z^\eps(t)-\sqrt{2A_{+,\sigma}(t-T)}\,
      R_{\Phi_\sigma^\eps(t)}\iota(u_{+,\sigma})}
 \longrightarrow0\qquad(\eps\downarrow0),
\end{equation*}
where $\Phi_\sigma^\eps(t)$ is given by \eqref{eq:phase} with the
deterministic number $g$ in place of $G_{\HH}$.
\end{lemma}

By Lemma~\ref{g:variation}, $\eps Tg$ is the first-order impulse
accumulated by the forced trajectory during the approach to collapse.

\begin{proof}
We write $u_+=u_{+,\sigma}$, $A_+=A_{+,\sigma}$, $\nu=\nu_{+,\sigma}$,
$\kappa=\kappa_\sigma$, and put $J_*=Tg$ and
$M=\sup_{t\le t_1}|\Sigma w(t)|$, so that $\sgn J_*=\sigma$. The constants
$c,C$ depend only on the circulations, on the collapse and on the set
$\mathcal T$ fixed in Step~1, while constants with subscripts, such as $C_{g,d_0}$,
and symbols such as $O_{d_0}(\eps)$ may also depend on $w$ and on the indicated
parameters. All limits are taken as $\eps\downarrow0$.

\emph{Outline.}
We follow the trajectory through four consecutive parts. In the \emph{approach},
the radius decreases to a small fixed value $d_0$ while the forcing builds up the
impulse $\eps J_*$. In the \emph{source part}, the shape leaves a small
neighborhood of $u_-$. In the \emph{middle part}, the shape follows a compact arc
of $\Gamma_\sigma$. In the \emph{sink part}, the shape approaches $u_+$, and the
part ends when the radius has grown back to a small fixed value $\varrho$.
Two facts drive the estimates. First, the impulse stays close to $\eps J_*$,
and since $I=\rho^2j$ with $j$ bounded, the radius stays above a multiple of
$\sqrt\eps$. Second, near $u_-$ and $u_+$ the radius changes
geometrically in intrinsic time, so $\int\rho\dd s$ and
$\int\rho^{-1}\dd s$ are bounded in terms of the largest and the smallest
radius, respectively. The forcing perturbs the reduced equations by
$O(\eps/\rho)$ per unit of intrinsic time, so its total effect is
$O(\sqrt\eps)$, although the passage lasts a time of order $|\log\eps|$
in this clock.

\emph{Step 1: removing the forcing.}
The translated trajectory $Y^\eps=Z^\eps-\eps\Sigma w$ solves the ordinary
differential equation $\dot Y^\eps=F(Y^\eps+\eps\Sigma w)$,
and we use the continuous-dependence estimate of
Ref.~\cite[Theorem~2.8]{Teschl2012} on compact sets without collisions and on
bounded time intervals. Since $|Z^\eps-Y^\eps|\le\eps M$,
it suffices to study $Y^\eps$, as long as its pair distances are much
larger than $\eps M$. From now on, $\rho$, $\ell=\log\rho$, $\theta$
and $U=u$ denote the coordinates of $Y^\eps$, $s$ denotes its intrinsic
time, and primes denote $\dd/\dd s$; the forcing is evaluated at
the physical time $t(s)$.

Fix a compact neighborhood $\mathcal T\subset\M$ of the
closure of $\Gamma_\sigma(\R)$. There are $c,C>0$ such that, whenever
$U\in\mathcal T$ and $\eps M\le c\rho$,
\begin{equation}
 |U'-b(U)|+|\ell'-A(U)|+|\theta'-\Omega(U)|+|h(U)'|
   \le C\eps M/\rho,\quad
 |I(Y^\eps)'|\le C\eps M\rho.
 \label{r:errors}
\end{equation}
Indeed, under these conditions all pair distances are comparable to $\rho$ on the segment
from $Y^\eps$ to $Y^\eps+\eps\Sigma w$, and homogeneity of
$DF$ gives
$|F(Y^\eps+\eps\Sigma w)-F(Y^\eps)|\le C\eps M\rho^{-2}$.
The gradients of $u$, $\ell$, $\theta$ and $H$ are $O(\rho^{-1})$ and
$\nabla I=O(\rho)$, while the unforced field gives exactly
\eqref{eq:reduced} and conserves $H(Y^\eps)=h(U)$ and $I$.
Multiplying by $\dd t/\dd s=\rho^2$ proves \eqref{r:errors}.

\emph{Auxiliary choices.}
Since $A(u_-)\ne0$ and $A_+\ne0$, \eqref{d:transversality} shows that $(h,j)$ are
local coordinates near $u_-$ and near $u_+$. Since
$A(u_-)=-\tfrac12$ and $A_+>0$, there are $a_0\in(0,\tfrac12]$ and
$\eta>0$ such that the coordinate rectangles $\mathcal S$ around $u_-$
and $\K$ around $u_+$, both defined by $|h-h_0|\le\eta$ and
$|j|\le\eta$, lie in $\mathcal T$, with $A\le-a_0$ on $\mathcal S$ and
$A\ge a_0$ on $\K$. By \eqref{d:local-flow}, $|j|$ increases along
$\Gamma_\sigma$ in $\mathcal S$ and decreases in $\K$. We choose
the time origin with $\Gamma_\sigma(0)$ inside the source rectangle $\mathcal S$,
set $j_0:=|j(\Gamma_\sigma(0))|<\eta$, and choose $R_*>0$ so that
$|j(\Gamma_\sigma(R_*))|<\eta$ and $\Gamma_\sigma(r)\in\K$ for
$r\ge R_*$. Finally, we fix $t_0\in(T,t_1)$ and radii $0<d_0<\sqrt T$, $\varrho>0$ with
\begin{equation}
 \frac{{d_0}^2+\varrho^2}{a_0}<t_0-T,\qquad M(d_0+\varrho)\le c_0{a_0}|J_*|,
 \label{r:radii}
\end{equation}
where $c_0>0$ depends only on $\mathcal T$ and is fixed in Step~3. The
first condition ensures that the passage ends before time $t_0$. The second ensures
that the impulse added by the forcing while $\rho\le d_0$ or $\rho\le\varrho$ is
small compared with $\eps J_*$. Neither radius appears in the final result:
$\varrho$ cancels, and $d_0$ is eventually sent to zero.

\emph{Step 2: the approach.}
Along the collapse, \eqref{eq:infinite-clock} gives $\rho^2=T-t$ and
$\theta+2\omega\ell=\theta_0+\omega\log T$, and the radius crosses $d_0$
transversally at time $T-d_0^2$. By continuous dependence,
$Y^\eps\to z^0$ uniformly on $[0,T-d_0^2/2]$. Hence, for small
$\eps$, $Y^\eps$ is collision-free up to the first time
$s_{d_0}^\eps$ at which $\rho=d_0$, $t(s_{d_0}^\eps)\to T-d_0^2$, and at
$s_{d_0}^\eps$
\begin{equation*}
 U\to u_-,\qquad h(U)-h_0=O_{d_0}(\eps),\qquad
 \theta+2\omega\ell=\theta_0+\omega\log T+o(1).
\end{equation*}
Lemma~\ref{g:variation} gives
$I(Y^\eps(t))/\eps\to-\int_0^tk'(r)w(r)\dd r$ uniformly on
$[0,T-d_0^2/2]$. At $t=T-d_0^2$ this limit differs from
$J_*=-\int_0^Tk'(r)w(r)\dd r$ by at most $CMd_0$, since
$|k'(r)w(r)|\le C(T-r)^{-1/2}|\Sigma w(r)|$. Therefore
\begin{equation}
 \limsup_{\eps\downarrow0}
 \abs{\frac{I(Y^\eps(t(s_{d_0}^\eps)))}{\eps}-J_*}\le CMd_0.
 \label{r:seed-before}
\end{equation}
In particular $j(U)=I/d_0^2=O_{d_0}(\eps)$ at $s_{d_0}^\eps$, so
$U(s_{d_0}^\eps)$ is in the interior of $\mathcal S$.

\emph{Step 3: the source part.}
Let $S_\eps$ be the first time at which $|j(U)|=j_0$, that is, at which
the shape reaches the curve $\{|j|=j_0\}\cap\mathcal S$, which crosses $\Gamma_\sigma$
at $\Gamma_\sigma(0)$. Before
$s_{d_0}^\eps$, $|j(U)|=|I|/\rho^2=O_{d_0}(\eps)$, so
$S_\eps>s_{d_0}^\eps$; note that $S_\eps$ does not depend on
$d_0$. We show that on $[s_{d_0}^\eps,S_\eps]$
\begin{equation}
 U\in\mathcal S,\qquad
 \abs{\frac{I(Y^\eps)}{\eps}-J_*}\le\frac{|J_*|}2,\qquad
 \ell'\le-\frac {a_0}2.
 \label{r:source-claim}
\end{equation}
By continuity, it suffices to show that if the first two properties hold on some
interval $[s_{d_0}^\eps,s]$, then the third holds there as well, and the first two hold
with strict inequalities.

Under the first two properties, $|j|\le\eta$ and $I=\rho^2j$ give
\begin{equation*}
 \rho^2=\frac{|I|}{|j|}\ge\frac{\eps|J_*|}{2\eta}=:c_g^2\eps .
\end{equation*}
Hence $\eps M/\rho\le M\sqrt\eps/c_g$ is small, \eqref{r:errors}
applies, and $\ell'\le-a_0+CM\sqrt\eps/c_g\le-a_0/2$. The radius
therefore decreases geometrically, so that $\int\rho$ is bounded in terms of the initial value
$d_0$, and $\int\rho^{-1}$ in terms of the final value $\rho(s)\ge c_g\sqrt\eps$:
\begin{equation}
 \int_{s_{d_0}^\eps}^s\rho\dd v\le\frac{2{d_0}}{a_0},\qquad
 \int_{s_{d_0}^\eps}^s\frac{\dd v}\rho\le\frac2{a_0c_g\sqrt\eps},\qquad
 \int_{s_{d_0}^\eps}^s\rho^2\dd v\le\frac{{d_0}^2}{a_0}.
 \label{r:incoming-integrated-errors}
\end{equation}
Inserting these bounds in \eqref{r:errors} gives three conclusions.
First, the impulse changes by at most $2C\eps Md_0/a_0$, so by
\eqref{r:seed-before} and $a_0\le\tfrac12$,
\begin{equation*}
 \abs{\frac{I(Y^\eps)}{\eps}-J_*}
 \le C_1\frac{M(d_0+\varrho)}{a_0}+o(1)\le\frac{|J_*|}4+o(1)
\end{equation*}
by \eqref{r:radii}, provided $c_0\le1/(4C_1)$; the radius $\varrho$ in this bound
will only be needed in Step~5.
Second, the energy error stays small:
\begin{equation}
 |h(U)-h_0|\le C_{d_0}\eps+\frac{2CM}{a_0c_g}\sqrt\eps
 =:\delta_\eps,\qquad \delta_\eps|\log\eps|\to0.
 \label{r:source-energy}
\end{equation}
Third, $b\cdot\nabla j=-2Aj$ gives $j(U)'=-2A(U)j(U)+E_j$ with
$|E_j|\le C\eps M/\rho$, which is small compared with $j=I/\rho^2$:
\begin{equation*}
 \frac{|E_j|}{|j|}\le\frac{C\eps M\rho}{|I|}
 \le\frac{2CMd_0}{|J_*|}\le a_0
\end{equation*}
provided also $c_0\le1/(2C)$. Hence $(\log|j|)'\ge a_0$, so $|j|$ increases, $j$
has the sign $\sigma$ of $I$, and $|j|<j_0<\eta$ before $S_\eps$.
Since $\delta_\eps<\eta$ for small $\eps$, $U$ stays in the interior of
$\mathcal S$, which completes the continuity argument.

As $|j(U(s_{d_0}^\eps))|=|I|/d_0^2\ge\eps|J_*|/(2{d_0}^2)$ and
$(\log|j|)'\ge a_0$, the curve $\{|j|=j_0\}$ is reached after an intrinsic time
\begin{equation}
 S_\eps-s_{d_0}^\eps
 \le\frac1{a_0}\log\frac{2{d_0}^2j_0}{\eps|J_*|}
 \le a_0^{-1}|\log\eps|+C_{g,d_0}.
 \label{r:source-duration}
\end{equation}
At that time $|j(U)|=j_0$, $j$ has sign $\sigma$ and $h(U)\to h_0$, so
$U(S_\eps)\to\Gamma_\sigma(0)$. The bounds above also give, for every
$d_0$ satisfying \eqref{r:radii},
\begin{equation*}
 \limsup_{\eps\downarrow0}
 \abs{\frac{I(Y^\eps(t(S_\eps)))}{\eps}-J_*}
 \le C_1\frac{Md_0}{a_0},\qquad
 \abs{t(S_\eps)-T}\le\frac{{d_0}^2}{a_0}+o(1).
\end{equation*}
The left-hand sides do not depend on $d_0$. Letting $d_0\downarrow0$, and
using $\rho^2=|I|/|j|$ at time $S_\eps$, we obtain
\begin{equation}
 U(S_\eps)\to\Gamma_\sigma(0),\qquad
 \frac{I(Y^\eps(t(S_\eps)))}{\eps}\to J_*,\qquad
 t(S_\eps)\to T,\quad
 2\ell(S_\eps)=\log\eps+\log|g|+\log\frac T{j_0}+o(1).
 \label{r:source-section}
\end{equation}

\emph{Step 4: the middle part.}
Put $\bar S_\eps=S_\eps+R_*$. On the compact arc
$\Gamma_\sigma([0,R_*])$, $|j|$ is bounded below. So, as long as $U$
stays near this arc and the impulse bound of \eqref{r:source-claim}
holds, $\rho^2=I/j$ is comparable to $\eps$ and the errors in
\eqref{r:errors} are $O_g(\sqrt\eps)$. Since
$U(S_\eps)\to\Gamma_\sigma(0)$, Gronwall's inequality on an interval
of length $R_*$ gives
\begin{equation*}
 \sup_{0\le r\le R_*}|U(S_\eps+r)-\Gamma_\sigma(r)|\to0,
 \qquad \rho\asymp_g\sqrt\eps\ \text{ on }[S_\eps,\bar S_\eps].
\end{equation*}
This part adds $O_g(\eps)$ to the physical time,
$O_g(\eps^{3/2})$ to the impulse, and $O_g(\sqrt\eps)$ to the
energy and to the integrals of the errors in \eqref{r:errors}, so the bound on the
impulse and the lower bound on the radius remain valid. At the end of this part, $U$ is close to
$\Gamma_\sigma(R_*)$, inside $\K$, while $I/\eps\to J_*$,
$t\to T$ and $\rho\asymp_g\sqrt\eps$.

\emph{Step 5: the sink part.}
Let $Q_\eps$ be the first time after $\bar S_\eps$ at which
$\rho=\varrho$. The argument of Step~3 applies, with the roles of increase and
decrease exchanged. As long as $U\in\K$ and the impulse bound holds,
$\rho\ge c_g\sqrt\eps$ and hence $\ell'\ge a_0/2$. Now the radius
increases geometrically, so $\int\rho$ is bounded in terms of the final value
$\varrho$ and $\int\rho^{-1}$ in terms of the initial value
$\rho(\bar S_\eps)\asymp_g\sqrt\eps$: for
$\bar S_\eps\le s\le Q_\eps$,
\begin{equation}
 \int_{\bar S_\eps}^s\rho\dd v\le\frac{2\varrho}{a_0},\qquad
 \int_{\bar S_\eps}^s\frac{\dd v}\rho=O_g(\eps^{-1/2}),\qquad
 \int_{\bar S_\eps}^s\rho^2\dd v\le\frac{\varrho^2}{a_0}.
 \label{r:outgoing-integrated-errors}
\end{equation}
As in Step~3, the impulse keeps $|I/\eps-J_*|\le|J_*|/4+o(1)$, the
energy stays within $\tilde\delta_\eps:=\delta_\eps+O_g(\sqrt\eps)$
of $h_0$, and $|E_j|/|j|\le2CM\varrho/|J_*|\le a_0$, so that
$(\log|j|)'\le-a_0$. Thus $|j|$ decreases from a value below $\eta$, $U$
stays in the interior of $\K$, and the bounds used in this step remain valid.
Since $\ell'\ge a_0/2$, the radius reaches $\varrho$ after an intrinsic
time
\begin{equation*}
 D_\eps:=Q_\eps-\bar S_\eps
 \le\frac2{a_0}\log\frac{\varrho}{\rho(\bar S_\eps)}
 \le a_0^{-1}|\log\eps|+C_{g,\varrho}.
\end{equation*}
At $Q_\eps$, $|j(U)|=|I|/\varrho^2=O(\eps)$ and
$|h(U)-h_0|\le\tilde\delta_\eps$; since $(h,j)$ are coordinates
near $u_+$,
\begin{equation}
 U(Q_\eps)\to u_+.
 \label{r:terminal-shape}
\end{equation}
Adding the physical durations of Steps~2--5 gives
$t(Q_\eps)\le T+(d_0^2+\varrho^2)/a_0+o(1)<t_0$ by \eqref{r:radii}, so the forcing is
defined throughout. During the whole passage, $U\in\mathcal T$ and
$\rho\ge c_g\sqrt\eps\gg\eps M$, so the pair distances of
$Y^\eps$ and of $Z^\eps$ are at least of order $\sqrt\eps$.

\emph{Step 6: the angle at the exit.}
Put $\varphi_-=\Omega+2\omega A$ and $\varphi_+=\Omega-2\nu A$. They
vanish at $u_-$ and $u_+$, respectively, and by
\eqref{d:phase-constants} their integrals along $\Gamma_\sigma$ over
$(-\infty,0]$ and $[0,\infty)$ are $p_{-,\sigma}$ and $p_{+,\sigma}$.
We apply Lemma~\ref{r:quadrature} to $\varphi_-$ on the arc
$\{u_-\}\cup\Gamma_\sigma((-\infty,0])$ over the interval
$[s_{d_0}^\eps,S_\eps]$, and to $\varphi_+$ on the arc
$\Gamma_\sigma([0,\infty))\cup\{u_+\}$ over $[S_\eps,Q_\eps]$;
choosing $\mathcal T$ small enough at the beginning, $U$ stays where the functions
$P_{\varphi_\pm}$ are defined. The passage lasts an intrinsic time $O(|\log\eps|)$,
the energy error is $O(\sqrt\eps)$, and
$\int|U'-b(U)|\dd s\le C\eps M\int\rho^{-1}\dd s=O(\sqrt\eps)$.
Hence the error in \eqref{r:quadrature-error} is
$O(\sqrt\eps\,|\log\eps|)$, and the convergence of $U$ at
$s_{d_0}^\eps$, $S_\eps$ and $Q_\eps$ gives
\begin{equation}
 \int_{s_{d_0}^\eps}^{S_\eps}\varphi_-(U)\dd s\to p_{-,\sigma},
 \qquad
 \int_{S_\eps}^{Q_\eps}\varphi_+(U)\dd s\to p_{+,\sigma}.
 \label{r:phase-integrals}
\end{equation}
Now integrate $\theta'=\Omega(U)+O(\eps M/\rho)$, writing
$\Omega=\varphi_--2\omega A$ before $S_\eps$ and
$\Omega=\varphi_++2\nu A$ after it, and use
$\ell'=A(U)+O(\eps M/\rho)$. The errors integrate to
$O(\sqrt\eps)$, so
\begin{equation*}
 \theta(Q_\eps)-\theta(s_{d_0}^\eps)
 =p_{-,\sigma}-2\omega\bigl(\ell(S_\eps)-\ell(s_{d_0}^\eps)\bigr)
 +p_{+,\sigma}+2\nu\bigl(\ell(Q_\eps)-\ell(S_\eps)\bigr)+o(1).
\end{equation*}
Now use $\theta+2\omega\ell=\theta_0+\omega\log T+o(1)$ at
$s_{d_0}^\eps$ (Step~2), $\ell(Q_\eps)=\log\varrho$,
$\omega+\nu=-\kappa$, the value of $2\ell(S_\eps)$ in
\eqref{r:source-section}, and
$\beta_\sigma=p_{-,\sigma}+p_{+,\sigma}-\kappa\log j_0$. This gives
\begin{equation}
 \theta(Q_\eps)=\theta_0+\beta_\sigma+\nu\log\frac{\varrho^2}T
 +\kappa\bigl(\log\eps+\log|g|\bigr)+o(1).
 \label{r:outgoing-angle}
\end{equation}

\emph{Step 7: the clock at the exit.}
In the sink part, $\dd t/\dd s=\rho^2$ and $(\rho^2)'=2\rho^2\ell'$ give
\begin{equation*}
 \Bigl(t-\frac{\rho^2}{2A_+}\Bigr)'
 =\frac{\rho^2}{A_+}\bigl(A_+-A(U)-e_\ell\bigr),\qquad
 e_\ell=\ell'-A(U).
\end{equation*}
Here $|A(U)-A_+|\le C(|h(U)-h_0|+|j(U)|)$, because $A$ is smooth in the
coordinates $(h,j)$; moreover $\rho^2|j|=|I|=O(\eps)$ and
$\rho^2|e_\ell|\le C\eps M\rho$. By
\eqref{r:outgoing-integrated-errors} and the bound on $D_\eps$, the
right-hand side integrates to
$O(\tilde\delta_\eps+\eps|\log\eps|)\to0$. As
$t(\bar S_\eps)\to T$ and $\rho(\bar S_\eps)\to0$,
\begin{equation}
 t(Q_\eps)\to T+\frac{\varrho^2}{2A_+},
 \label{r:outgoing-clock}
\end{equation}
which is smaller than $t_0$ by \eqref{r:radii}, since $A_+\ge a_0$.

\emph{Step 8: after the exit.}
Let $\hat z^\eps$ be the unforced solution with
$\hat z^\eps(t(Q_\eps))=\varrho R_{\theta(Q_\eps)}\iota(u_+)$.
Its shape stays at $u_+$, so by \eqref{eq:reduced}
\begin{equation*}
 \hat z^\eps(t)
 =r(t)R_{\theta(Q_\eps)+\nu\log(r(t)^2/\varrho^2)}\iota(u_+),
 \qquad r(t)^2=\varrho^2+2A_+\bigl(t-t(Q_\eps)\bigr),
\end{equation*}
a collision-free self-similar expansion. By \eqref{r:terminal-shape},
$Y^\eps(t(Q_\eps))-\hat z^\eps(t(Q_\eps))
=\varrho R_{\theta(Q_\eps)}\bigl(\iota(U(Q_\eps))-\iota(u_+)\bigr)\to0$.
Since $F$ commutes with simultaneous rotations, the rotation by
$-\theta(Q_\eps)$ maps $\hat z^\eps$ to a fixed expanding
orbit, started at the convergent time $t(Q_\eps)$, and maps the
equation for $Y^\eps$ to an equation of the same form with forcing still bounded by $M$.
Continuous dependence therefore gives
$\sup_{t(Q_\eps)\le t\le t_1}|Y^\eps(t)-\hat z^\eps(t)|\to0$;
in particular, $Y^\eps$ and $Z^\eps$ stay collision-free up to
$t_1$. Finally, for $t\in[t_0,t_1]$, \eqref{r:outgoing-clock} gives
$r(t)^2=2A_+(t-T)+o(1)$, and since $t-T\ge t_0-T>0$,
\eqref{r:outgoing-angle} gives
$\theta(Q_\eps)+\nu\log(r(t)^2/\varrho^2)=\Phi_\sigma^\eps(t)+o(1)$,
both uniformly. Hence
$\hat z^\eps(t)-\sqrt{2A_+(t-T)}\,R_{\Phi_\sigma^\eps(t)}\iota(u_+)\to0$
uniformly on $[t_0,t_1]$, and the same holds for $Y^\eps$ and for
$Z^\eps=Y^\eps+\eps\Sigma w$. Steps~2, 5 and~8 show that
$Z^\eps$ is collision-free on $[0,t_1]$.
\end{proof}

The first steps of this proof do not use the endpoint of $\Gamma_\sigma$, and they
also apply to the outgoing orbit with $j>0$ of the exceptional shape. We record what
they give. A \emph{transverse section} of an outgoing orbit $\Gamma_\sigma$ at
$\Gamma_\sigma(r_0)$ is a short smooth arc in $\M$ through $\Gamma_\sigma(r_0)$,
crossing $\Gamma_\sigma$ transversally at that point.

\begin{corollary}\label{r:finite-section}
Use the notation of Lemma~\ref{r:passage}, let $\Gamma_\sigma$ be an outgoing orbit
of $u_-$, regular or not, and fix a point $\Gamma_\sigma(r_0)$ outside the rectangle
$\mathcal S$ of that proof, together with a transverse section through it.
For a continuous forcing path with $\sgn g=\sigma$ and all sufficiently small
$\eps$, the shape of the solution reaches this section, without collision,
after leaving the rectangle $\mathcal S$. The physical time $t_\eps$ of this
first crossing satisfies
\begin{equation*}
 t_\eps\to T,\qquad
 I(Z^\eps(t_\eps))/\eps\to Tg,\qquad
 \rho(Z^\eps(t_\eps))\asymp\sqrt\eps.
\end{equation*}
Moreover, up to the crossing of a second transverse section slightly farther along
the orbit, the shape of the translated trajectory $Y^\eps$ stays in a fixed compact
subset of $\M$, $\rho(Y^\eps)\ge c_w\sqrt\eps$, and the intrinsic time
elapsed since $t=0$ is at most $a_0^{-1}|\log\eps|+C_w$, where $a_0>0$ is such that
$A\le-a_0$ on $\mathcal S$.
\end{corollary}
\begin{proof}
Steps~1--4 of the proof of Lemma~\ref{r:passage} only use the fact that $(h,j)$ are local
coordinates near $u_-$ and the behavior of $\Gamma_\sigma$ on a compact arc where $j\ne0$.
They give these assertions for $Y^\eps$, together with the uniform convergence of its
shape to $\Gamma_\sigma$ on a slightly longer arc. On this arc
$|Z^\eps-Y^\eps|=O(\eps)$ and $\rho\asymp\sqrt\eps$,
so the shapes of $Z^\eps$ and $Y^\eps$ differ by $O(\sqrt\eps)$.
A local defining function of the transverse section takes opposite signs shortly before
and shortly after $\Gamma_\sigma$ crosses it, and by uniform convergence the shape of
$Z^\eps$ crosses the section in between, within an intrinsic time $o(1)$ of the
corresponding time on $\Gamma_\sigma$. Taking the section short enough that it does not meet
the earlier part of the orbit also excludes earlier crossings. Finally, since $I$ is quadratic,
$I(Z^\eps)-I(Y^\eps)=O(\eps^{3/2})$ on this arc, which transfers the limits of
the impulse and of the scale from $Y^\eps$ to $Z^\eps$.
\end{proof}

For forcing paths that are H\"older continuous of order larger than $\tfrac12$, we will
estimate integrals along the trajectory by splitting time into short intervals, which we call
\emph{blocks}, on which the radius is almost constant.

\begin{lemma}\label{g:young-block}
Fix $\alpha\in(1/2,1)$ and a compact set $\K_0\subset\M$. Let $w$ be a
path with $[\Sigma w]_\alpha\le \Lambda$ in physical time, and let
$Z^\eps$ solve \eqref{d:forced-relative}. Consider a block $[t_b,t_b+\Delta]$ such that,
at time $t_b$, the shape of $Z^\eps$ lies in $\K_0$, its radius is $r$, and
$\eps\Lambda r^{2\alpha-1}\le1$. There is a fixed $c>0$ such that, if $\Delta\le cr^2$,
the trajectory stays without collision on the block, with radius comparable to $r$.
For $\varphi=H,\log\rho,I$, put
$m=-1,-1,1$, respectively. Then
\begin{align}
 \left|\eps\int_{t_b}^{t_b+\Delta}
       \nabla\varphi(Z^\eps)^{\mathsf T}\Sigma\dd w\right|
 &\le C\eps\Lambda r^{m+2\alpha}
                  (1+\eps\Lambda r^{2\alpha-1}).
 \label{g:young-block-bound}
\end{align}
The same bound holds up to every intermediate time. Moreover, an interval of
sufficiently small intrinsic length starting at radius $r$ has physical length at most $cr^2$,
so a bounded intrinsic interval requires only a bounded number of blocks while the shape
stays in $\K_0$ and the smallness condition holds at each block start.
\end{lemma}
\begin{proof}
For $\alpha$-H\"older paths $f,v$, dyadic refinement of left sums gives
the Young estimate
\begin{equation}
 \left|\int_a^b f\dd v-f(a)(v(b)-v(a))\right|
 \le\frac{[f]_\alpha[v]_\alpha}{2^{2\alpha}-2}(b-a)^{2\alpha}.
 \label{r:young-bound}
\end{equation}
Indeed, the differences between successive dyadic sums are bounded by
$[f]_\alpha[v]_\alpha(b-a)^{2\alpha}2^{-2\alpha}2^{n(1-2\alpha)}$.
To control a block, consider the rescaled trajectory $X(v)=r^{-1}Z^\eps(t_b+r^2v)$.
By homogeneity its drift is $F(X)$, and its additive forcing has H\"older seminorm
at most $\eps\Lambda r^{2\alpha-1}$. Uniform bounds on $F$ on a slightly
larger compact set without collisions give, for small fixed $c$,
\begin{equation*}
 \sup_{v\le c}|X(v)-X(0)|\le Cc+c^\alpha,\qquad
 [X]_\alpha\le Cc^{1-\alpha}+\eps\Lambda r^{2\alpha-1}.
\end{equation*}
For $c$ small, these bounds keep $X$ in that set on $[0,c]$, so the radius stays
comparable to $r$. In physical variables, for
$f=\nabla\varphi(Z^\eps)^{\mathsf T}$, homogeneity yields
\begin{equation*}
 \|f\|_\infty\le Cr^m,\qquad
 [f]_\alpha\le Cr^{m-2}\Delta^{1-\alpha}
                         +C\eps\Lambda r^{m-1}.
\end{equation*}
Apply \eqref{r:young-bound} to $f$ and $\Sigma w$, and use
$\Delta\le cr^2$, to obtain \eqref{g:young-block-bound}.
Since $\rho\asymp r$ on the block, physical time divided by $r^2$ is comparable
to intrinsic time, which proves the last assertion.
\end{proof}

\section{Regularization by fractional noise}
\label{app:noise}

In \eqref{eq:model}, we write $B^{\HH}=(B_1^{\HH},B_2^{\HH},B_3^{\HH})$
for the noise, each coordinate of which has covariance \eqref{eq:covariance}.
Let $\mathcal D=\{x\in(\R^2)^3:x_i\ne x_j\text{ for }i\ne j\}$ be the set of
configurations without collisions,
and write $\mathcal V=(\mathcal V_1,\mathcal V_2,\mathcal V_3)$ for
the vortex velocity field in \eqref{d:vortices}.
For every continuous driving path and every $x\in\mathcal D$, subtracting the
additive path in \eqref{eq:model} gives an ordinary differential equation with a
time-dependent, locally Lipschitz vector field, so there is a unique maximal solution in
$\mathcal D$. Its \emph{lifetime} $\tau^\eps$ is the increasing limit of
the exit times from the sets
$\{\max_i|x_i|<n,\ \min_{i<j}|x_i-x_j|>n^{-1}\}$, $n\in\N$.
Constructing the solution through locally Lipschitz truncations of the vector field
and these exit times shows that the
maximal solution and its lifetime are measurable functions of the pair
$(x,\text{driving path})$.
If $\tau^\eps<\infty$ and the positions have limits as $t\uparrow\tau^\eps$,
we speak of a \emph{triple collision} when the three limits coincide, and of an
\emph{isolated binary collision} when exactly two of them coincide.

With $\Sigma=Q^{1/2}$ from \eqref{eq:relative-covariance}, the relative
equation is \eqref{d:forced-relative} with
$w=W^{\HH}=\Sigma^{-1}(B_2^{\HH}-B_1^{\HH},
B_3^{\HH}-B_1^{\HH})$ and $Z_0$ given by the initial pair differences.

\begin{theorem}\label{n:threshold}
Assume that the circulations are nonzero and $\Gamma_{\mathrm c}=0$.
For every $x\in\mathcal D$ and $\eps>0$, if
$\HH\geq\tfrac12$ then the solution of
\eqref{eq:model} is almost surely global and without collisions. If $\HH<\tfrac12$,
then for every $S>0$, with positive probability the maximal solution ends before
time $S$ in an isolated binary collision.
\end{theorem}
As shown after \eqref{eq:circulations}, the circulation condition implies that
the circulations of every nonempty group of vortices have a nonzero sum.
The proof uses this property when
$\HH\geq\tfrac12$; the statement for $\HH<\tfrac12$ holds without it.
For $\HH<\tfrac12$, the positive-probability event is that the \emph{first} collision
is binary and occurs before $S$. The theorem leaves open whether the first collision can also be triple.
For $\HH\ge\tfrac12$, the exceptional null set may depend on $x$ and on $\eps$.
A related regularization-by-noise result, the full well-posedness of point vortex
dynamics corresponding to stochastic 2D Euler equations, was proved in~\cite{FGP}.

We begin with a deterministic additive forcing. Consider
$X_i(t)=x_i+\int_0^t\mathcal V_i(X(r))\dd r+w_i(t)$,
where $w(0)=0$, $w$ is $\alpha$-H\"older continuous on $[0,S]$ with
$\alpha\geq\tfrac12$, and
$\max_i[w_i]_\alpha\le M$, where
$[f]_\alpha=\sup_{s<t}|f(t)-f(s)|/(t-s)^\alpha$.
Brownian paths are not $\tfrac12$-H\"older continuous, so the following two lemmas
only apply to $\HH>\tfrac12$; the Brownian case is treated separately.
A \emph{cluster} is a nonempty set $P\subset\{1,2,3\}$ of vortex labels, and its
weighted center is
$C_P=\sum_{i\in P}\gamma_iX_i/\sum_{i\in P}\gamma_i$, which is well defined by the
property just recalled.
The interactions between vortices of the same cluster cancel in the motion of $C_P$, so that
\begin{equation}
 |C_P(t)-C_P(s)|\leq C\int_s^t
       \sum_{i\in P,j\notin P}|X_i(r)-X_j(r)|^{-1}\dd r
       +CM|t-s|^\alpha ,
 \label{n:center}
\end{equation}
where the sum is empty when $P=\{1,2,3\}$. In this subsection, constants
may depend on the circulations, on $M$ and on $S$.

\begin{lemma}\label{n:modulus}
If the circulations of every cluster have a nonzero sum, then every
solution with the forcing above satisfies
$|X_i(t)-X_i(s)|\leq C|t-s|^{1/2}$ whenever $|t-s|\leq1$ and both times are smaller than
its lifetime. In particular, the particles cannot escape to infinity in finite time, and
if the lifetime is finite, the positions have finite limits at the lifetime, at least two of
which coincide.
\end{lemma}
\begin{proof}
We adapt the cluster argument of~\cite{DGC}, keeping track of the forcing. Set
$C_\gamma=\max_{P}\sum_{i\in P}|\gamma_i|/
|\sum_{i\in P}\gamma_i|$, the maximum being over all clusters, and choose $0<k<(64C_\gamma)^{-1}$.
We first observe that, for any three points and any $d>0$, the labels can be divided into
clusters of diameter at most $\delta$, at mutual distance at least $\delta/k$, where
\begin{equation*}
 c_0d\leq\delta<d,\qquad c_0=2(k/4)^4.
\end{equation*}
Indeed, put $q=k/4$. One of the four
intervals $[dq^m,dq^{m-1})$, $1\leq m\leq4$, contains none of the
three pair distances. Joining the pairs at distance less than $dq^m$ and taking
connected components gives clusters of diameter at most $2dq^m$, at mutual distance at
least $dq^{m-1}$, so that $\delta=2dq^m$ has the required properties. We call such a division a
\emph{partition at scale} $\delta$.

Fix $0<\eta\leq1$ and an interval $[t_1,t_1+h]$ contained in the
lifetime, with $h\leq c\eta^2$, where $c>0$ will be chosen independently of
$\eta$ and of the initial configuration. We construct partitions recursively. The first
one is constructed at time $t_1$ with $d=k\eta$, and $\delta_1$ is its scale.
Given the partition constructed at time $t_q$, with scale $\delta_q$, we stop if every particle
moves by less than $\delta_q/(8k)$ during the remainder of the interval.
Otherwise, $t_{q+1}$ is the first time at which some particle has
moved by $\delta_q/(8k)$ since $t_q$, and at time $t_{q+1}$ we construct a new partition
with $d=\delta_q/8$; its scale $\delta_{q+1}$ lies between
$c_0\delta_q/8$ and $\delta_q/8$. Until time $t_{q+1}$, distinct clusters of the partition
constructed at $t_q$ remain at mutual distance at least $3\delta_q/(4k)$, so by
\eqref{n:center} the weighted center of each of them moves by at most $C h/\delta_q+CMh^\alpha$.
As long as at most three partitions have been constructed, all scales are bounded below by
$c_0k(c_0/8)^2\eta$. Since $h\le1$ and $\alpha\ge1/2$,
$h^\alpha\le\sqrt h$, and hence, for each of these partitions,
\begin{equation*}
 \frac{Ch/\delta_q+CMh^\alpha}{\delta_q}
 \le \frac{Cc}{[c_0k(c_0/8)^2]^2}
       +\frac{CM\sqrt c}{c_0k(c_0/8)^2}.
\end{equation*}
We choose $c\le1$ such that the right-hand side is at most $C_\gamma$.

Suppose that $t_{q+1}$ is defined, let $i$ be a particle that has moved by
$\delta_q/(8k)$ at time $t_{q+1}$, and let $P$ be its cluster in the partition constructed
at $t_q$. At time $t_q$, $|X_i-C_P|\leq C_\gamma\delta_q$, and the center $C_P$ moves by at most
$C_\gamma\delta_q$, so that
\begin{equation*}
 |X_i(t_{q+1})-C_P(t_{q+1})|
 \geq\{(8k)^{-1}-2C_\gamma\}\delta_q.
\end{equation*}
Since $|X_i-C_P|\leq C_\gamma\operatorname{diam}P$, the diameter of $P$ at time $t_{q+1}$
is larger than $\delta_q$, and $P$ is split by the new partition, whose clusters have
diameter smaller than $\delta_q/8$. Clusters of the old partition remain at mutual distance at
least $3\delta_q/(4k)$, so none of them is merged with another, and the new partition is a
strict refinement of the old one. A partition of three labels can be strictly refined at most
twice, so at most three partitions are constructed, and the total displacement of every
particle is at most
\begin{equation*}
 \sum_{q\geq1}\frac{\delta_q}{8k}
 \leq\frac{\delta_1}{7k}<\eta/7.
\end{equation*}
Choosing $\eta=\sqrt{h/c}$ proves the modulus for $h\le c$, with displacement at most
$\sqrt h/(7\sqrt c)$. For $c<h\le1$, we divide the interval into
$n=\lceil h/c\rceil$ equal pieces, and the total displacement is at most
\begin{equation*}
 \frac1{7\sqrt c}\sum_{q=1}^n\sqrt{h/n}
 =\frac{\sqrt{nh}}{7\sqrt c}
 \le\frac{\sqrt{1+1/c}}{7\sqrt c}\sqrt h.
\end{equation*}
Further subdivision covers every bounded time interval. If the lifetime is finite, the
modulus shows that the positions are bounded and converge as $t$ tends to the lifetime.
If the limits were distinct, local existence would extend the
solution, contradicting maximality.
\end{proof}

\begin{lemma}\label{n:ae}
Assume that the circulations of every cluster have a nonzero sum, and fix an
$\alpha$-H\"older continuous forcing on $[0,S]$, with $\alpha>\tfrac12$.
Then, for Lebesgue-almost every initial configuration in $\mathcal D$, the solution
exists without collisions up to time $S$.
If the forcing is locally $\alpha$-H\"older continuous on $[0,\infty)$, the solution is global
for almost every initial configuration.
\end{lemma}
\begin{proof}
Subtracting $w$ gives an ordinary differential equation with a time-dependent
divergence-free vector field, whose flow preserves the six-dimensional volume:
the Jacobian determinant of the flow solves Liouville's equation with
zero divergence, so it equals one. At each fixed time $t$, the flow is injective on the set
of initial configurations whose lifetime exceeds $t$, by backward uniqueness.
Thus, for every measurable set of configurations $E$,
the change of variables formula gives
\begin{equation*}
 \int_{\mathcal D}\one_{\{t<\tau(x)\}}
          \one_E(X^x(t))\dd x\le |E|,
\end{equation*}
where $X^x$ is the solution from $x$ and $\tau(x)$ is its lifetime.

Fix the horizon $S$ and a bounded set of initial configurations. By Lemma~\ref{n:modulus},
all the corresponding trajectories stay, up to their lifetimes, in a common bounded region,
and a finite lifetime ends either in an isolated binary collision or in a triple collision.
Consider first a triple collision at time $\tau$. By the modulus of Lemma~\ref{n:modulus},
$|X_i(t)-X_j(t)|\leq C\sqrt{\tau-t}$. Divide $[0,S]$ by a grid of mesh $h$. At the last grid
point strictly before $\tau$, both $X_2-X_1$ and $X_3-X_1$ lie in disks
of radius $C\sqrt h$. Within the bounded region, the set of such configurations has
volume at most $Ch^2$, because the coordinates
$(X_1,X_2-X_1,X_3-X_1)$ have unit Jacobian and each of the two disks
has area $\pi C^2h$. There are at most
$\lfloor S/h\rfloor+1$ grid points, so by volume preservation the volume of the initial
configurations leading to a triple collision before time $S$ is at most
\begin{equation*}
 C(\lfloor S/h\rfloor+1)h^2\le C(Sh+h^2)\longrightarrow0.
\end{equation*}

Consider now an isolated binary collision of the vortices $i$ and $j$ at time $\tau$, and let $k$
be the third label. There is a time interval ending at $\tau$, which we call a terminal interval,
on which the third vortex stays at distance at least $a>0$ from the other two. Put
$q=X_i-X_j$, $v=w_i-w_j$, so $[v]_\alpha\le2M$. The identity
$|K(z)-K(\widetilde z)|=|z-\widetilde z|/(2\pi|z||\widetilde z|)$
gives, on this interval,
\begin{equation*}
 q(t)=q(s)+\int_s^t\left\{
   \frac{\gamma_i+\gamma_j}{2\pi}\frac{Jq(r)}{|q(r)|^2}
   +f(r)\right\}\dd r+v(t)-v(s),\qquad
 |f(r)|\leq\frac{|\gamma_k|}{2\pi a^2}|q(r)|.
\end{equation*}
We call a \emph{crossing} of the annulus $r\leq|q|\leq2r$ a time interval $[s,t]$ such that
$|q(s)|=2r$, $|q(t)|=r$, and $r\leq|q|\leq2r$ on $[s,t]$. We freeze the forcing at time $s$ by setting
$\widetilde q(u)=q(u)-v(u)+v(s)$. If $t-s\leq h$ and
$[v]_\alpha h^\alpha\leq r/4$, then $|\widetilde q|\ge3r/4$ on $[s,t]$, and
since $q\cdot Jq=0$, differentiation gives the radial bound
\begin{equation*}
 \left|\frac{\dd}{\dd u}|\widetilde q(u)|\right|
 \leq\frac{2|\gamma_i+\gamma_j|[v]_\alpha}{3\pi r^2}(u-s)^\alpha
       +\frac{|\gamma_k|}{\pi a^2}r.
\end{equation*}
Integrating from $s$ to $t$ and adding back the forcing increment at time $t$ gives
\begin{equation*}
 r\le [v]_\alpha h^\alpha
 +\frac{2|\gamma_i+\gamma_j|[v]_\alpha}{3\pi(1+\alpha)r^2}h^{1+\alpha}
 +\frac{|\gamma_k|}{\pi a^2}rh.
\end{equation*}
Let $h=cr^{3/(1+\alpha)}$. Dividing by $r$, we would obtain
\begin{equation*}
 1\le [v]_\alpha c^\alpha r^{(2\alpha-1)/(1+\alpha)}
 +\frac{2|\gamma_i+\gamma_j|[v]_\alpha}{3\pi(1+\alpha)}c^{1+\alpha}
 +\frac{|\gamma_k|c}{\pi a^2}r^{3/(1+\alpha)}\le\tfrac34:
\end{equation*}
here we choose $c>0$ such that the middle term is at most $1/4$, and then $r$
so small that each of the other two terms is at most $1/4$, which also
ensures $[v]_\alpha h^\alpha\le r/4$. This contradiction shows that every
crossing lasts longer than $h=cr^{3/(1+\alpha)}$.

A trajectory with an isolated binary collision on a terminal interval performs a
crossing of the annulus for every sufficiently small $r$: it suffices to take the first time at which
$|q|=r$ and the last preceding time at which $|q|=2r$. Hence the time it spends in
$\{r\leq|X_i-X_j|\leq2r\}$ is at least $h$.
This annulus has area $3\pi r^2$, so within the bounded region the corresponding set of
configurations has volume at most $Cr^2$. For a bounded set $U$ of initial configurations,
volume preservation and Fubini's theorem give
\begin{equation*}
 \int_U\frac1h\int_0^S\one_{\{t<\tau(x)\}}
 \one_{\{r\le|X_i^x(t)-X_j^x(t)|\le2r\}}\dd t\dd x
 \le\frac{CSr^2}{h}
 =\frac{CS}{c}r^{(2\alpha-1)/(1+\alpha)}\longrightarrow0.
\end{equation*}
Along the sequence $r=2^{-n}$, the indicator of the initial configurations leading to such a
collision is bounded by the lower limit of the normalized times spent in the annuli, and
Fatou's lemma shows that these configurations form a null set, even though the smallest
admissible $n$ may depend on the initial configuration.
Every isolated binary collision is covered by a countable union of such sets, indexed by the
pair, the bound on the initial set, the horizon, the separation $a=1/n$ and a rational starting time
of the terminal interval. This proves the lemma.
\end{proof}

It remains to pass from almost every initial configuration to a prescribed one.
For $\HH>\tfrac12$ we use one Gaussian direction of the noise to give the
configuration at a small time $\delta$ a density, and we then apply Lemma~\ref{n:ae}
to the remaining forcing.

\begin{proof}[Proof of Theorem~\ref{n:threshold} for $\HH>\tfrac12$]
Fix $x\in\mathcal D$, a horizon $S$, and
$\alpha\in(\tfrac12,\HH)$. Fractional Brownian paths are almost
surely $\alpha$-H\"older. Choose a bounded open neighborhood $D$ of $x$
whose closure lies in $\mathcal D$, and let
$C_D=\sup_D|D\mathcal V|$.
For a small $\delta>0$, take a smooth real function $f_\delta$ which
is zero near $0$, equal to one on $[\delta,S]$, and satisfies
$0\leq f_\delta\leq1$.
For $0<\beta<1$, define
\begin{equation*}
 I_{0+}^\beta f(t)=\frac1{\Gamma(\beta)}
       \int_0^t(t-r)^{\beta-1}f(r)\dd r,
 \qquad D_{0+}^\beta f=\frac{\dd}{\dd t}I_{0+}^{1-\beta}f.
\end{equation*}
Write $B^{\HH}(t)=\int_0^t K_{\HH}(t,r)\dd W_r$ with $W$ a standard
six-dimensional Brownian motion. The associated integral operator on controls is
$(K_{\HH}v)(t)=\int_0^tK_{\HH}(t,r)v(r)\dd r$.
In terms of fractional integrals, with a positive normalization
constant $c_{\HH}$,
\begin{equation*}
 K_{\HH}v
 =c_{\HH}I_{0+}^1
  \left[t^{\HH-1/2}I_{0+}^{\HH-1/2}
                  (t^{1/2-\HH}v)\right].
\end{equation*}
Consequently the function
\begin{equation*}
 v(t)=c_{\HH}^{-1}t^{\HH-1/2}
 D_{0+}^{\HH-1/2}\bigl(t^{1/2-\HH}f_\delta'(t)\bigr)
\end{equation*}
satisfies $K_{\HH}v=f_\delta$. Indeed, the function inside the
fractional derivative is smooth and zero near both endpoints,
$I_{0+}^{\HH-1/2}D_{0+}^{\HH-1/2}$ is the identity on it,
and the remaining ordinary integral is $\int_0^t f_\delta'(r)\dd r$.
Moreover $D_{0+}^{\HH-1/2}g=I_{0+}^{3/2-\HH}g'$ for such
functions $g$, so
\begin{equation*}
 \|v\|_{L^2(0,S)}^2
 \le \frac{S^3}{3c_{\HH}^2\Gamma(5/2-\HH)^2}
 \left\|\frac{\dd}{\dd t}
       \bigl(t^{1/2-\HH}f_\delta'(t)\bigr)\right\|_\infty^2<\infty.
\end{equation*}
In particular, $f_\delta=K_{\HH}v$ with $v\in L^2(0,S)$, so $f_\delta$ belongs to the
Cameron--Martin space of $B^{\HH}$; see \cite[Section~2]{NS} for the factorization of the kernel.

Define the Gaussian vector $\xi$ and residual path $R$ by
$\xi=\int_0^S v\dd W/\|v\|_2^2$ and
$R=B^{\HH}-\xi f_\delta$. Their covariances satisfy
\begin{equation*}
 \cov(\xi)=\|v\|_2^{-2}I_6,\qquad
 \cov(B^{\HH}(t),\xi)=f_\delta(t)\|v\|_2^{-2}I_6,
 \qquad \cov(R(t),\xi)=0.
\end{equation*}
Since $(\xi,R)$ is jointly Gaussian, $\xi$ is a nondegenerate Gaussian vector independent
of the whole path $R$, and $B^{\HH}=R+\xi f_\delta$.
We condition on $R$. For $a\in\R^6$, let $X^a$
be the local solution of \eqref{eq:model} with forcing $\eps(R+af_\delta)$.
The set of $a$ for which $X^a$ stays in $D$ up to time $\delta$ is open, and on this set
differentiation with respect to $a$ gives
\begin{equation*}
 D_aX^a(t)=\eps f_\delta(t)I_6+
             \int_0^tD\mathcal V(X^a(r))D_aX^a(r)\dd r,\quad
 |D_aX^a(\delta)-\eps I_6|
       \leq\eps C_D\delta\e^{C_D\delta}.
\end{equation*}
If $C_D\delta\e^{C_D\delta}<1/2$, the map $a\mapsto X^a(\delta)$ is
therefore a local diffeomorphism on this open set. Covering the set by countably many
neighborhoods on which this map is invertible, we see that the image of the Gaussian law of
$\xi$, restricted to this set, is absolutely continuous with respect to
Lebesgue measure.

All forcing increments after $\delta$ are $\eps[R(t)-R(\delta)]$, independent
of $a$. For this fixed H\"older forcing, Lemma~\ref{n:ae} shows that the set
$N(R)$ of positions at time $\delta$ leading to a collision before $S$ is
Lebesgue-null. By the measurability of the maximal solution as a function of the
initial position and of the driving path, $\{(y,R):y\in N(R)\}$ is jointly measurable,
and the conditional absolute continuity just proved shows that, on the event that the
solution stays in $D$ up to time $\delta$, a collision before time $S$ has probability zero.
Now let $\delta$ decrease to zero along a sequence. By local existence and continuity, every
sample path stays in $D$ up to time $\delta$ for all sufficiently small members of this sequence,
so a collision before time $S$ has probability zero. Lemma~\ref{n:modulus} excludes escape to
infinity in finite time, and since $S$ is arbitrary the solution is global.
\end{proof}

\begin{proof}[Proof of Theorem~\ref{n:threshold} for $\HH=\tfrac12$]
Apply Ref.~\cite[Theorem~1.1]{FM} with viscosity $\nu=\eps^2/2$ and independent
initial positions with everywhere positive Gaussian densities, independent of the noise.
Every nonempty cluster has nonzero total circulation, so the solution is almost surely
global and collision-free. Conditioning on the initial positions gives this conclusion
for Lebesgue-almost every initial configuration.
We upgrade this statement to a prescribed initial configuration; the argument
only involves the solution before its lifetime, so no transition law after a collision is needed.
Let $D_n\Subset\mathcal D$ be an increasing sequence of relatively compact domains
exhausting $\mathcal D$, and replace $\mathcal V$ by a smooth bounded vector field agreeing with
it on $D_n$. By Girsanov's theorem, the law of the resulting process
on every finite interval is absolutely continuous with respect to that of
$x+\eps B$, so its one-time marginals have densities.
Up to its exit time from $D_n$, this process agrees with the maximal
solution by local uniqueness, and letting $n\to\infty$ shows
that the law of the solution at time $t$ restricted to $\{t<\tau^\eps\}$,
$\Prob_x(X^\eps(t)\in\dd y,\,t<\tau^\eps)$, is absolutely continuous.
The Markov property of the local solution now gives, for $0<t<S$,
\begin{equation*}
 \Prob_x(t<\tau^\eps\leq S)
 =\E_x\left[\one_{\{t<\tau^\eps\}}
       \Prob_{X^\eps(t)}(\tau^\eps\leq S-t)\right]=0,
\end{equation*}
since the inner probability vanishes for Lebesgue-almost every starting point
by the result just recalled. Since local existence gives $\tau^\eps>0$ almost surely,
letting $t\downarrow0$ proves the assertion.
\end{proof}

\begin{remark}
Isolated binary collisions can be excluded directly in the Brownian case,
for every initial configuration and without appealing to~\cite{FM}.
Each pair logarithm in the Hamiltonian $H$ is harmonic in each of its arguments
and $H$ is conserved by the vortex drift, so It\^o's formula shows that
$H(X^\eps(t))=H(x)+\eps\int_0^t\nabla H(X^\eps(r))\cdot\dd B(r)$
is a continuous local martingale on $[0,\tau^\eps)$.
If, as $t\uparrow\tau^\eps<\infty$, one pair distance tended to zero while
the other two stayed bounded away from zero and infinity, exactly one logarithm
in $H$ would diverge and $H(X^\eps(t))$ would tend to $+\infty$ or $-\infty$.
This is impossible: as $t\uparrow\tau^\eps<\infty$, a continuous local martingale
converges to a finite limit on the event where its quadratic variation up to $\tau^\eps$ is finite,
and oscillates between $-\infty$ and $+\infty$ on the complementary event.
This argument is the rigorous counterpart of the cancellation in Eq.~\eqref{eq:bessel}.
It gives no information on triple collisions, because $H$ is
invariant under scaling when $\Gamma_{\mathrm c}=0$ and need not diverge at a triple collision.
\end{remark}

\begin{proof}[Proof of Theorem~\ref{n:threshold} for $\HH<\tfrac12$]
The proof has three steps. We first show that the \emph{free process}
$X(t)=x+\eps B^{\HH}(t)$, that is, the noise without the vortex interaction,
has a collision before time $S$ with positive probability, and that its first collision is
almost surely binary. We then use a fractional Girsanov transformation to add the vortex
velocity field without changing the events of zero probability.
A pair difference of the free process is
$Y(t)=x_i-x_j+\sqrt2\eps\widehat B^{\HH}(t)$ for a standard
planar fractional Brownian motion $\widehat B^{\HH}$.
For $\eta>0$, let
\begin{equation*}
 L_\eta=\int_{S/3}^{2S/3}\frac1{2\pi\eta}
                 \exp\{-|Y(t)|^2/(2\eta)\}\dd t.
\end{equation*}
The Gaussian density formula and dominated convergence give
\begin{equation*}
 \E L_\eta\longrightarrow
 m:=\int_{S/3}^{2S/3}\frac1{4\pi\eps^2t^{2\HH}}
       \exp\left\{-\frac{|x_i-x_j|^2}
                          {4\eps^2t^{2\HH}}\right\}\dd t>0.
\end{equation*}
For $S/3\le s<t\le2S/3$, the conditional variance of one coordinate of a standard
fractional Brownian motion at time $t$, given its value at time $s$, satisfies
\begin{equation*}
 t^{2\HH}-\frac{R_{\HH}(s,t)^2}{s^{2\HH}}
 \ge c|t-s|^{2\HH}.
\end{equation*}
To verify this, set $r=s/t$. The ratio of the left-hand side to
$|t-s|^{2\HH}$ is a continuous function of $r\in(0,1)$ which tends to one as $r\to0$
and as $r\to1$, and it is strictly positive because
$1-r^{\HH}<(1-r)^{\HH}<1+r^{\HH}$.
Therefore the joint density of $(Y(s),Y(t))$ is bounded by
$C|t-s|^{-2\HH}$. Adding independent Gaussian vectors to $Y(s)$ and $Y(t)$
convolves this density with another one, so the maximum of the density does not increase, and
\begin{equation*}
 \sup_{0<\eta\le1}\E L_\eta^2
 \le C\int_{S/3}^{2S/3}\int_{S/3}^{2S/3}|t-s|^{-2\HH}\dd s\dd t
 =\frac{2C(S/3)^{2-2\HH}}
        {(1-2\HH)(2-2\HH)}<\infty.
\end{equation*}
Denoting this bound by $C_1$, the second-moment (Paley--Zygmund) inequality gives, for small $\eta$,
\begin{equation*}
 \Prob(L_\eta\ge m/4)
 \ge\Prob(L_\eta\ge\tfrac12\E L_\eta)
 \ge\frac{(\E L_\eta)^2}{4\E L_\eta^2}
 \ge\frac{m^2}{16C_1}>0.
\end{equation*}
If $\min_{[S/3,2S/3]}|Y|\ge r>0$, then
$L_\eta\le S(2\pi\eta)^{-1}\e^{-r^2/(2\eta)}\to0$.
Consequently this minimum is at most $r$ with probability at least
$m^2/(16C_1)$, for every $r>0$, and letting $r\downarrow0$ shows that a
pair collision occurs strictly before $S$ with positive probability.
For hitting probabilities of fractional Brownian motion with a deterministic drift,
see also~\cite{EH}.

Next we show that the first collision of the free process is almost surely binary.
Let $Y=X_1-X_2$ and $D=(X_1+X_2)/2-X_3$. Their centered Gaussian parts have zero
covariance at all pairs of times, so the processes $Y$ and $D$ are independent.
Let $\tau_{12}$ be the first zero of $Y$. For each fixed $t>0$,
$D(t)$ has covariance $\tfrac32\eps^2t^{2\HH}I_2$ and hence a
density. Conditionally on the whole path of $Y$, $\tau_{12}$ is fixed, so
$\Prob(D(\tau_{12})=0\mid Y)=0$ on $\{\tau_{12}<\infty\}$.
If the first collision were triple, it would occur at $\tau_{12}$ with
$D(\tau_{12})=0$, an event of probability zero. By continuity, the third
particle then stays away from the colliding pair on a terminal time interval.

Finally, we transfer this event to the vortex equation. Choose
$p$ with $(1-\HH)^{-1}<p<2$. Gaussian negative moments give
\begin{equation*}
 \E\int_0^S|\mathcal V(X(t))|^p\dd t
 \leq C\sum_{i<j}\int_0^S
      \E|X_i(t)-X_j(t)|^{-p}\dd t
 \leq C\int_0^S t^{-\HH p}\dd t
 =\frac{CS^{1-\HH p}}{1-\HH p}<\infty.
\end{equation*}
The constant may depend on $\eps$. The required Gaussian estimate
is uniform in its mean, because
\begin{equation*}
 \sup_{z\in\R^2}\int_{\R^2}|y|^{-p}
            \frac{\e^{-|y-z|^2/2}}{2\pi}\dd y
 \le \frac1{2\pi}\int_{|y|<1}|y|^{-p}\dd y+1
 =\frac1{2-p}+1.
\end{equation*}
Dividing a pair difference by $\sqrt2\eps t^{\HH}$ gives the
bound, and $\HH p<1$ follows from $p<2$ and $\HH<1/2$. Since the free process
has densities at fixed times, Fubini's theorem shows that it spends zero Lebesgue time on the
collision set, where $\mathcal V$ may be defined arbitrarily.

Use the Volterra representation $B^{\HH}(t)=\int_0^t K_{\HH}(t,r)\dd W_r$.
For $\HH<1/2$, define the control $v$ by the inverse-kernel formula
of \cite[Section~2]{NS}, where $C_{\HH}>0$ is the kernel
normalization constant corresponding to the covariance \eqref{eq:covariance}:
\begin{equation*}
 v(t)=C_{\HH}\eps^{-1}t^{\HH-1/2}
       \int_0^t(t-s)^{-\HH-1/2}s^{1/2-\HH}
                   \mathcal V(X(s))\dd s.
\end{equation*}
Since $v(t)$ only depends on the free process up to time $t$, it has a progressively
measurable version, which we use. Since $(s/t)^{1/2-\HH}\leq1$, $|v|$ is bounded by
$C_{\HH}\eps^{-1}$ times the convolution of $|\mathcal V(X)|$ with
$t^{-\HH-1/2}\one_{(0,S)}(t)$.
Define $r$ by $1/r=3/2-1/p$; the choice of $p$ implies
$r(\HH+1/2)<1$, and Young's convolution inequality gives
\begin{equation*}
 \|v\|_{L^2(0,S)}\leq C_{\HH}\eps^{-1}
 \left(\frac{S^{1-r(\HH+1/2)}}{1-r(\HH+1/2)}\right)^{1/r}
                         \|\mathcal V(X)\|_{L^p(0,S)}<\infty
 \quad\hbox{almost surely}.
\end{equation*}
This formula inverts $K_{\HH}$ on this class. Indeed, approximate
$\mathcal V(X)$ in $L^p$ by smooth functions: by the preceding bound the corresponding
controls converge to $v$ in $L^2$, and fractional
inversion for smooth functions, together with the continuity of
$K_{\HH}:L^2(0,S)\to C([0,S])$, gives
$K_{\HH}v=\eps^{-1}\int_0^\cdot\mathcal V(X(s))\dd s$.
The continuity of $K_{\HH}$ follows from the Cauchy--Schwarz inequality and
$\|K_{\HH}(t,\cdot)-K_{\HH}(s,\cdot)\|_2=|t-s|^{\HH}$.

Let $\sigma_n=\inf\{t:\int_0^t|v(s)|^2\dd s\geq n\}$, with the
infimum of the empty set equal to infinity. The adapted control
$v\one_{[0,\sigma_n]}$ satisfies
$\E\exp\{\tfrac12\int_0^{S\wedge\sigma_n}|v(s)|^2\dd s\}
\le\e^{n/2}$, so by Novikov's criterion its stochastic exponential
is a true martingale. Under the equivalent
measure with density
\begin{equation*}
 \exp\left\{\int_0^S v(s)\one_{\{s\leq\sigma_n\}}\cdot\dd W_s
                 -\tfrac12\int_0^{S\wedge\sigma_n}|v(s)|^2\dd s\right\},
\end{equation*}
the process $\widetilde W=W-\int_0^\cdot v\one_{[0,\sigma_n]}\dd s$
is Brownian. Consequently $\widetilde B^{\HH}(t)=\int_0^t K_{\HH}(t,r)\dd\widetilde W_r$
is standard fractional Brownian motion. Volterra causality implies,
for $t\leq\sigma_n$,
\begin{equation*}
 X(t)=x+\int_0^t\mathcal V(X(s))\dd s
                         +\eps\widetilde B^{\HH}(t).
\end{equation*}
This is the localized fractional Girsanov argument of
\cite[Theorem~2.2]{NS}. Because the control is stopped, the argument needs no Markov
property of fractional Brownian motion.

The event that the free process has a binary first collision before $S$ has positive probability, and
$\int_0^S|v|^2<\infty$ almost surely, so for some $n$ the intersection of this event
with $\{\int_0^S|v|^2<n\}$ has positive probability, also under the equivalent measure.
On this event $\sigma_n>S$,
and local pathwise uniqueness identifies $X$ with the maximal vortex
solution up to the first collision. Since the free path has finite positions at the time of
its first collision, the maximal solution ends at that time with an isolated binary collision. Finally, the
maximal solution is a measurable function of its driving path, and
$\widetilde B^{\HH}$ is a standard fractional Brownian motion under
the new measure, so the positivity of this event proves the assertion for
\eqref{eq:model}, for every $S>0$.
\end{proof}

\section{Zero-noise theory}
\label{app:zero}
Throughout this section, $\HH\in[1/2,1)$ is fixed, and the initial configuration is
$Z^\eps(0)=Z_0=\sqrt T R_{\theta_0}\bar z$, as in
Appendix~\ref{app:mechanics}. The same realization of the noise is used for every $\eps$.
For $a_\eps>0$, $O_{\Prob}(a_\eps)$ denotes a random quantity whose ratio to
$a_\eps$ is bounded in probability, and $o_{\Prob}(a_\eps)$ one whose ratio to
$a_\eps$ tends to zero in probability. For estimates on an event $E$, extend
the error by zero on $E^c$ before applying these conventions.

For Brownian forcing, It\^o's formula involves the second-order operator $\trace(QD^2)$, and the
energy, the logarithm of the radius and the impulse satisfy
\begin{equation}
 \trace(QD^2H)=\trace(QD^2\log\rho)=0,\qquad \trace(QD^2I)=8\Gamma_{\mathrm c}=0.
 \label{g:ito-cancellation}
\end{equation}
Indeed, $\trace(QD^2)=2\Delta_q+2\Delta_p+
2\sum_{k=1}^2\partial_{q_k}\partial_{p_k}$ maps each pair logarithm $\log|v|$, with
$v=q$, $p$ or $p-q$, to $2\Delta\log|v|=0$ away from collisions, and a direct computation
on the quadratic polynomial $I$ gives the last identity.

\subsection{The Gaussian impulse}
\label{app:gaussian}
For $\Sigma=Q^{1/2}$, the kernel \eqref{d:impulse-kernel} is the one in
\eqref{eq:seed}, and the impulse functional $g$ of Lemma~\ref{r:passage} with
$w=W^{\HH}$ is $G_{\HH}$. Integration by parts identifies the ordinary integral
against $k'$ in \eqref{eq:seed} with the Wiener integral of the deterministic function $k$
against $W^{\HH}$, which is an It\^o integral when $\HH=1/2$.

\begin{lemma}
The variable $G_{\HH}$
is a nondegenerate centered Gaussian, with
\begin{equation}
 V_{\HH}:=\Var G_{\HH}
 =|\nabla I(\bar z)^{\mathsf T}\Sigma|^2T^{2\HH-1}
   \frac{\Gamma(2\HH+1)}{2\HH+1}
   \re\frac{\Gamma(3/2+i\omega)}
                  {\Gamma(2\HH+1/2+i\omega)}.
 \label{g:variance-formula}
\end{equation}
The sign of $G_{\HH}$ is symmetric and independent of its
absolute value. In particular,
$\Prob(G_{\HH}>0)=\Prob(G_{\HH}<0)=1/2$.
\end{lemma}

\begin{proof}
The integral against $k'$ in \eqref{eq:seed} is a continuous linear functional
of the path $W^{\HH}$ in the space of continuous paths vanishing at zero, so
$G_{\HH}$ is a centered Gaussian variable. To compute its variance, we use that
$\nabla I(z^0(t))=\sqrt{T-t}\,R_{\theta_0+\omega\log[T/(T-t)]}\nabla I(\bar z)$, that $Q$ commutes with
simultaneous rotations, and that $Q\J$ is skew-symmetric, which give
\begin{equation*}
 k(s)k(t)^{\mathsf T}
 =|\nabla I(\bar z)^{\mathsf T}\Sigma|^2\sqrt{(T-s)(T-t)}
   \cos\pa{\omega\log\frac{T-s}{T-t}}.
\end{equation*}
For $\HH>1/2$, the variance is given by the integral \eqref{eq:variance}, obtained by
differentiating the covariance of fractional Brownian motion in its two time variables:
the formula holds for step functions, and it extends to $k$ because $k$ is bounded
and $|s-t|^{2\HH-2}$ is locally integrable. Changing variables to
$x=(T-s)/T$, $y=(T-t)/T$, and then setting $y=xr$ on $0<y<x<1$, yields
\begin{align*}
 \frac{V_{\HH}}{|\nabla I(\bar z)^{\mathsf T}\Sigma|^2T^{2\HH-1}}
 &=2\HH(2\HH-1)
   \int_0^1x^{2\HH}\dd x
   \int_0^1r^{1/2}(1-r)^{2\HH-2}
                    \cos(\omega\log r)\dd r\\
 &=\frac{2\HH(2\HH-1)}{2\HH+1}
   \re\frac{\Gamma(3/2+i\omega)\Gamma(2\HH-1)}
                  {\Gamma(2\HH+1/2+i\omega)}.
\end{align*}
The recurrence $\Gamma(z+1)=z\Gamma(z)$ then gives \eqref{g:variance-formula}. For
$\HH=1/2$, the It\^o isometry gives directly
$V_{1/2}=T^{-2}|\nabla I(\bar z)^{\mathsf T}\Sigma|^2\int_0^T(T-t)\dd t=|\nabla I(\bar z)^{\mathsf T}\Sigma|^2/2$,
which is also the value of \eqref{g:variance-formula}.

It remains to check that $V_{\HH}>0$ for $\HH>1/2$, which we do without
determining the sign of the quotient of gamma functions.
The Hessian has the form $D^2I=M\otimes I_2$, where the $2\times2$ matrix $M$ has
determinant $4\gamma_1\gamma_2\gamma_3\Gamma_{\mathrm{tot}}\ne0$. Thus
$\nabla I(\bar z)=D^2I\,\bar z\ne0$. Since $\Sigma$ is invertible, $k(0)\ne0$.
For $0<\beta<1$ and $\lambda>0$,
\begin{equation*}
 |t|^{-\beta}
 =\frac1{\Gamma(\beta)}\int_0^\infty
       \lambda^{\beta-1}\e^{-\lambda|t|}\dd\lambda,
 \qquad
 \e^{-\lambda|t|}=\frac1\pi\int_\R\frac{\lambda\,\e^{i\xi t}}{\lambda^2+\xi^2}\dd\xi.
\end{equation*}
Extend $k$ by zero outside $[0,T]$. Since $k$ is bounded and $|s-t|^{-\beta}$
is integrable on $[0,T]^2$, Fubini's theorem applies to the first identity.
Applying the second at each fixed $\lambda$ gives
\begin{equation*}
 \int_{\R^2}k(s)k(t)^{\mathsf T}|s-t|^{-\beta}\dd s\dd t
 =\frac1{\pi\Gamma(\beta)}\int_0^\infty\!\!\int_\R
   \frac{\lambda^\beta|\widehat k(\xi)|^2}{\lambda^2+\xi^2}\dd\xi\dd\lambda,
\end{equation*}
where $\widehat k(\xi)=\int_\R \e^{i\xi t}k(t)\dd t$. The right-hand side is positive,
because $\widehat k$ is continuous and not identically zero.
Taking $\beta=2-2\HH$ proves $V_{\HH}>0$. Symmetry and
independence of sign and modulus follow from the centered Gaussian
density.
\end{proof}

For $w=W^{\HH}$, both limits in
Lemma~\ref{g:variation} tend to $TG_{\HH}$ as $t\uparrow T$, by
\eqref{eq:seed}, and the impulse functional $g$ of
Lemma~\ref{r:passage} is the Gaussian variable $G_{\HH}$.

\subsection{Regular outgoing branches}
\label{app:regular-selection}
The phase constants $\beta_\sigma$ and the vortex phases $\alpha_{i,\sigma}$ are defined
in Appendix~\ref{app:phase}. We apply Lemma~\ref{r:passage} to the paths of $W^{\HH}$,
using the same path for every amplitude $\eps$. Since that lemma holds for every
continuous path, the resulting convergence holds almost surely.
\begin{theorem}\label{z:regular}
Suppose that the collapsing shape $u_-$ is regular, or equivalently that
\eqref{d:regularity} holds. Let $\sigma=\sgn G_{\HH}$
and let $\Phi_\sigma^\eps$ be the phase in \eqref{eq:phase}. Write
$r_\sigma(t)=\sqrt{2A_{+,\sigma}(t-T)}$ for $t>T$.
For every compact interval $[t_0,t_1]\subset(T,\infty)$,
\begin{equation}
 \sup_{t\in[t_0,t_1]}
 \abs{Z^\eps(t)-r_\sigma(t)R_{\Phi_\sigma^\eps(t)}
                  \iota(u_{+,\sigma})}
 \longrightarrow0
 \quad\hbox{almost surely}.\label{z:regular-path}
\end{equation}
Consequently $u(Z^\eps(t))\to u_{+,\sigma}$ uniformly on $[t_0,t_1]$ almost surely,
and its law at each $t>T$ tends weakly to $\frac12\delta_{u_{+,+}}+\frac12\delta_{u_{+,-}}$.
For vortex $i$, let $\Theta_i^\eps(t)$ be its angle about the
initial weighted center. With $\alpha_{i,\sigma}$ as in
\eqref{d:angle-constant}, we have
\begin{equation}
 \Theta_i^\eps(t)=\alpha_{i,\sigma}(t)
 +\kappa_\sigma\log\eps
 +\kappa_\sigma\log|G_{\HH}|+o(1)
 \quad\hbox{in }\T,\ \hbox{almost surely}.
\end{equation}
These statements hold jointly for the three vortices and uniformly on $[t_0,t_1]$.
Each of the two branches is selected with probability $1/2$, independently of
$|G_{\HH}|$.
\end{theorem}

\begin{proof}[Proof of Theorem~\ref{z:regular}]
We apply Lemma~\ref{r:passage} with $w=W^{\HH}$, for which $g=G_{\HH}$,
and $G_{\HH}\ne0$ almost surely.
For almost every path, the lemma gives the absence of collisions for all sufficiently small
$\eps$, together with \eqref{z:regular-path}.
The convergence of the shape distribution follows from the uniform continuity of $u$
near the compact orbits of the limiting self-similar expansions, and the symmetry of
$G_{\HH}$ gives the probabilities of the two branches,
since its sign is independent of $|G_{\HH}|$.

We take the initial weighted center as origin. The expression for $C^\eps$ following
\eqref{eq:invariants} gives $\sup_{t\le t_1}|C^\eps(t)|=O(\eps)$
almost surely. The positions of the vortices relative to their weighted center are fixed linear
functions of $Z^\eps$, so \eqref{z:regular-path} shows that they are uniformly approximated by
$r_\sigma(t)R_{\Phi_\sigma^\eps(t)}c_i(u_{+,\sigma})$, $i=1,2,3$.
These approximating positions have moduli bounded below by
$\min_{i,\sigma} r_\sigma(t_0)|c_i(u_{+,\sigma})|>0$, so the inequality
$d_{\T}(\arg v,\arg v')\le\pi |v-v'|/\min(|v|,|v'|)$ for nonzero
planar vectors gives the three angle approximations jointly and
uniformly. The argument of each approximating position is the sum of
$\alpha_{i,\sigma}(t)$ in \eqref{d:angle-constant} and the two
logarithmic terms.

The limiting paths can also be joined continuously through $T$.
Before $T-\delta$, ordinary continuous dependence gives uniform
convergence to $z^0$. Choose the incoming radius $d_0=\sqrt{2\delta}$ and the outgoing
radius $\varrho=\sqrt{4A_{+,\sigma}\delta}$ in Lemma~\ref{r:passage}. For small $\delta$ the
passage estimates apply, and the corresponding section times tend to
$T-2\delta$ and $T+2\delta$, so that for small $\eps$ these sections bracket
$[T-\delta,T+\delta]$. Between these two times, the radius decreases from $d_0$ in the source
part, is at most $C_g\sqrt\eps$ in the middle part, and increases to $\varrho$ in the sink part,
while all shapes stay in a fixed compact subset of $\M$. Therefore
\begin{equation*}
 \limsup_{\eps\downarrow0}
 \sup_{|t-T|\le\delta}|Z^\eps(t)|
 \le C\max\{\sqrt{2\delta},\sqrt{4A_{+,\sigma}\delta}\}
 \le C\sqrt\delta.
\end{equation*}
The deterministic
approximating paths, before and after $T$, satisfy the same bound, and
letting $\delta\downarrow0$ shows that the approximation, and every subsequential limit
along which the phases converge, also hold in the uniform topology on bounded physical-time
intervals containing $T$, with value zero at the collapse time in relative coordinates.
\end{proof}

\subsection{Noise increments along a passage}
\label{app:increments}
For a regular branch, Lemma~\ref{r:passage}, which controls the
translated trajectory $Y^\eps=Z^\eps-\eps\Sigma W^{\HH}$, is sufficient.
The analysis near the collinear endpoint of the exceptional shape requires more precise
bounds on the energy, impulse and log radius of $Z^\eps$ itself. All three have
vanishing It\^o correction by \eqref{g:ito-cancellation}.
By a \emph{passage} we mean a random time interval $[\tau,\varsigma]$ during which the shape
of $Z^\eps$ stays in a fixed compact subset of $\M$.
For $\varphi=H,\log\rho,I$ put $m_\varphi=-1,-1,1$, respectively, so that
$|\nabla\varphi(z)|\le C\rho(z)^{m_\varphi}$ whenever the shape of $z$ lies in a
fixed compact subset of $\M$, and set
\begin{equation*}
 N_\varphi(t)=\varphi(Z^\eps(t))-\varphi(Z_0)
 -\int_0^t\nabla\varphi(Z^\eps(r))\cdot F(Z^\eps(r))\dd r.
\end{equation*}
Since $F\cdot\nabla H=F\cdot\nabla I=0$ and $F\cdot\nabla\log\rho=A/\rho^2$,
$N_H$ and $N_I$ are the increments of $H$ and $I$ along $Z^\eps$, while
$N_{\log\rho}$ is the increment of $\log\rho$ minus the integral of $A$ in intrinsic time.
By It\^o's formula and \eqref{g:ito-cancellation} when $\HH=\tfrac12$,
and by the Young chain rule when $\HH>\tfrac12$,
\begin{equation*}
 N_\varphi(t)=\eps\int_0^t\nabla\varphi(Z^\eps(r))^{\mathsf T}\Sigma\dd W_r^{\HH},
\end{equation*}
up to the lifetime, which is almost surely infinite for each fixed $\eps>0$ by Theorem~\ref{n:threshold}.
Below, $s$ denotes the intrinsic time \eqref{eq:intrinsic-time} along $Z^\eps$.

\begin{lemma}\label{g:increments}
Fix a compact set $\K\subset\M$ and a horizon $S$. Let $\tau\le\varsigma\le S$
be random times, let $E$ be an event on which the shape of $Z^\eps$ lies in
$\K$ throughout $[\tau,\varsigma]$, and let
$\Delta_\varphi=\sup_{\tau\le t\le\varsigma}|N_\varphi(t)-N_\varphi(\tau)|$.
\begin{enumerate}
\item[(i)] If $\HH=\tfrac12$ and $\tau$ is a stopping time, then for all $x,y>0$
\begin{equation*}
 \Prob\Bigl(E,\ \Delta_\varphi\ge x,\
 \eps^2\int_{s(\tau)}^{s(\varsigma)}\rho^{2m_\varphi+2}\dd s<y\Bigr)
 \le\frac{Cy}{x^2}.
\end{equation*}
\item[(ii)] If $\HH>\tfrac12$, fix $\alpha\in(\tfrac12,\HH)$ and a bound
$\Lambda\ge[\Sigma W^{\HH}]_{\alpha;[0,S]}$. Divide $[s(\tau),s(\varsigma)]$ into
consecutive intervals of length at most $\lambda$, and let $r_n$ be the radius at the
beginning of the $n$-th interval. If $\lambda$ is sufficiently small, depending on
$\K$, and $\eps\Lambda r_n^{2\alpha-1}\le1$ for every $n$, then on $E$
\begin{equation*}
 \Delta_\varphi\le C\eps\Lambda\sum_n r_n^{m_\varphi+2\alpha}
 \bigl(1+\eps\Lambda r_n^{2\alpha-1}\bigr).
\end{equation*}
\end{enumerate}
The constants depend only on $\K$, $\Sigma$ and, in (ii), on $\alpha$.
\end{lemma}

\begin{proof}
(i) The process $M_t=N_\varphi(t)-N_\varphi(t\wedge\tau)$ is a continuous local
martingale, because $\tau$ is a stopping time, and while the shape lies in $\K$
its quadratic variation grows at rate
$\eps^2|\nabla\varphi(Z^\eps)^{\mathsf T}\Sigma|^2\le C\eps^2\rho^{2m_\varphi}$.
Since $\dd t=\rho^2\dd s$, on $E$ we have
$\langle M\rangle_\varsigma\le C\eps^2\int_{s(\tau)}^{s(\varsigma)}\rho^{2m_\varphi+2}\dd s$.
Let $\vartheta=\inf\{t:\langle M\rangle_t\ge Cy\}\wedge S$, a stopping time.
On the event in the statement $\langle M\rangle_\varsigma<Cy$, hence $\varsigma\le\vartheta$ and
$\Delta_\varphi\le\sup_{t\le\vartheta}|M_t|$. The stopped process $M_{\cdot\wedge\vartheta}$
is a square-integrable martingale with $\langle M\rangle_\vartheta\le Cy$, and Doob's
$L^2$ inequality gives $\Prob(\sup_{t\le\vartheta}|M_t|\ge x)\le 4Cy/x^2$.
In this argument only $\tau$ and $\vartheta$ are required to be stopping times; $\varsigma$
may be an arbitrary random time.

(ii) On each interval, Lemma~\ref{g:young-block} applies with $w=W^{\HH}$ and
starting radius $r_n$, since intervals of small intrinsic length have physical
length at most $cr_n^2$; it bounds the increment of $N_\varphi$, also up to
intermediate times, by $C\eps\Lambda r_n^{m_\varphi+2\alpha}(1+\eps\Lambda r_n^{2\alpha-1})$.
Summing over the intervals proves the claim.
\end{proof}

The incoming energy is controlled as follows.

\begin{lemma}\label{r:incoming-energy}
Fix an outgoing orbit $\Gamma_\sigma$ of $u_-$, regular or not, and a transverse section as in
Corollary~\ref{r:finite-section}, and let $t_\eps$ be the time of the first crossing of this
section, capped at $T+1$ (with $t_\eps=T+1$ if no crossing occurs by then).
Take $w=W^{\HH}$. For $\HH\ge\tfrac12$, on the event
$\{\sgn G_{\HH}=\sigma\}$,
\begin{equation*}
 h(u(Z^\eps(t_\eps)))-h_0=o_{\Prob}(\eps^{2/3}).
\end{equation*}
More precisely, the energy error is
$O_{\Prob}(\eps\sqrt{|\log\eps|})$ when $\HH=\tfrac12$,
and is $O(\eps)$ pathwise when $\HH>\tfrac12$.
\end{lemma}
\begin{proof}
Let $E_\sigma=\{\sgn G_{\HH}=\sigma\}$. On $E_\sigma$, for all sufficiently small
$\eps$, Corollary~\ref{r:finite-section} gives $t_\eps\to T$, a compact
subset of $\M$ containing the shapes of $Y^\eps$ up to time $t_\eps$,
$\rho(Y^\eps)\ge c_w\sqrt\eps$, and an intrinsic duration of $[0,t_\eps]$
at most $a_0^{-1}|\log\eps|+C_w$. Since $|Z^\eps-Y^\eps|=O_w(\eps)$ on bounded
time intervals, the pair distances of $Z^\eps$ and $Y^\eps$ are comparable, the
shapes of $Z^\eps$ lie in a slightly larger compact set $\K$, and the intrinsic
clocks of the two trajectories are comparable. Note that $H(Z^\eps(t))-h_0=N_H(t)$.

For Brownian noise, put $b_\eps=\eps\sqrt{\log(e/\eps)}$ and apply
Lemma~\ref{g:increments}(i) with $\varphi=H$, $\tau=0$, $\varsigma=t_\eps$
and $y=K_0b_\eps^2$. Since $m_H=-1$, the integral in the lemma is
$\eps^2$ times the intrinsic duration, so
\begin{equation*}
 \Prob\bigl(E_\sigma,\ |N_H(t_\eps)|\ge R b_\eps\bigr)
 \le\Prob\bigl(E_\sigma\smallsetminus E'\bigr)
 +\Prob\bigl(E',\ \eps^2 s(t_\eps)\ge K_0b_\eps^2\bigr)+\frac{CK_0}{R^2},
\end{equation*}
where $E'\subset E_\sigma$ is the event that the section is crossed by $T+1$
and the shape stays in $\K$ up to the crossing.
The first two terms tend to zero in the successive limits
$\eps\downarrow0$ and $K_0\uparrow\infty$, by the pathwise bounds just recalled,
and then the last term is small for large $R$.

For $\HH>\tfrac12$, apply Lemma~\ref{g:increments}(ii) with $\varphi=H$ and
$\Lambda=[\Sigma W^{\HH}]_{\alpha;[0,T+1]}$, which is almost surely finite.
Since the radii are bounded, the smallness condition holds for small $\eps$, and
the bound reads $C\eps\Lambda\sum_nr_n^{p}(1+\eps\Lambda r_n^{p})$ with $p=2\alpha-1>0$.
Use blocks of intrinsic length $\lambda$, shortening the last block of each part.
Up to the incoming crossing $\rho(Y^\eps)=d_0$, the radius is bounded below
and the intrinsic duration is bounded, so these blocks contribute $O(\eps)$.
In the source part, \eqref{r:source-claim} and the comparability of the clocks give
$r_n\le Cd_0\e^{-cn\lambda}$ (counting blocks from the crossing) for some $c>0$, and these blocks contribute $O(\eps)$.
The bounded intrinsic duration of the middle part is covered by finitely many intervals
with $r_n\asymp\sqrt\eps$, which contribute $O(\eps^{\alpha+1/2})$.
Hence $N_H(t_\eps)=O(\eps)$.
Finally, $b_\eps/\eps^{2/3}=\eps^{1/3}\sqrt{\log(e/\eps)}\to0$
and $\eps/\eps^{2/3}\to0$.
\end{proof}

\subsection{The exceptional collapsing shape}
\label{app:exceptional}

In this subsection $u_-$ is the exceptional collapsing shape of Theorem~\ref{d:classification}.
We use the collinear endpoint $u_{\mathrm c}$, the local coordinates $(y,j)$ near it, and
the constants $c,d,a$ of \eqref{d:exception-constants}. We call \emph{positive branch} the
outgoing orbit with $j>0$, which approaches $u_{\mathrm c}$ from the side where $ay>0$
(Lemma~\ref{d:slow-approach}), and \emph{negative branch} the outgoing orbit with $j<0$,
which is a regular branch ending at $u_-^{*}$, with phase constant
$\beta_-$ defined in \eqref{d:phase-constants}.

\begin{theorem}\label{e:theorem}
Assume $\tfrac12\le\HH<1$ and
$h(u_-)=h(u_{\mathrm c})$, and let
$\Phi_-^\eps$ be the phase \eqref{eq:phase} of the negative branch, with $A_{+,-}=1/2$,
$\nu_{+,-}=\omega$ and $\kappa_-=-2\omega$.
For every $T<t_0<t_1<\infty$,
\begin{equation}
 \sup_{t_0\le t\le t_1}
 \left|Z^\eps(t)
 -\one_{\{G_{\HH}<0\}}\sqrt{t-T}\,
 R_{\Phi_-^\eps(t)}\iota(u_-^{*})\right|
 \longrightarrow0
 \quad\hbox{in probability}.
 \label{e:path}
\end{equation}
On the event $\{G_{\HH}>0\}$, the following more precise statements
hold, uniformly on $[t_0,t_1]$ and in probability:
\begin{equation}
 u(Z^\eps(t))\longrightarrow u_{\mathrm c},
 \qquad
 \frac{\rho(Z^\eps(t))^6}{\eps}
 \longrightarrow
 9T G_{\HH}\frac{a^2d}{c}(t-T)^2.
 \label{e:scale}
\end{equation}
In particular, for every $t>T$,
\begin{equation*}
 \operatorname{Law}\bigl(u(Z^\eps(t))\bigr)
 \Longrightarrow
 \tfrac12\delta_{u_{\mathrm c}}
 +\tfrac12\delta_{u_-^{*}}.
\end{equation*}
In absolute coordinates, on the event $\{G_{\HH}>0\}$ the three vortices converge to
the deterministic collapse point.
The path approximation also holds uniformly on every $[0,t_1]$ if
the approximating path is defined to equal $z^0$ before $T$ and zero
at $T$, so that the approximation includes the collapse time.
\end{theorem}

For $\HH>\tfrac12$, the estimates below hold pathwise on $\{G_{\HH}\ne0\}$, so
\eqref{e:path} and \eqref{e:scale} hold almost surely. For Brownian noise we use
martingale bounds to obtain convergence in probability.

The scale in \eqref{e:scale} is explained by the quadratic contact in \eqref{eq:tangency}.
If the energy error is negligible, then
$y^2\sim(d/c)I/\rho^2$ and, on the side where $ay>0$,
$\rho A\sim |a|\sqrt{dI/c}$. In the absence of noise
$\mathrm d(\rho^3)/\mathrm dt=3\rho A$, so the cube of the
radius should grow at a rate of order $\sqrt\eps$.
The proof makes this computation robust under noise by controlling the
energy up to $o_{\Prob}(\eps^{2/3})$ and the impulse up to
$o_{\Prob}(\eps)$, and by removing the remaining noise in the radial equation exactly
with an integrating factor.

In the rest of this subsection, all coordinates are those of the solution $Z^\eps$.
Let $t^\eps(s)$ be the inverse of the intrinsic clock
\eqref{eq:intrinsic-time} along $Z^\eps$, with $s=0$ at $t=0$;
all H\"older estimates refer to the noise as a function of physical time. Set
$U_s^\eps=u(Z^\eps(t^\eps(s)))$ and
$\ell_s^\eps=\log\rho(Z^\eps(t^\eps(s)))$.

\begin{lemma}\label{e:noise}
Fix a compact set $\K\subset\M$, positive constants
$K,R$, and a bounded interval of physical time.
Consider a passage in this interval during which the shape of $Z^\eps$ stays in
$\K$, whose intrinsic duration is at most $K\eps^{-1/3}$, and along which
$\rho\le R\eps^{1/6}$. Let $s_{\e}$ be its initial intrinsic
time. In the Brownian case we assume that the passage begins at a stopping time, and
we allow it to be empty. Put
\begin{equation*}
 \eta^\eps(s)=\ell_s^\eps-\ell_{s_{\e}}^\eps
 -\int_{s_{\e}}^s A(U_r^\eps)\dd r.
\end{equation*}
For Brownian noise, the suprema over the passage of the changes of $h$ and $I$, and
of $|\eta^\eps|$, are respectively
\begin{equation*}
 O_{\Prob}(\eps^{5/6}),\qquad
 O_{\Prob}(\eps^{7/6}),\qquad
 O_{\Prob}(\eps^{5/6}).
\end{equation*}
For $\HH>\tfrac12$, fix
$\alpha\in(\tfrac12,\HH)$ and a bound for the $\alpha$-H\"older norm of the
driving path on the given time interval. The corresponding bounds, valid for every path
satisfying this bound, are
\begin{equation*}
 O(\eps^{1/2+\alpha/3}),\qquad
 O(\eps^{5/6+\alpha/3}),\qquad
 O(\eps^{1/2+\alpha/3}).
\end{equation*}
The constants depend only on $\K$, $K$, $R$, the time interval and, for
$\HH>\tfrac12$, the H\"older bound. In both cases the three
quantities are, respectively,
$o_{\Prob}(\eps^{2/3})$, $o_{\Prob}(\eps)$, and
$o_{\Prob}(1)$.
\end{lemma}

\begin{proof}
On the passage, $\eta^\eps(s)=N_{\log\rho}(t^\eps(s))-N_{\log\rho}(t^\eps(s_{\e}))$,
while the changes of $h=H$ and $I$ are the increments of $N_H$ and $N_I$.
For Brownian noise, the assumptions on the passage give
\begin{equation*}
 \eps^2\int\rho^{2m_\varphi+2}\dd s
 \le\eps^2K\eps^{-1/3}(R\eps^{1/6})^{2m_\varphi+2},
\end{equation*}
which equals $K\eps^{5/3}$ for $H$ and $\log\rho$, and $KR^4\eps^{7/3}$ for $I$.
Lemma~\ref{g:increments}(i), applied with $y$ slightly larger than this deterministic bound,
bounds $\Prob(\Delta_\varphi\ge x)$ by
$C K\eps^{5/3}x^{-2}$ for $H$ and $\log\rho$, and $C K R^4\eps^{7/3}x^{-2}$ for $I$.
The Brownian rates follow.

For $\HH>\tfrac12$, let $\Lambda$ bound $[\Sigma W^{\HH}]_\alpha$ on the
observation interval and divide the passage into at most
$1+\lceil K\eps^{-1/3}/\lambda\rceil$ intervals of intrinsic length at most $\lambda$.
Every starting radius satisfies $r_n\le R\eps^{1/6}$, so that
$\eps\Lambda r_n^{2\alpha-1}\le\eps\Lambda(R\eps^{1/6})^{2\alpha-1}\to0$,
and Lemma~\ref{g:increments}(ii) bounds $\Delta_\varphi$ by
$C\eps^{-1/3}\cdot\eps\cdot\eps^{(m_\varphi+2\alpha)/6}
=C\eps^{2/3+(m_\varphi+2\alpha)/6}$, with $C$ depending on $\Lambda$, $K$ and $R$.
This is $O(\eps^{1/2+\alpha/3})$ for $H$ and $\log\rho$, and
$O(\eps^{5/6+\alpha/3})$ for $I$. The same physical-time H\"older norm controls all
intervals, including those with random endpoints; since it is almost surely finite,
these bounds give the stated probabilistic conclusions as $\Lambda$ increases.
\end{proof}

\begin{proof}[Proof of Theorem~\ref{e:theorem}]
The negative branch is a regular branch with endpoint
$u_-^{*}$, so on the event $\{G_{\HH}<0\}$ the proof of Theorem~\ref{z:regular} applies,
and $A(u_-^{*})=1/2$, $\Omega(u_-^{*})=\omega$ give the phase in
\eqref{e:path}. It remains to study the event $\{G_{\HH}>0\}$, on which the shape
follows the positive branch.

Fix $0<g_-<g_+<\infty$; the estimates below are proved on the event
$\{g_-\le TG_{\HH}\le g_+\}$, while all martingale estimates are made under the
original probability measure, before restricting to this event. At the end of the proof
we let $g_-$ decrease to zero and $g_+$ increase to infinity. We choose a coordinate
neighborhood of $u_{\mathrm c}$ so small that the remainder in the energy expansion
\eqref{eq:tangency} is at most $(c y^2+d j)/10$ for $j\ge0$, and
$\delta>0$ so small that the rectangle
$|y|\le2\delta$, $|j|\le4(c/d)\delta^2$ lies inside this neighborhood.
The arc $\{|y|=\delta,\ ay>0\}$ near $u_{\mathrm c}$ is a transverse section of the positive
branch, and we let the \emph{entry time} $t_{\e}^\eps$ be the time of its first
crossing, as in Corollary~\ref{r:finite-section}: we set $t_{\e}^\eps=\infty$ if the shape
leaves the rectangle $\mathcal S$ around $u_-$ through the side where $j<0$, or leaves the fixed
compact neighborhood of the positive branch, before crossing the section. Since it is defined by
successive hitting times of fixed sets,
$t_{\e}^\eps$ is a stopping time for Brownian noise.
When $t_{\e}^\eps<\infty$, we write
$s_{\e}^\eps$ for its intrinsic time and set
$\rho_{\e}^\eps=\rho(Z^\eps(t_{\e}^\eps))$.
Corollary~\ref{r:finite-section} and Lemma~\ref{r:incoming-energy} give
\begin{equation}
 t_{\e}^\eps\longrightarrow T,\qquad
 \rho_{\e}^\eps\asymp\sqrt\eps,\quad
 \frac{I(Z^\eps(t_{\e}^\eps))}{\eps}
   \longrightarrow TG_{\HH},\qquad
 h(U_{s_{\e}^\eps}^\eps)-h(u_{\mathrm c})
   =o_{\Prob}(\eps^{2/3}).
 \label{e:entry}
\end{equation}
The constants in $\asymp$ may depend on $g_-,g_+,\delta$. The proof below needs the
bound of Lemma~\ref{r:incoming-energy} on the energy $h(U)=H(Z^\eps)$ of the solution
itself, with error $o_{\Prob}(\eps^{2/3})$; Lemma~\ref{r:passage} only controls the
translated trajectory.

After the entry time, the shape approaches $u_{\mathrm c}$ slowly, and we call
\emph{slow passage} the part of the trajectory after $t_{\e}^\eps$. To prove bounds along
the slow passage without assuming in advance its duration or its scale, we stop it as soon as
one of these bounds fails, and then show that this does not happen before time $t_1$. Write
$\rho_s=\rho(Z^\eps(t^\eps(s)))$ and
$I_s=I(Z^\eps(t^\eps(s)))$ within this proof; abbreviate
$U_s=U_s^\eps$ and put $y_s=\im U_s$. Let
$\eta^\eps$ be the remainder defined in Lemma~\ref{e:noise}.
We introduce positive constants $K,R,\zeta$, whose values will be fixed in this order below,
and deterministic constants $0<c_{\e}<C_{\e}$ as in \eqref{e:entry}.
The slow passage is taken to be nonempty only if the following \emph{entry conditions} hold:
\begin{equation*}
 c_{\e}\sqrt\eps\le\rho_{\e}^\eps
       \le C_{\e}\sqrt\eps,
 \quad \tfrac34g_-\eps\le I_{s_{\e}^\eps}
       \le\tfrac32g_+\eps,\quad
 |h(U_{s_{\e}^\eps})-h(u_{\mathrm c})|
       \le\tfrac12\zeta\eps^{2/3}.
\end{equation*}
These conditions only involve the solution up to time $t_{\e}^\eps$, and by
\eqref{e:entry} the probability that they fail on the event $\{g_-\le TG_{\HH}\le g_+\}$
tends to zero. The slow passage is stopped at the first time at which the physical time
reaches $t_1$, the intrinsic time reaches
$s_{\e}^\eps+K\eps^{-1/3}$, the radius reaches
$R\eps^{1/6}$, or one of the following conditions holds:
\begin{equation}
 I_s\notin(\tfrac12g_-\eps,2g_+\eps),\qquad
 |h(U_s^\eps)-h(u_{\mathrm c})|=\zeta\eps^{2/3},
 \qquad ay_s=0\quad\hbox{or}\quad |y_s|=2\delta.
\end{equation}
It is also stopped if the shape leaves the coordinate neighborhood or if
$|\eta^\eps|=1$. If the entry time is larger than $t_1$, the slow passage is empty.
With these definitions, Lemma~\ref{e:noise} applies to the slow passage on the whole
probability space, also for Brownian noise.

Write $E_s=h(U_s)-h(u_{\mathrm c})$. The parity in \eqref{eq:tangency}
and smooth Taylor division at $y=0$ and $j=0$ give the exact factorizations,
in the local coordinates $(y,j)$,
\[
 h-h(u_{\mathrm c})=C(y,j)y^2-D(j)j,\qquad A=y B(y,j),
\]
with $C=c+O(y^2+|j|)$, $D=d+O(|j|)$ and $B=a+O(y^2+|j|)$.
Writing $j_s=j(U_s)$ and suppressing the arguments of $B,C,D$ gives
\[
 C\rho_s^2y_s^2=D I_s+\rho_s^2 E_s,\qquad
 (\rho_s A(U_s))^2=\frac{B^2}{C}(D I_s+\rho_s^2 E_s).
\]
Shrinking the coordinate neighborhood if necessary, $C$, $D$ and $|B|$ are bounded away from
zero on it, and $B$ has the sign of $a$. With $R^2\zeta/g_-$ small, the bound
$|\rho_s^2 E_s|\le R^2\zeta\eps$ gives $D I_s+\rho_s^2 E_s\asymp I_s$.
Using $ay_s>0$ and $g_-\eps/2\le I_s\le2g_+\eps$ gives
\begin{equation}
 C_1j_s\le y_s^2\le C_2j_s,\qquad
 c_1\sqrt\eps\le \rho_s A(U_s)\le C_3\sqrt\eps.
 \label{e:comparison}
\end{equation}
The constants depend only on $g_-,g_+$ and the fixed neighborhood.

By definition, $\ell-\eta^\eps$ is differentiable in intrinsic time, with derivative $A(U_s)$.
Exponentiating it and, for the second identity, cubing and
using $\mathrm dt=\rho^2\dd s$ and writing $\eta_t^\eps=\eta^\eps(s(t))$, we obtain
\begin{equation}
 \rho_s\e^{-\eta^\eps(s)}
 =\rho_{\e}^\eps
  +\int_{s_{\e}^\eps}^s
       \e^{-\eta^\eps(r)}\rho_r A(U_r)\dd r,\quad
 \rho(Z^\eps(t))^3\e^{-3\eta_t^\eps}
 = (\rho_{\e}^\eps)^3
 +3\int_{t_{\e}^\eps}^{t}
 \e^{-3\eta_v^\eps}
 \rho(Z^\eps(v))A(u(Z^\eps(v)))\dd v.
 \label{e:integrating-factor}
\end{equation}
Both identities hold for Brownian paths as well, since only $\ell-\eta^\eps$ is differentiated.
Using the bound $|\eta^\eps|\le1$, valid up to the stopping time, the entry conditions on the radius, and
\eqref{e:comparison} in the first identity, we obtain constants
$c_2,C_4>0$, depending only on $g_-,g_+,\delta$ and the coordinate
neighborhood, such that, up to the stopping time,
\begin{equation}
 c_2\sqrt\eps(1+s-s_{\e}^\eps)
 \le\rho_s\le
 C_4\sqrt\eps(1+s-s_{\e}^\eps).
 \label{e:linear-radius}
\end{equation}
Integration of $\mathrm dt=\rho_s^2\dd s$ also gives
\begin{equation}
 \frac{c_2^2\eps}{3}
       \bigl((1+s-s_{\e}^\eps)^3-1\bigr)
 \le t^\eps(s)-t_{\e}^\eps
 \le\frac{C_4^2\eps}{3}
       \bigl((1+s-s_{\e}^\eps)^3-1\bigr).
 \label{e:clock}
\end{equation}

Choose $K$ with $c_2^2K^3/3>t_1$, and then
$R>2C_4(K+1)$. Finally choose $\zeta>0$ so small that
$\zeta R^2/g_-$ satisfies the earlier requirement. By Lemma~\ref{e:noise}, except on an event whose probability tends to zero, the slow passage is not
stopped by the conditions on $\eta^\eps$, on $I$ or on $h$.
For Brownian noise this is explicit: the probability that $|\eta^\eps|$ reaches $1$, or that
the change of $I$ reaches $g_-\eps/4$, or that the change of $h$ reaches
$\zeta\eps^{2/3}/2$, is at most
\begin{equation*}
 C K\eps^{5/3}
 +C K R^4g_-^{-2}\eps^{1/3}
 +C K\zeta^{-2}\eps^{1/3},
\end{equation*}
and the entry conditions leave at least these margins before the corresponding
stopping conditions. For $\HH>\tfrac12$, on each event where the H\"older norm of the noise is
bounded, the deterministic bounds of Lemma~\ref{e:noise} are smaller than these margins for small
$\eps$, and the probability of the complementary event tends to
zero as the bound on the norm increases. The more precise conclusions of Lemma~\ref{e:noise} used below
are $\sup|\eta^\eps|=o_{\Prob}(1)$,
$\sup|I_s-I_{s_{\e}^\eps}|=o_{\Prob}(\eps)$, and,
by \eqref{e:entry},
$\sup|h(U_s)-h(u_{\mathrm c})|=o_{\Prob}(\eps^{2/3})$.

The quantity $D I_s+\rho_s^2E_s$ remains positive up to the
stopping time, so the condition $y_s=0$ does not stop the slow passage. By
\eqref{e:integrating-factor}, $\rho_s\ge\e^{\eta^\eps(s)}\rho_{\e}^\eps$, and the
bounds on $\eta^\eps$ and on the change of $I$ give
$j_s\le(1+o_{\Prob}(1))j_{\e}$, where $j_{\e}$ is the value of $j$ at the entry time.
Since $|y|=\delta$ at the entry time, the identity $C\rho^2y^2=DI+\rho^2E$ first gives
$j_{\e}=O(\delta^2)+o_{\Prob}(1)$ and then
$j_{\e}=(c/d)\delta^2(1+O(\delta^2))+o_{\Prob}(1)$.
Since $j_s\ge g_-\eps^{2/3}/(2R^2)$, $E_s/j_s=o_{\Prob}(1)$ uniformly.
With $|y_s|\le2\delta$ the same identity gives
\[
 y_s^2=\frac{D(j_s)+E_s/j_s}{C(y_s,j_s)}j_s
 \le (1+O(\delta^2)+o_{\Prob}(1))\delta^2.
\]
For $\delta$ small enough, this shows that, with probability tending to one, the condition
$|y_s|=2\delta$ does not stop the slow passage, and the shape stays in a strictly smaller
coordinate rectangle, so that it does not leave the coordinate neighborhood.

By the choice of $R$, the upper bound in \eqref{e:linear-radius} shows that the radius does not
reach $R\eps^{1/6}$ before the intrinsic time $s_{\e}^\eps+K\eps^{-1/3}$, and by the
choice of $K$, the lower bound in \eqref{e:clock} shows that the physical time $t_1$ is
reached before that intrinsic time. Thus all the estimates hold
up to time $t_1$, and none of them was assumed in order to estimate the noise. In particular,
\begin{equation}
 \sup_{t_{\e}^\eps\le t\le t_1}
 \left|\frac{I(Z^\eps(t))}{\eps}-TG_{\HH}\right|
 \longrightarrow0,\quad
 \sup_{t_{\e}^\eps\le t\le t_1}
 |h(u(Z^\eps(t)))-h(u_{\mathrm c})|
 =o_{\Prob}(\eps^{2/3}).
 \label{e:invariants}
\end{equation}

It remains to identify the constant in \eqref{e:scale}. From
\eqref{e:linear-radius}--\eqref{e:clock}, for every fixed $t_0>T$,
\begin{equation*}
 c_3\eps^{1/6}\le\rho(Z^\eps(t))
 \le C_5\eps^{1/6},\qquad t_0\le t\le t_1,
\end{equation*}
with probability tending to one. Thus $j_s\asymp\eps^{2/3}$ and $y_s^2\asymp j_s$, giving
$u(Z^\eps(t))\to u_{\mathrm c}$ and $(C,D,B)\to(c,d,a)$ uniformly.
By \eqref{e:invariants} and the radius bound,
$I_s/\eps\to TG_{\HH}$ and $\rho_s^2 E_s/\eps=o_{\Prob}(1)$.
Taking the positive square root, we get
\begin{equation}
 \frac{\rho(Z^\eps(t))A(u(Z^\eps(t)))}{\sqrt\eps}
 \longrightarrow |a|\sqrt{\frac dc TG_{\HH}}
 \label{e:radial-limit}
\end{equation}
uniformly on $[t_0,t_1]$ in probability.

Finally divide the cubic identity in \eqref{e:integrating-factor}
by $\sqrt\eps$. The entry term is $O(\eps)$ and tends to zero. The
integrand is uniformly bounded after this division by
\eqref{e:comparison}; on every compact subinterval of $(T,t_1]$ it
converges by \eqref{e:radial-limit}. Splitting at $T+\xi$, using
$t_{\e}^\eps\to T$, and then letting $\xi\downarrow0$
proves
\begin{equation*}
 \frac{\rho(Z^\eps(t))^3}{\sqrt\eps}
 \longrightarrow
 3|a|\sqrt{\frac dc TG_{\HH}}\,(t-T)
\end{equation*}
uniformly on $[t_0,t_1]$. Squaring gives \eqref{e:scale}.

On the positive branch $|Z^\eps|=O_{\Prob}(\eps^{1/6})$
on these intervals, since the shapes remain in a compact set, which
proves this part of \eqref{e:path}. Since $G_{\HH}$ is
nondegenerate, removing the localization in $g_-,g_+$ loses no
probability, and its two signs have probability $1/2$, which gives the shape
law. Finally, the weighted center differs from the deterministic collapse
point by $\eps\Gamma_{\mathrm{tot}}^{-1}
\sum_i\gamma_i B_i^{\HH}$, which
tends uniformly to zero on bounded intervals; this proves the assertion
in absolute coordinates.

To include $T$, first work on a compact interval ending before $T$;
there ordinary continuous dependence gives uniform convergence to
$z^0$. On $[T-\xi,t_{\e}^\eps]$ on the positive branch,
the radial bounds of the source part and the bounded intrinsic duration of the middle part
give $\sup\rho\le C\sqrt\xi+o_{\Prob}(1)$. From the entry time on,
\eqref{e:linear-radius} gives $\sup\rho=O_{\Prob}(\eps^{1/6})$
up to $t_1$. On the negative branch, the same incoming estimate and
the radial and clock estimates of the sink part in Lemma~\ref{r:passage} give
$\sup_{[T-\xi,T+\xi]}\rho\le C\sqrt\xi+o_{\Prob}(1)$.
In all these parts the shapes lie in fixed compact subsets of $\M$,
so these are also bounds for $|Z^\eps|$, and the approximating
paths satisfy the same bound $C\sqrt\xi$, whatever their phases.
First letting $\eps\downarrow0$ outside
$(T-\xi,T+\xi)$ and then letting $\xi\downarrow0$ proves uniform
approximation on $[0,t_1]$.
\end{proof}

\subsection{Angular laws and subsequential limits}
\label{app:angular}
For a probability measure $\mu$ on $\T$, we write $R_a\mu$ for its image
under the rotation $\theta\mapsto\theta+a$, and we use the Fourier convention
$\widehat\mu(n)=\int_\T\e^{in\theta}\mu(\dd\theta)$.

\begin{lemma}\label{z:fourier}
For $V>0$ and $\kappa\ne0$, the angular law $\mu_{\kappa,V}$ of
\eqref{eq:angular-law} has a positive smooth density and Fourier
coefficients
\begin{equation}
 \widehat\mu_{\kappa,V}(n)
 =\E e^{in\kappa\log|G|}
 =\frac{(2V)^{in\kappa/2}}{\sqrt\pi}
     \Gamma\!\left(\frac{1+in\kappa}{2}\right),\quad
 |\widehat\mu_{\kappa,V}(n)|
 =\left[\cosh\!\left(\frac{\pi n\kappa}{2}\right)\right]^{-1/2},
 \label{eq:fourier}
\end{equation}
for $n\in\Z$, where $\Gamma$ is Euler's gamma function.
In particular, every Fourier coefficient is nonzero. An equal mixture of
two rotations of $\mu_{\kappa,V}$ is never uniform.
\end{lemma}
\begin{proof}
For $G\sim\Nsc(0,V)$ and $\re z>-1$, $\E|G|^z=(2V)^{z/2}\Gamma((1+z)/2)/\sqrt\pi$,
therefore \eqref{eq:fourier} follows by taking $z=in\kappa$ and using
$|\Gamma(1/2+ia)|^2=\pi/\cosh(\pi a)$, and the exponential decay of these coefficients implies smoothness.
The density is positive because it is the periodization of the positive
real-line density
\begin{equation*}
 \frac1{|\kappa|}\sqrt{\frac2{\pi V}}
 \exp\pa{\frac y\kappa-\frac{\e^{2y/\kappa}}{2V}}.
\end{equation*}
For a mixture with rotations $a,b$, its $n$th Fourier coefficient is
$\frac12\widehat\mu_{\kappa,V}(n)(\e^{ina}+\e^{inb})$.
If the first vanishes, then $b-a=\pi$ modulo $2\pi$, and the second
does not vanish, which proves the last assertion.
\end{proof}

\begin{corollary}\label{z:subsequences}
If $u_-$ is regular, then along every sequence $\eps_m\downarrow0$
for which both $\kappa_+\log\eps_m$ and $\kappa_-\log\eps_m$ converge in $\T$, the
laws of the paths of $Z^{\eps_m}$ on compact intervals of $(T,\infty)$ converge.
The limit laws are obtained from
\eqref{z:regular-path} by replacing the two deterministic phases $\kappa_\pm\log\eps_m$ by
their limits: each branch has probability $1/2$, and, conditionally
on the branch $\sigma$, the random part $\kappa_\sigma\log|G_{\HH}|$ of the phase has law
$\mu_{\kappa_\sigma,V_{\HH}}$.
Every limit of the path laws along a subsequence has this form.

If $u_-$ is exceptional, then along every sequence for which
$-2\omega\log\eps_m\to a$ in $\T$, the limit law gives probability $1/2$
to the relative path identically equal to zero, and probability $1/2$ to the reflected
burst with phase
\begin{equation*}
 \theta_0+\beta_-+\omega\log\frac{t-T}T
       +a-2\omega\log|G_{\HH}|.
\end{equation*}
Every $a\in\T$ occurs as such a limit. In both cases,
the law of $Z^\eps(t)$ has no limit as $\eps\to0$, for every fixed
$t>T$.
If each limiting path is extended by $z^0$ before $T$ and by zero at $T$,
the convergences along subsequences also hold in
$C([0,t_1];\C^2)$ for every $t_1>T$.
\end{corollary}
\begin{proof}
Since the sign and the modulus of $G_{\HH}$ are independent, the uniform
path approximations, together with the convergence of the deterministic phases,
prove the claimed weak limits on each compact post-collapse
interval. Compactness of the phase torus gives the converse statement on subsequences,
and since the error in the phase approximation tends to zero,
no other subsequential limits can arise.
The bounds near $T$ proved above extend these convergences to the
uniform topology on $[0,t_1]$.

By \eqref{eq:kappa} and Lemma~\ref{d:selfsimilar}, $\kappa_\sigma\ne0$
on every regular branch.
Fix $t>T$. If the two regular endpoints are distinct, their compact rotation orbits are disjoint.
Choose a continuous cutoff equal to one on the orbit of branch $\sigma$ and supported
away from the other orbit and from $q=0$. Multiplying it by $q/|q|$ and extending by
zero gives a bounded continuous test function. By \eqref{z:regular-path} and Lemma~\ref{z:fourier},
its expectation is $C\e^{i\kappa_\sigma\log\eps}+o(1)$ with $C\ne0$, so it has no limit.
If the endpoints coincide, they are the reflected profile, and
$\kappa_+=\kappa_-=-2\omega$. The limiting centered angular measure
is then an equal mixture of two rotations of
$\mu_{-2\omega,V_{\HH}}$, which is not uniform by Lemma~\ref{z:fourier}.
Since every angle is an accumulation point of $-2\omega\log\eps$,
at least two of its rotated limits differ.

If $u_-$ is exceptional, the orbit of the reflected burst is separated from the
zero configuration, and a continuous test function supported near that orbit
again detects its nonzero first Fourier coefficient, which the mass at zero
cannot cancel. This proves nonconvergence in the exceptional case as
well.
\end{proof}

\clearpage
\twocolumngrid

\end{document}